\documentclass[10pt]{article}
\usepackage[a4paper,hmargin=0.82in,vmargin=0.88in]{geometry}
\usepackage[T1]{fontenc}
\usepackage{lmodern}
\usepackage{amsmath,amssymb,amsthm,mathtools}
\usepackage{microtype}
\usepackage{needspace}
\usepackage{enumitem}
\setlist{nosep,leftmargin=*}
\setlist[enumerate,1]{label=(\roman*),font=\normalfont,
  leftmargin=2.1em,labelwidth=1.75em,labelsep=.35em,align=right,
  itemindent=0pt,listparindent=0pt,
  itemsep=1pt,parsep=0pt,topsep=2pt,partopsep=0pt}
\usepackage{booktabs,array}
\usepackage{caption}
\usepackage{mathrsfs}
\usepackage[table]{xcolor}
\definecolor{tablerow}{gray}{0.94}
\newcommand{\shadedequation}[1]{%
  \begingroup
  \setlength{\fboxsep}{\dimexpr\fboxsep+\fboxrule\relax}%
  \colorbox{lightgray!35}{\(\displaystyle #1\)}%
  \endgroup}
\definecolor{darkblue}{rgb}{0.05,0.25,0.65}
\usepackage{tikz}
\usepackage{tikz-cd}
\usetikzlibrary{arrows.meta,calc}
\definecolor{ink}{HTML}{153151}
\definecolor{figblue}{HTML}{19569A}
\definecolor{rust}{HTML}{934122}

\usepackage{hyperref}
\hypersetup{colorlinks=true,urlcolor=blue!45!black,citecolor=blue!45!black,
  linkcolor=blue!45!black,filecolor=blue!55!black,linktoc=page,bookmarksdepth=2}
\hypersetup{pdfauthor={Hisham Sati},pdftitle={M-Theory Charge and Obstructions to tmf Lifting}}
\newtheorem{theorem}{Theorem}[section]
\newtheorem{proposition}[theorem]{Proposition}
\newtheorem{lemma}[theorem]{Lemma}
\newtheorem{corollary}[theorem]{Corollary}
\theoremstyle{definition}
\newtheorem{example}[theorem]{Example}
\theoremstyle{remark}
\newtheorem{remark}[theorem]{Remark}
\title{M-Theory Charge and Obstructions to $\mathrm{tmf}$ Lifting}
\author{Hisham Sati\\[3pt]
\small Mathematics, Science Division, and Center for Quantum and Topological Systems,\\
\small New York University Abu Dhabi, Abu Dhabi, UAE\\[3pt]
\small Courant Institute of Mathematical Sciences, New York University\\
\small New York, NY, USA\\[3pt]
\small\href{mailto:hsati@nyu.edu}{hsati@nyu.edu}%
}
\date{}
\begin{document}
\maketitle\vspace{-0.6em}
\renewcommand{\abstractname}{\normalsize\bfseries Abstract}
\begin{abstract}\normalsize
We revisit earlier work on elliptic cohomology and topological modular forms
in M-theory and extend it to the electric charge and its elliptic refinement.
On a closed Spin eight-manifold, the classical charge lifts uniquely to
degree-eight connective topological modular forms. Using the $E_8$ half-index, we
construct an integral elliptic refinement and show that, after integration,
it can fail to lift in degree zero even when the classical charge vanishes.
We characterize the obstruction in terms of the flux and the Pontrjagin
numbers of the manifold.

The flux also affects the lifting problem before integration.
A unit of flux through the four-sphere obstructs the extension
of the local unit to a global twisted class. This obstruction
is torsion and disappears under the Tate character. To recover the cubic interaction underlying the charge,
we determine the least positive multiple of the eight-dimensional charge
operation that extends universally to dimension twelve in real $K$-theory.
Triality and Adams operations select~a~preferred~lift.

Requiring agreement with the Witten twist on String bundles through a fixed finite degree leaves some freedom in the degree-four term. This freedom has a natural interpretation in the boundary theory of a membrane.
For a fixed family of M-string worldsheets, the reduced charge coefficients
on the quaternionic projective plane determine powers of the relative Pfaffian line with connection.
\end{abstract}

\setcounter{tocdepth}{1}
\begingroup
\makeatletter
\renewcommand*\l@section{\vskip 3pt\@dottedtocline{1}{0em}{2.2em}}
\makeatother
\begin{quotation}
\tableofcontents
\end{quotation}
\endgroup
\clearpage
\section{Introduction}
\label{sec:introduction}
\begingroup
\setlength{\abovedisplayskip}{4pt plus 1pt minus 2pt}
\setlength{\belowdisplayskip}{4pt plus 1pt minus 2pt}
\setlength{\belowdisplayshortskip}{3pt minus 1pt}
In type II string theory, D-brane charge is the $K$-theory pushforward of a Chan--Paton class to spacetime~\cite{MinasianMoore,WittenK}. Twisting incorporates the NS field~\cite{CareyWang}, and differential twisted $K$-theory accounts for both RR and NS fields~\cite{GSRR}. In seeking an M-theory analogue, Kriz and the author studied elliptic cohomology in string theory~\cite{KrizSati2004,KSMod,KSIIB}. The author later proposed a pushforward in twisted topological modular forms for magnetic M5-brane charge~\cite[\S6]{SatiBranes}.

Even in the absence of M2-brane sources, the M-theory Chern--Simons coupling and its gravitational correction induce an electric charge. \emph{Can this charge take values in topological modular forms?}

Let $Y$ be an eleven-dimensional Spin spacetime with four-form field strength $G_4$. We absorb $2\pi$ into its normalization and put $\lambda=\tfrac12p_1(TY)$. The shifted flux quantization law~\cite{WittenCField} reads in $H^4(Y;\mathbb R)$
\begin{equation}\label{eq:physical-flux-intro}
 [G_4]=a-\tfrac12\lambda,\qquad a\in H^4(Y;\mathbb Z).
\end{equation}
With the one-loop correction~\cite{DLM1995},
the rational electric-charge density is
\begin{equation}\label{eq:physical-charge-intro}
 \Theta_8^{\mathbb Q}(a)
 =\tfrac12[G_4]^2-I_8
 =\tfrac12(a^2-a\lambda)+30\widehat A_8,
 \qquad I_8=\tfrac{1}{48}\bigl(p_2-\lambda^2\bigr).
\end{equation}
The $E_8$ formulation refines the charge integrally and gives the M-theory phase~\cite{DFM2003,WittenCField}. Motivated by compactification to three dimensions, we evaluate the charge on a closed Spin eight-manifold $X$ with $\lambda=\tfrac12p_1(TX)$.

\paragraph{The classical lift.}
Proposition~\ref{prop:spin-charge} gives the unique integral class $\Theta_8(a)$ refining~\eqref{eq:physical-charge-intro} componentwise. Its lift to connective topological modular forms ($\mathrm{tmf}$) follows from the dimension of $X$. For $p\colon X\to\mathrm{pt}$ consider
\[
\begin{tikzcd}[ampersand replacement=\&,cramped,column sep=1.9em]
 \mathrm{tmf}^8(X)\arrow[r,"\epsilon","\cong"'] \&  H^8(X;\mathbb Z)  \& \arrow[l,"{\epsilon_{\rm Th}}"',"\cong"]  \mathrm{tmf}^0(X^{-TX})  \arrow[r,"p_!"] \& \pi_0\mathrm{tmf}=\mathbb Z
\end{tikzcd}.
\]
Connectivity and $\dim X=8$ leave only $\pi_0\mathrm{tmf}=\mathbb Z$ in total degree eight of the Atiyah--Hirzebruch spectral sequence, giving $\epsilon$. Since $X^{-TX}$ is the Spanier--Whitehead dual of $X$, Atiyah and Poincar\'e duality give $\epsilon_{\rm Th}$~\cite[\S9]{ABGTwists}. Collapse yields $\langle\Theta_8(a),[X]\rangle$. A String structure identifies the two $\mathrm{tmf}$ groups by the Thom isomorphism~\cite{AHRString}, but the classical lift is canonical on every closed Spin eight-manifold.

\paragraph{The elliptic refinement.}
Varying the Witten-twisted $E_8$ index gives the elliptic charge $Q_X(a;q)$ with constant term $\langle\Theta_8(a),[X]\rangle$. Motivated by circle reduction~\cite{DMW2000,GSSReduction} and elliptic refinements~\cite{KrizSati2004,SatiE8String,DYlevel}, we ask whether the full series lifts under the Tate character $\Phi$, the expansion at the cusp in real $K$-theory,
\[
 z_X(a)\in R^0(\mathrm{pt}),\quad \Phi_*z_X(a)=Q_X(a;q)\in\mathbb Z[[q]],\quad
 R=\mathrm{tmf}\ \text{(connective) or }\mathrm{TMF}\ \text{(periodic)}.
\]
Integrating the degree-eight charge over $X$ gives degree zero. The Witten genus of a String eight-manifold lies in $\pi_8\mathrm{tmf}$, where nonconstant modular forms can occur~\cite{AHRString}.

\paragraph{Why a four-sphere?}
Varying $I_{12}(G)=\tfrac16G^3-GI_8$ at $G=[G_4]$ gives~\eqref{eq:physical-charge-intro}. We add one unit of flux on an auxiliary sphere using the Hopf class $u$ with $\int_{S^4}u=1$. On $Z=X\times S^4$, stable triviality of $TS^4$ and $u^2=0$ give
\[
 I_{12}(G+u)-I_{12}(G)=u\bigl(\tfrac12G^2-I_8\bigr)=u\,\Theta_8^{\mathbb Q}(a).
\]
Integration over the auxiliary sphere extracts the electric charge from the twelve-dimensional action polynomial without an M5-brane embedding. We couple the Spin Dirac operator $D_Z$ to the Witten series $\mathbb W_q$ formed from symmetric powers of the reduced tangent bundle with constant term $1$. The unvaried density pulls back from $X$, so its degree-twelve term vanishes at every order. Thus
\begin{equation}\label{eq:intro-index-realization}
 Q_X(a;q)=\tfrac12\operatorname{Ind}_{\mathbb C}
 \bigl(D_Z\otimes(V_{a+u}-248)\otimes\mathbb W_q(TZ)\bigr)
 \in\mathbb Z[[q]].
\end{equation}
Here $V_{a+u}-248$ is the rank-zero adjoint $E_8$ class. Real twists and quaternionic symmetry make each complex index even.

To isolate flux dependence we subtract the sector $a=0$, which can carry shifted flux by~\eqref{eq:physical-flux-intro}. This gives
\[
 \overline Q_X(a;q):=Q_X(a;q)-Q_X(0;q)
 =\tfrac12\big\langle a^2-a\lambda E_2(q),[X]\big\rangle,\qquad
 E_2(q)=1-24\sum_{n\ge1}\sigma_1(n)q^n ,
\]
where $E_2$ is the normalized quasimodular Eisenstein series of weight two and $\sigma_1(n)$ sums the positive divisors of $n$. Only the constant term is quadratic in $a$, so
\begin{equation}\label{eq:intro-charge-polarization}
 Q_X(a+b;q)-Q_X(a;q)-Q_X(b;q)+Q_X(0;q)
 =\langle a\smile b,[X]\rangle.
\end{equation}
This is the cross term of the $K\mathrm{Spin}$ law~\cite{DFM2003,SatiKSpin} (Theorems~\ref{thm:integral-tate-quadratic} and~\ref{thm:tate-charge-index-difference}).

\smallskip\noindent We observe that on $X=\mathbb HP^2$ the classical charge vanishes for both $a=0$ and $a=\lambda$.
The elliptic refinement distinguishes these two fluxes already at first order in $q$. Indeed,
\[
 Q_X(\lambda;q)=-18q+O(q^2),\qquad \overline Q_X(\lambda;q)=12q+O(q^2).
\]
\par\endgroup\Needspace{5\baselineskip}
\begingroup
\setlength{\abovedisplayskip}{4pt plus 1pt minus 2pt}
\setlength{\belowdisplayskip}{4pt plus 1pt minus 2pt}
\setlength{\belowdisplayshortskip}{3pt minus 1pt}
\setlength{\intextsep}{6pt}
\paragraph{Two obstructions to lifting.}
The nonzero coefficients of $q$ in both series give rise to the \emph{scalar obstruction}. Since holomorphic modular functions regular at the cusp are constant, it follows that no nonzero multiple of either series lifts in degree zero to untwisted $\mathrm{tmf}$ or $\mathrm{TMF}$.

The mixed characteristic number $B=\langle a\lambda,[X]\rangle$ determines every nonconstant Fourier coefficient of the reduced charge, starting with $12B$. The full charge also involves $L=\langle\lambda^2,[X]\rangle$ and $P=\langle p_2(TX),[X]\rangle$. To separate mixed and gravitational terms, we compare the curve with its three degree-two quotients at fixed flux. The weight-four Hecke trace $\mathcal H_4^{\mathrm{Tate}}$ multiplies $1$ and $E_4$ by six, so $\mathscr D_8=(\mathcal H_4^{\mathrm{Tate}}-6)\mathscr Q_8^{\mathrm{Tate}}$ removes both from the density in Proposition~\ref{prop:tate-e8-flux}. Thus
\begin{equation}\label{eq:intro-scalar-defect}
\begin{aligned}
 \text{(i)}\quad &\text{The reduced series lifts} &&\Longleftrightarrow\quad B=0,\\
 \text{(ii)}\quad &\langle\mathscr D_8,[X]\rangle=0 &&\Longleftrightarrow\quad B=L=0,\\
 \text{(iii)}\quad &\text{The full series lifts} &&\Longleftrightarrow\quad B=L=P=0.
\end{aligned}
\end{equation}
These criteria require only terms through $q$, $q^2$ and $q^3$, respectively, and are sharp (Proposition~\ref{prop:scalar-obstruction}, Theorem~\ref{cor:full-flux-vanishing}).

After integration we ask whether a scalar series lifts. Before integration the \emph{twisted obstruction} concerns extension of a specified local class (Table~\ref{tab:obstructions}). Just as the NS three-class twists $K$-theory, $a$ twists $\mathrm{tmf}$~\cite{SatiBranes,ABGTwists,DebrayYuThom}. For unit flux on $S^4$, the two hemisphere trivializations of $\tau(u)$ differ by the stable quaternionic Hopf class $\nu\in\pi_3\mathrm{tmf}\cong\mathbb Z/24$. A local rank $n\in\pi_0\mathrm{tmf}=\mathbb Z$ extends exactly when $n\nu=0$, a condition invisible at the Tate cusp.

On $X$ the index compares flux and tangent twists. Their quotient $\xi=\tau(a)\otimes\tau(\lambda)^{-1}\simeq\tau(a-\lambda)$ uses the full orientation class $\lambda$, whereas~\eqref{eq:physical-flux-intro} uses $\tfrac12\lambda$. With unit sphere flux, $x\in\mathrm{tmf}^0(X;\xi)$ extends over $X\times S^4$ exactly when $\nu x=0$, even for classes of rank zero.
\begin{table}[!ht]
\centering
\captionsetup{position=bottom,font=small,skip=4pt}
\footnotesize
\setlength{\tabcolsep}{4pt}
\renewcommand{\arraystretch}{1.18}
\begin{tabular}{lll}
\toprule
&\textbf{Scalar obstruction} & \textbf{Twisted obstruction}\\
\midrule
\rowcolor{tablerow} Question & Does the integrated charge lift? & Does a local class extend globally?\\
Origin & Nonconstant Fourier coefficients & The stable Hopf class $\nu$\\
\rowcolor{tablerow} Tate character & Retains the nonconstant terms & Sends $\nu$ to zero\\
Multiplication & A nonzero obstruction persists & The unit-flux obstruction has order $24$\\
\bottomrule
\end{tabular}
\caption{Lifting after integration over $X$ and extension over the flux sphere $S^4$ (Propositions~\ref{prop:scalar-obstruction} and~\ref{prop:tmf-sphere-nu}).}\label{tab:obstructions}
\end{table}

To compare with modular forms we use $\chi=c\Phi$ and its restriction to $\mathrm{tmf}$, where $c$ denotes complexification,
\begin{equation}\label{eq:chi-definition}
\begin{tikzcd}[ampersand replacement=\&,cramped,column sep=1.9em]
 \mathrm{tmf} \arrow[r] \&  \mathrm{TMF}\arrow[r,"\Phi"] \& KO((q))  \arrow[r,"c"] \& KU((q)).
\end{tikzcd}
\end{equation}
In complex Bott coordinates, Theorem~\ref{thm:disc-sphere} relates rank $n$ at flux $mu$ to the modular discriminant $\Delta$,
\[
 \shadedequation{n\text{ extends over }(S^4,\tau(mu))
 \quad\Longleftrightarrow\quad 24\mid mn
 \quad\Longleftrightarrow\quad n\Delta^m\in\chi_*(\pi_{24m}\mathrm{TMF}).}
\]
Stable twisted Cohomotopy gives the same divisibility on $S^4$, since the unit of $\mathrm{tmf}$ identifies the corresponding degree-zero groups (Corollary~\ref{cor:spherical-unit}).

\paragraph{Rigidity and universal extensions.}
Integration over $S^4$ in~\eqref{eq:intro-index-realization} gives a real Dirac index on $X$ (Corollary~\ref{cor:kocharge}),
\[
 \shadedequation{Q_X(a;q)=\operatorname{Ind}_{KO}\!
 \Bigl(D_X^{(30+\Theta_X(a))\otimes\mathbb W_q^{KO}(TX)}\Bigr).}
\]
Choose a rank-eight Spin bundle $N$ with $\lambda(N)=a$, possible since $\dim X=8$. Triality permutes $N$ and its half-spin bundles. Their reduced sum $\Theta_X(a)=N+S^+(N)+S^-(N)-24$ depends only on $a$ (Theorem~\ref{thm:triality}). At $q=0$ the index gives $\langle\Theta_8(a),[X]\rangle$. Figure~\ref{fig:choices} separates the two factors in the twist.

\linespread{0.95}\selectfont\begin{enumerate}
\item \textbf{Rigidity of the Witten twist.}
How far can we vary the Witten twist? For a normalized stable integral multiplicative correction $M$ defined on all Spin bundles, requiring $\operatorname{Ph}(M)=1$ on String bundles through degree eight preserves the reduced criterion in~\eqref{eq:intro-scalar-defect}. Agreement through degree twelve preserves both. These bounds are sharp, and agreement in all degrees forces $M=1$ (Corollaries~\ref{thm:spinrigid}--\ref{cor:sharp-string-threshold}). Theorem~\ref{thm:spinfinite} determines the exact divisibility of $h$ in $[\log\operatorname{Ph}(M)]_4=hp_1$ at each finite stage.

\item \textbf{Extending the flux class to twelve dimensions.}
A universal real $K$-theory extension of $m\Theta$ through dimension twelve, natural in the flux alone, exists exactly when $120\mid m$. Spin indices and the $F_4$ lattice give independent proofs (Theorems~\ref{thm:lattice} and~\ref{thm:F4integral}). Both $120$ and the rank constraint $24$ leave~\eqref{eq:intro-index-realization} unchanged.

\item \textbf{Selecting the cubic interaction.}
The lifts of $120\Theta$ are $F_k=\mathcal L+kA_3$, $k\in\mathbb Z$. The third forward difference $A_3$ of the reduced real $E_8$ adjoint class at zero first appears in degree twelve, changing the cubic coefficient without affecting the charge (Theorem~\ref{thm:adjkernel}). Covariance under the second Adams operation selects the long-root lift $\mathcal L$ ($k=0$), with smallest positive cubic polarization and zero quaternionic index on $\mathbb HP^3$ (Theorems~\ref{thm:primlift} and~\ref{thm:adkernel}, Corollary~\ref{cor:F4double}).

On quaternionic backgrounds the relative $C$-field phase combination for $F_k$ agrees with the triality eta invariant for all connections exactly at $k=0$ (Theorem~\ref{thm:tridiff}). Among Adams-covariant lifts only zero has a centered density universally odd under $G_4\mapsto-G_4$.
\end{enumerate}
\endgroup

\begingroup
\setlength{\intextsep}{5pt plus 1pt minus 1pt}
\begin{figure}[!ht]
\centering
\begin{tikzpicture}[font=\small,align=center,>=Stealth,text=ink,
  branch/.style={rounded corners=2pt,text width=6.4cm,inner ysep=4pt}]
\node (charge) at (0,0) {Electric charge on $X^8$ from the $E_8$ half-index on $X^8\times S^4$};
\node[branch,draw=figblue,fill=figblue!4] (spin) at (-3.6,-1.36)
 {\textcolor{figblue}{\textbf{The Witten twist $\mathbb W_q^{KO}(TX)$}}\\[2pt]
 String agreement in all degrees $\Rightarrow M=1$.};
\node[branch,draw=rust,fill=rust!4] (flux) at (3.6,-1.36)
 {\textcolor{rust}{\textbf{The flux class $\Theta_X(a)$}}\\[2pt]
 Adams covariance $\Rightarrow$ preferred lift $\mathcal L$.};
\draw[semithick] (charge.south) -- ++(0,-.23) coordinate (fork);
\draw[->,semithick,figblue] (fork) -| (spin.north);
\draw[->,semithick,rust] (fork) -| (flux.north);
\end{tikzpicture}
\caption{The two factors of the index and the conditions fixing the Witten twist and the cubic lift of $120\Theta$.}\label{fig:choices}
\end{figure}
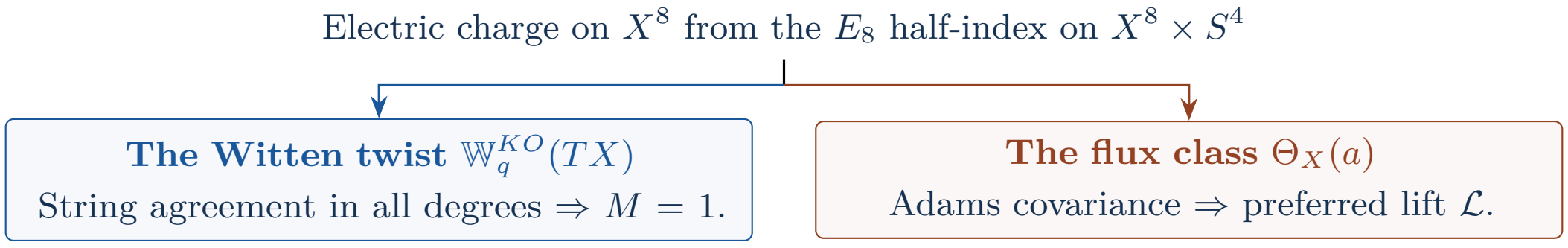
\endgroup

\Needspace{5\baselineskip}
\begingroup\linespread{0.95}\selectfont\smallskip\noindent\textbf{Bulk charge and the boundary string.}\enspace
Can the M-string detect the remaining freedom in the Witten twist?

A membrane suspended between parallel M5-branes ends on an M-string (see~\cite{MStrings}). We compare the Pfaffians for worldsheet chirality and the normal half-spin representation. Removing eight untwisted fermions from their ratio gives a relative Pfaffian line $\mathcal R$ whose curvature and holonomy record local and global anomaly data.

On $X=\mathbb HP^2$, taking $a=\lambda$ gives $\langle a\lambda,[X]\rangle=1$ and isolates $h$. For each M-string family in \S\ref{subsec:boundary-pfaffians} and $n\ge1$, the reduced charge coefficient determines a Pfaffian power with connection,
\[
 \shadedequation{[q^n]\overline Q_{\mathbb HP^2,h}(\lambda;q)=12s_n
 \quad\longmapsto\quad \mathcal R^{\otimes s_n},\qquad s_n=\sigma_1(n)+[q^n]h.}
\]
A natural square root of $\mathcal R$ extends this map from $12\mathbb Z$ to $6\mathbb Z$, the maximal domain for all families (Theorem~\ref{thm:boundary-fourier}). On the torus family of \S\ref{subsec:boundary-pfaffians}, the degrees recover $h$ but leave higher corrections undetermined. This complements work on the $f$-invariant of framed M-branes and corners~\cite{SatiTertiary,SatiFramedBranes} and the companion paper on spacetime elliptic cohomology and M-string elliptic genera~\cite{M2M5}.\par\endgroup

\paragraph{Organization.}
In \S\S\ref{sec:mtheory-benchmark}--\ref{subsec:full-flux-isogeny-test} we construct the elliptic charge and compute its Hecke defect. In \S\ref{sec:canonical-tmf-twist} we study twisted lifting. In \S\S\ref{sec:triality}--\ref{sec:adtrial} we identify the preferred cubic lift. In \S\ref{sec:mstring} we relate the charge to the M-string Pfaffian.

\Needspace{10\baselineskip}

\section{M-theory electric charge and the Tate refinement of the \texorpdfstring{$E_8$}{E8} index}
\label{sec:mtheory-benchmark}

We construct an elliptic charge that preserves the classical intersection pairing, prove integrality at every Fourier order and determine when the series lifts to degree-zero topological modular forms.

\subsection{The classical electric charge and the flux shift}
To isolate the gravitational contribution to the charge, we combine the flux shift~\eqref{eq:physical-flux-intro} with the one-loop correction in~\eqref{eq:physical-charge-intro}~\cite[eq.~(8.1)]{DFM2003},
\begin{equation}\label{eq:charge-index}
 \Theta_8^{\mathbb Q}(a)-\tfrac12(a^2-a\lambda)
 =\tfrac18\lambda^2-I_8
 =\tfrac1{48}\bigl(7\lambda^2-p_2\bigr)=30\widehat A_8 .
\end{equation}
The gravitational term integrates to thirty times the Spin Dirac index. The Wu formula explains why the flux term is also integral.

\begin{proposition}[The electric charge as a quadratic refinement]\label{origin1398}
\label{prop:spin-charge}
Let $X$ be a closed Spin eight-manifold and let
$a,b\in H^4(X;\mathbb Z)$. The reduced charge
$q_X(a)=\tfrac12\langle a^2-a\lambda(TX),[X]\rangle$ is integral
and its polarization, the excess of the combined charge over the sum of the individual charges, is
\begin{equation}\label{eq:spin-cross-effect}
 q_X(a+b)-q_X(a)-q_X(b)=\langle ab,[X]\rangle.
\end{equation}
The full charge is
\begin{equation}\label{eq:spin-full-charge}
 Q_X(a)=\langle\Theta_8^{\mathbb Q}(a),[X]\rangle
 =q_X(a)+30\operatorname{Ind}_{\mathbb C}(D_X)\in\mathbb Z.
\end{equation}
\end{proposition}
\begin{proof}
With $\rho_2$ denoting reduction modulo two, the Spin condition gives $v_4=w_4=\rho_2(\lambda)$ for the fourth Wu and Stiefel--Whitney classes. The Wu formula applied to $\mathrm{Sq}^4\rho_2(a)=\rho_2(a)^2$ gives $\langle a^2,[X]\rangle\equiv\langle a\lambda,[X]\rangle\pmod2$. Thus $\lambda$ is characteristic and $q_X(a)$ is integral. Expansion gives~\eqref{eq:spin-cross-effect}, and the index theorem applied to~\eqref{eq:charge-index} gives~\eqref{eq:spin-full-charge}.
\end{proof}

\paragraph{The reference sector and vanishing physical flux.}
By~\eqref{eq:physical-flux-intro}, vanishing physical flux requires $2a=\lambda$ modulo torsion. This coincides with $a=0$ on $S^4\times S^4$, where $\lambda=0$ and both charges equal $mn$ for $a=mx+ny$ in the sphere generators. On $X=K3\times K3$ the reference sector gives
\begin{equation}\label{eq:grav-test}
 Q_X(0)=\langle\Theta_8^{\mathbb Q}(0),[X]\rangle
 =30\widehat A(K3\times K3)=120.
\end{equation}
For unit volume classes $v,w$, $\lambda=-24(v+w)$ and $\int_X I_8=24$. Thus $a=0$ gives $[G_4]=12(v+w)$ and $Q_X(0)=144-24$. At zero flux, $a=\tfrac12\lambda$ and $Q_X(a)=-24$. On $\mathbb HP^2$, $\lambda$ generates $H^4(\mathbb HP^2;\mathbb Z)$, so the shift excludes zero flux (see \S\ref{subsec:integral-tate-quadratic-charge}).

\paragraph{The cubic normalization.}
The cubic action fixes the terms left open by polarization. In dimensions eight and twelve $a\in H^4(-;\mathbb Z)$ classifies $E_8$-bundles~\cite{DFM2003,DMW2000}. Here $E_8$ encodes flux, whereas in E-string theory it acts as a flavor symmetry~\cite[\S4.2]{GPPV} (see also~\cite{GGP,ChaeTMF,GKMP}). For the complex adjoint $V_a$ we follow~\cite[eq.~(8.14)]{DMW2000}, reversing the sign in~\cite[eq.~(4.25)]{FHnon},
\[
 \bigl[\operatorname{ch}(V_a)\bigr]_{\le12}=248+60a+6a^2+\tfrac13a^3.
\]
On $Z=(S^4)^3$ stable parallelizability removes all gravitational terms. Taking $a$ to be the sum of the sphere generators gives $\int_Z a^3=6$ and hence
\begin{equation}\label{eq:E8-index-test}
 \operatorname{Ind}_{\mathbb H}(D_{V_a})=1
 =\big\langle\tfrac16[G_4]^3-[G_4]I_8,[Z]\big\rangle .
\end{equation}
This unit cubic contribution has quaternionic index one and complex index two, explaining the half-index below.

\subsection{The \texorpdfstring{$E_8$}{E8} half-index and its elliptic refinement}
\label{subsec:tate-index-flux}
\begingroup
\setlength{\abovedisplayskip}{5pt plus 1pt minus 2pt}
\setlength{\belowdisplayskip}{5pt plus 1pt minus 2pt}
\setlength{\belowdisplayshortskip}{3pt minus 1pt}
Subtracting the action at $a=0$ leaves its flux derivative unchanged and replaces $V_a$ by $V_a-248$ in the index~\cite{DFM2003,WittenCField}. For $a\in H^4(Z;\mathbb Z)$ on a closed Spin twelve-manifold set
\begin{equation}\label{eq:flux-reduced-half-index}
 \mathscr J_{12}(a)
 :=\tfrac12\Bigl[\widehat A(TZ)
 \bigl(\operatorname{ch}(V_a)-248\bigr)\Bigr]_{12}.
\end{equation}
Here $[\,\cdot\,]_r$ denotes cohomological degree $r$. Although flux is quantized, we can differentiate the polynomial in $a$ at fixed Pontrjagin classes. Theorem~\ref{thm:tate-charge-index-difference} realizes this formal derivative by adding one unit of flux on $S^4$.

\begin{proposition}[The electric charge as an index variation]\label{origin1488}
\label{thm:e8-index-charge-variation}
In rational cohomology the relative half-index density satisfies
\begin{align}
 \mathscr J_{12}(a)
 &=\tfrac16a^3-\tfrac14a^2\lambda+30a\widehat A_8,
 \label{eq:flux-half-index-polynomial}\\
 I_{12}\bigl(a-\tfrac12\lambda\bigr)-I_{12}\bigl(-\tfrac12\lambda\bigr)
 &=\mathscr J_{12}(a),
 \label{eq:flux-relative-mtheory-polynomial}\\
 \partial_a\mathscr J_{12}(a)
 &=\tfrac12(a^2-a\lambda)+30\widehat A_8
 =\Theta_8^{\mathbb Q}(a).
 \label{eq:flux-charge-variation}
\end{align}
\end{proposition}
\begin{proof}
Multiplying the reduced character by $\widehat A$ with
$\widehat A_4=-\tfrac1{12}\lambda$ gives~\eqref{eq:flux-half-index-polynomial}.
Expanding the difference of cubics in~\eqref{eq:flux-relative-mtheory-polynomial}
gives the same expression since $\tfrac18\lambda^2-I_8=30\widehat A_8$
by~\eqref{eq:charge-index}. Differentiation gives~\eqref{eq:flux-charge-variation}.
\end{proof}

Subtracting the reference action sets $\mathscr J_{12}(0)=0$ while leaving $\partial_a\mathscr J_{12}(0)=30\widehat A_8$. We therefore subtract the reference \emph{charge} to isolate the flux dependence.

\paragraph{The Witten twist.}
We keep $V_a$ fixed and introduce all Fourier dependence through symmetric powers of the tangent bundle. For a real rank-$r$ bundle $V$ on $B$ set~\cite[before (4.17)]{HanHuangLiuZhang2022}
\begin{equation}\label{eq:witten-k-series}
 \mathbb W_q(V)=\bigotimes_{n\ge1}\operatorname{Sym}_{q^n}
 \bigl(V_{\mathbb C}-\mathbb C^r\bigr)\in K^0(B)[[q]],
 \qquad
 \mathcal B_W(V;q)=\widehat A(V)\operatorname{ch}\bigl(\mathbb W_q(V)\bigr).
\end{equation}
Here $\operatorname{Sym}_t(E)=\sum_{j\ge0}t^j\operatorname{Sym}^j(E)$ extends multiplicatively to virtual bundles. Subtracting the rank ensures stability and $\mathcal B_{W,0}=1$. We write $\mathcal B_{W,r}=[\mathcal B_W]_r$ and use $[q^n]$ to extract the $n$th Fourier coefficient. Han et al.~\cite[\S4]{HanHuangLiuZhang2022} use the basic affine $E_8$ representation in modular cubic identities. Here the tangent twist recovers $\widehat A$ at $q=0$ and preserves half-index integrality at every order.

\begin{proposition}[Elliptic half-index and electric-charge density]\label{origin1538}
\label{prop:tate-e8-flux}
Take $V=TZ$ in~\eqref{eq:witten-k-series} for $Z,a$ as above.
\begin{enumerate}
\item \textbf{Integral half-index.} The twisted density
\begin{equation}\label{eq:tate-half-index-series}
 \mathscr J_{12}^{\mathrm{Tate}}(a;q)
 :=\tfrac12\Bigl[\mathcal B_W(TZ;q)
 \bigl(\operatorname{ch}(V_a)-248\bigr)\Bigr]_{12}
 =\tfrac16a^3+3a^2\mathcal B_{W,4}(q)+30a\mathcal B_{W,8}(q)
\end{equation}
satisfies $\langle\mathscr J_{12}^{\mathrm{Tate}}(a;q),[Z]\rangle\in\mathbb Z[[q]]$.
\item \textbf{Flux variation and cusp value.} The formal derivative
\begin{equation}\label{eq:tate-charge-series}
 \mathscr Q_8^{\mathrm{Tate}}(a;q)
 :=\partial_a\mathscr J_{12}^{\mathrm{Tate}}(a;q)
 =\tfrac12a^2+6a\mathcal B_{W,4}(q)+30\mathcal B_{W,8}(q)
\end{equation}
recovers the electric-charge density at the cusp,
\begin{equation}\label{eq:tate-charge-cusp}
 \mathscr Q_8^{\mathrm{Tate}}(a;0)=\Theta_8^{\mathbb Q}(a).
\end{equation}
\item \textbf{First Fourier coefficient.} Through first order in $q$ we obtain
\begin{equation}\label{eq:tate-charge-q1}
 \mathscr Q_8^{\mathrm{Tate}}(a;q)
 =\Theta_8^{\mathbb Q}(a)
 +q\Bigl(6ap_1+\tfrac54\bigl(p_1^2-4p_2\bigr)\Bigr)+O(q^2).
\end{equation}
\end{enumerate}
\end{proposition}
\begin{proof}
Since $\mathcal B_{W,0}(q)=1$, expanding the reduced character gives
\eqref{eq:tate-half-index-series}. Every coefficient of
$(V_a-248)\otimes\mathbb W_q(TZ)$ is the complexification of a virtual
real bundle. In dimension $12\equiv4\pmod8$ the chiral Dirac kernels for real twists are quaternionic, hence of even complex dimension. Thus each complex index is even.
Differentiation and $\mathcal B_W(TZ;0)=\widehat A(TZ)$
give~\eqref{eq:tate-charge-series}--\eqref{eq:tate-charge-cusp}.
Finally $[q]\mathbb W_q(TZ)=T_{\mathbb C}Z-\mathbb C^{12}$ has character
$p_1+\tfrac1{12}(p_1^2-2p_2)$ through degree eight. Multiplication by
$\widehat A$ gives $[q]\mathcal B_{W,4}=p_1$ and
$[q]\mathcal B_{W,8}=\tfrac1{24}(p_1^2-4p_2)$, proving~\eqref{eq:tate-charge-q1}.
\end{proof}

Subtracting the reference sector in~\eqref{eq:tate-charge-q1} leaves $6ap_1=12a\lambda$ at order $q$, so the reduced charge detects $B$ immediately. In the full charge the gravitational term can cancel this contribution, making higher orders essential.

\paragraph{The exact elliptic expansion.}\phantomsection\label{subsec:spin-string-isogeny-test}
We use the quasimodular $E_2=1-24S$ and modular $E_4=1+240T$, where $S=\sum_{n\ge1}\sigma_1(n)q^n$, $T=\sum_{n\ge1}\sigma_3(n)q^n$ and $\sigma_j(n)=\sum_{d\mid n}d^j$.

\begin{proposition}[The electric charge in terms of Eisenstein series]\label{origin1600}
\label{prop:charge-E2-E4}
Let $p_i=p_i(V)$ for a real bundle $V$.
\begin{enumerate}
\item \textbf{Witten character.} The components of~\eqref{eq:witten-k-series} in degrees four and eight are
\begin{align}
 \mathcal B_{W,4}(q)&=-\tfrac1{24}p_1E_2(q),
 \label{eq:A4-E2}\\
 \mathcal B_{W,8}(q)&=\tfrac1{1152}p_1^2E_2(q)^2
       +\tfrac1{2880}\bigl(p_1^2-2p_2\bigr)E_4(q).
 \label{eq:A8-E2-E4}
\end{align}
\item \textbf{Electric charge.} For the tangent bundle and a degree-four class $a$, the charge density is
\begin{equation}\label{eq:tate-charge-exact-E2}
\shadedequation{\displaystyle
 \mathscr Q_8^{\mathrm{Tate}}(a;q)
 =\tfrac12a^2-\tfrac14ap_1E_2
 +\tfrac5{192}p_1^2E_2^2
 +\tfrac1{96}\bigl(p_1^2-2p_2\bigr)E_4.}
\end{equation}
\item \textbf{String case.} For a String tangent bundle, or whenever $p_1$ vanishes rationally,
\begin{equation}\label{eq:tate-charge-string}
 \mathscr Q_8^{\mathrm{Tate}}(a;q)
 =\tfrac12a^2+30\widehat A_8 E_4(q).
\end{equation}
\end{enumerate}
\end{proposition}
\begin{proof}
By the splitting principle the nonzero Chern roots of $V_{\mathbb C}$ occur in pairs $\pm x$. Each pair contributes to the logarithm of the symmetric-power factor in~\eqref{eq:witten-k-series}
\[
 \sum_{n,r\ge1}\frac{q^{nr}}{r}\bigl(e^{rx}+e^{-rx}-2\bigr)
 =\sum_{m\ge1}\Bigl(\sigma_1(m)x^2+\tfrac1{12}\sigma_3(m)x^4\Bigr)q^m
 +O(x^6).
\]
The logarithm of the corresponding $\widehat A$ factor is
$-\tfrac1{24}x^2+\tfrac1{2880}x^4+O(x^6)$.
Summing over pairs and using $\sum_i x_i^2=p_1$ and
$\sum_i x_i^4=p_1^2-2p_2$ gives
\[
 \bigl[\log\mathcal B_W(V;q)\bigr]_{\le8}
 =-\tfrac1{24}p_1E_2(q)+\tfrac1{2880}\bigl(p_1^2-2p_2\bigr)E_4(q).
\]
Exponentiating adds half the square of the degree-four term in
degree eight, proving~\eqref{eq:A4-E2} and~\eqref{eq:A8-E2-E4}.
Substitution in~\eqref{eq:tate-charge-series} gives~\eqref{eq:tate-charge-exact-E2}.
For $p_1=0$ we have $\widehat A_8=-\tfrac1{1440}p_2$,
which gives~\eqref{eq:tate-charge-string}.
\end{proof}
\endgroup

On String backgrounds $p_1=0$, so by~\eqref{eq:tate-charge-exact-E2} only $30\widehat A_8 E_4$ can depend on the curve. This dependence obstructs a degree-zero lift when $\widehat A(X)\ne0$. In \S\ref{subsec:full-flux-isogeny-test} we isolate the $E_2$ terms on general Spin backgrounds.

\subsection{Integral quadratic refinement and scalar lifting}
\label{subsec:integral-tate-quadratic-charge}
Despite the fractions in~\eqref{eq:tate-charge-exact-E2}, the charge is integral at every order and retains the classical polarization.

\begin{theorem}[Integral Tate-valued quadratic refinement]\label{origin1657}
\label{thm:integral-tate-quadratic}
Let $X$ be a closed Spin eight-manifold, $\lambda=\tfrac12p_1(TX)$,
and $a,b\in H^4(X;\mathbb Z)$. Then
$Q_X(a;q):=\big\langle\mathscr Q_8^{\mathrm{Tate}}(a;q),[X]\big\rangle$
belongs to $\mathbb Z[[q]]$. With $q_X$ as in
Proposition~\ref{prop:spin-charge}, its reduced series and polarization are
\begin{equation}\label{eq:integral-tate-quadratic}
\shadedequation{\displaystyle
 \overline Q_X(a;q)=Q_X(a;q)-Q_X(0;q)
 =q_X(a)+12\langle a\lambda,[X]\rangle
 \sum_{n\ge1}\sigma_1(n)q^n,}
\end{equation}
\begin{equation}\label{eq:tate-quadratic-polarization}
\shadedequation{\displaystyle
 Q_X(a+b;q)-Q_X(a;q)-Q_X(b;q)+Q_X(0;q)
 =\langle ab,[X]\rangle.}
\end{equation}
\end{theorem}
\begin{proof}
Subtracting the reference charge in~\eqref{eq:tate-charge-exact-E2} as in~\cite[\S7]{SatiKSpin} gives
$\overline Q_X(a;q)=\tfrac12\langle a^2-a\lambda E_2(q),[X]\rangle$.
Expanding $E_2$ gives~\eqref{eq:integral-tate-quadratic}. Its constant
term is integral by Proposition~\ref{prop:spin-charge}, and the reference
series is integral by the twisted Spin Dirac index theorem,
\[
 Q_X(0;q)=30\big\langle[\mathcal B_W(TX;q)]_8,[X]\big\rangle
 =30\operatorname{Ind}_{\mathbb C}\bigl(D_X\otimes\mathbb W_q(TX)\bigr).
\]
Linearity of the positive-order terms in~\eqref{eq:integral-tate-quadratic} and the classical polarization~\eqref{eq:spin-cross-effect} give~\eqref{eq:tate-quadratic-polarization}.
\end{proof}

All reduced corrections are linear in $B=\langle a\lambda,[X]\rangle$, so only the constant terms are quadratic.

\begin{proposition}[Scalar lifting criteria for the reduced and full charges]\label{origin1714}\label{prop:scalar-obstruction}
In Theorem~\ref{thm:integral-tate-quadratic} take $m\in\mathbb Z\setminus\{0\}$ and $B,L,P$ as in~\eqref{eq:intro-scalar-defect}. In degree zero the criteria below apply to $\Phi$ and $\chi$ in~\eqref{eq:chi-definition} for both $\mathrm{tmf}$ and $\mathrm{TMF}$.
\begin{enumerate}
\item \textbf{Reduced charge.} $m\overline Q_X(a;q)$ lifts exactly when $B=0$, detected at order $q$.
\item \textbf{Full charge.} $mQ_X(a;q)$ lifts exactly when $B=L=P=0$.
\item \textbf{Detection by three Fourier coefficients.} For $C_n=[q^n]Q_X(a;q)$, with the all-zero gcd taken as zero,
\[
 \gcd_{n\ge1}C_n=\gcd(C_1,C_2,C_3)=\gcd\bigl(12B+5(L-P),30(4L-P),120L\bigr).
\]
Thus $C_1,C_2,C_3$ generate the ideal of all $C_n$ with $n\ge1$ and detect constancy modulo every $N\ge1$.
\end{enumerate}
\end{proposition}
\begingroup
\setlength{\abovedisplayskip}{4pt plus 1pt minus 2pt}
\setlength{\belowdisplayskip}{4pt plus 1pt minus 2pt}
\setlength{\belowdisplayshortskip}{3pt minus 1pt}
\begin{proof}
\emph{The degree-zero Tate image.} The connective image is $\mathbb Z$. We need all weights for the sphere obstruction in \S\ref{sec:canonical-tmf-twist}. With $c_4,c_6,\Delta$ of weights $4,6,12$, respectively, the Hopkins--Mahowald basis of $\chi_*(\pi_{2w}\mathrm{TMF})$ in complex Bott coordinates is~\cite[Prop.~4.6]{Hopkins2002}, \cite[Fact~3.24]{TY2023},
\begin{equation}\label{eq:integral-image}
 a_{i,j,k}c_4^ic_6^j\Delta^k,\qquad
 a_{i,j,k}=\begin{cases}
 \displaystyle\frac{24}{\gcd(24,k)},&i=j=0,\\[4pt]
 2,&j=1,\\[2pt]
 1,&i>0,\ j=0,
 \end{cases}
\end{equation}
where $4i+6j+12k=w$, $i\ge0$, $j\in\{0,1\}$ and $k\in\mathbb Z$.
At $w=0$, complexification preserves coefficients and $j=0$, $i=-3k$. Thus the image is $\mathbb Z[c_4^3/\Delta]$. Since $c_4^3/\Delta=q^{-1}+744+O(q)$, only constants are regular at the cusp. A nonzero multiple lifts exactly when the series is constant, proving (i) by~\eqref{eq:integral-tate-quadratic}.

\emph{Finite detection.} For (ii)--(iii) we choose integral series with a unimodular coefficient matrix. By~\eqref{eq:tate-charge-exact-E2},
\[
\begin{aligned}
 Q_X(a;q)-Q_X(a)
 &=(12B-5L)S+60LS^2+5(2L-P)T\\
 &=\bigl(12B+5(L-P)\bigr)S+30(4L-P)\,\bigl(\tfrac16(T-S)\bigr)
 +120L\,\bigl(\tfrac1{12}(6S^2-T+S)\bigr).
\end{aligned}
\]
These series are integral since $d^3-d$ is $6$ modulo $12$ for $d\equiv2\pmod4$ and zero otherwise. Such divisors of $2n$ correspond to odd divisors of $n$, whose number has parity $\sigma_1(n)$. Thus $T-S\equiv6S(q^2)\equiv6S^2\pmod{12}$ by squaring modulo two. In particular,
\[
\scalebox{.87}{$\displaystyle  \begin{pmatrix}C_1\\C_2\\C_3\end{pmatrix}
 =\begin{pmatrix}1&0&0\\3&1&0\\4&4&1\end{pmatrix}
 \begin{pmatrix}12B+5(L-P)\\30(4L-P)\\120L\end{pmatrix}.$}
\]
The determinant is one, so the first three coefficients generate the same ideal as the three multipliers and hence as all $C_n$ with $n\ge1$. This proves (iii). The ideal vanishes exactly when $B=L=P=0$, giving (ii).
\end{proof}
To see sharpness, observe that the Spin background in the proof of Corollary~\ref{cor:sharp-string-threshold} has $C_1=C_2=0$ but $C_3=230400$.\par
\smallskip\noindent\textbf{Classical and elliptic charges on $\mathbb HP^2$.}\enspace
Here $H^2(X;\mathbb Z/2)=0$ implies that $X$ is Spin, and $p(TX)=1+2u+7u^2$ for $u=\lambda$, $\int_X u^2=1$~\cite{HirzebruchBergerJung}. At $a=0$ the reduced series vanishes and the full series starts with $-30q$. At $a=u$ the classical charge vanishes, yet $12q$ and $-18q$ obstruct the reduced and full scalar lifts, respectively~\eqref{eq:hp2-tate-charge}. \S\S\ref{sec:spinrigidity} and~\ref{sec:mstring} use this example to detect changes of twist via the M-string.

\medskip\noindent\textbf{Geometric realization of the flux variation.}\enspace
One flux unit on $S^4$ realizes the formal derivative in~\eqref{eq:tate-charge-series} and gives the index used in \S\S\ref{sec:canonical-tmf-twist}--\ref{sec:triality} for the flux twist and real charge. For $b\in H^4(Z;\mathbb Z)$ on a closed Spin twelve-manifold set
\[
 \mathcal I_Z(b;q)
 :=\big\langle\mathscr J_{12}^{\mathrm{Tate}}(b;q),[Z]\big\rangle
 =\tfrac12\operatorname{Ind}_{\mathbb C}
 \bigl(D_Z\otimes(V_b-248)\otimes\mathbb W_q(TZ)\bigr).
\]

\smallskip
\begin{theorem}[Twelve-dimensional $E_8$ index realization]\label{origin1753}
\label{thm:tate-charge-index-difference}
Let $X$ be a closed Spin eight-manifold, $a\in H^4(X;\mathbb Z)$,
and $Z=X\times S^4$ with the product Spin structure. Let
$u\in H^4(S^4;\mathbb Z)$ satisfy $\int_{S^4}u=1$. Writing tildes for pullbacks to $Z$, we have at every Fourier order
\begin{equation}\label{eq:charge-index-difference}
\shadedequation{\displaystyle
 Q_X(a;q)
 =\mathcal I_Z(\widetilde a+\widetilde u;q)
 -\mathcal I_Z(\widetilde a;q)
 =\mathcal I_Z(\widetilde a+\widetilde u;q)\in\mathbb Z[[q]].}
\end{equation}
\end{theorem}
\begin{proof}
Stable triviality of $TS^4$ gives
$\mathcal B_W(TZ;q)=\pi_X^*\mathcal B_W(TX;q)$. We now omit pullback symbols.
Since $u^2=0$, the Taylor expansion in $u$ terminates after the
linear term,
\[
 \mathscr J_{12}^{\mathrm{Tate}}(a+u;q)
 -\mathscr J_{12}^{\mathrm{Tate}}(a;q)
 =u\,\partial_a\mathscr J_{12}^{\mathrm{Tate}}(a;q)
 =u\,\mathscr Q_8^{\mathrm{Tate}}(a;q).
\]
Integrating over the sphere and then over $X$ proves the first equality.
The density at $\widetilde a$ is pulled back from $X$ and hence
vanishes in degree twelve. This proves the second equality.
\end{proof}

\begin{corollary}[Index polarization and reference sector]\label{origin1809}
\label{cor:index-level-polarization}
In Theorem~\ref{thm:tate-charge-index-difference}, the second difference isolates the interaction of fluxes $a,b\in H^4(X;\mathbb Z)$ and recovers their intersection pairing,
\begin{equation}\label{eq:index-level-polarization}
 \mathcal I_Z(\widetilde a+\widetilde b+\widetilde u;q)
 -\mathcal I_Z(\widetilde a+\widetilde u;q)
 -\mathcal I_Z(\widetilde b+\widetilde u;q)
 +\mathcal I_Z(\widetilde u;q)
 =\langle a\smile b,[X]\rangle,
\end{equation}
where $\mathcal I_Z(\widetilde u;q)
=30\operatorname{Ind}_{\mathbb C}\bigl(D_X\otimes\mathbb W_q(TX)\bigr)$.
\end{corollary}
\begin{proof}
Substitute~\eqref{eq:charge-index-difference} in~\eqref{eq:tate-quadratic-polarization}
and use the value of $Q_X(0;q)$ from Theorem~\ref{thm:integral-tate-quadratic}.
\end{proof}

By polarizing the charge, we cancel the reference term and the linear contributions in~\eqref{eq:integral-tate-quadratic} and recover the intersection pairing. This pairing, like the numerical index itself, depends only on the rational images of the flux classes and is therefore unchanged by torsion shifts or by a change of differential refinement.

\endgroup
\section{Integral modifications of the Witten twist and String rigidity}\label{sec:spinrigidity}

How much of the scalar obstruction in \S\ref{sec:mtheory-benchmark} depends on the Witten twist? We vary the tangent factor in the index, keeping the flux and adjoint $E_8$-bundle fixed. The Witten genus refines canonically to $\mathrm{tmf}$ on String backgrounds, where $\lambda=\tfrac12p_1$ is trivialized~\cite{AHRString}. M-theory also allows Spin backgrounds with $\lambda\ne0$~\cite[\S2.2]{SatiE8String}.

For normalized stable integral multiplicative twists, we compare rational characters on String bundles at every Fourier order. Agreement through degree eight preserves the reduced lifting criterion and through degree twelve both criteria. These sharp bounds lead to uniqueness under agreement in all degrees.

\subsection{Nonuniqueness of the elliptic refinement}\label{subsec:spin-ambiguity}
A real $K$-theory series with constant term the trivial line preserves the classical charge. If its higher coefficients have virtual rank zero, it also preserves polarization.

\begin{proposition}[Classical charge and polarization do not determine the elliptic refinement]\label{origin1843}
\label{prop:tate-refinement-nonuniqueness}
In the setting of Corollary~\ref{cor:index-level-polarization}, let
$\mathcal E(q)\in 1+qKO^0(X)[[q]]$ have rank series $1$ on each component. Define
\[
 Q_X^{\mathcal E}(a;q)=\tfrac12\operatorname{Ind}_{\mathbb C}
 \Bigl(D_Z\otimes\bigl(V_{a+u}-248\bigr)\otimes
 c\bigl(\pi_X^*\mathcal E(q)\bigr)\Bigr),
\]
where $c$ denotes complexification. This integral series has the classical limit~\eqref{eq:spin-full-charge} and polarization~\eqref{eq:tate-quadratic-polarization}, yet even its first reduced Fourier coefficient can depend on $\mathcal E$.
\end{proposition}
\begin{proof}
Quaternionic parity gives integrality as in Proposition~\ref{prop:tate-e8-flux}. Write $\operatorname{Ph}=\operatorname{ch}\circ c$ for the Pontrjagin character. Extracting the coefficient of $u$ in $\tfrac12(\operatorname{ch}(V_{a+u})-248)$ integrates over $S^4$ as in Theorem~\ref{thm:tate-charge-index-difference}, giving
\[
 Q_X^{\mathcal E}(a;q)=
 \Big\langle\Big[\widehat A(TX)\operatorname{Ph}(\mathcal E(q))
 \bigl(\tfrac12a^2+6a+30\bigr)\Big]_8,[X]\Big\rangle .
\]
Rank one fixes the quadratic term, but the degree-four character changes the linear term. For the real Witten twist $\mathcal E_W$ underlying~\eqref{eq:witten-k-series}, put $\mathcal E'_W=\mathcal E_W(1+q(TX-\mathbb R^8))$. This adds $qp_1(TX)$ in degree four. Writing $\overline Q_X^{\mathcal E}(a;q)=Q_X^{\mathcal E}(a;q)-Q_X^{\mathcal E}(0;q)$ gives
\begin{equation}\label{eq:tate-nonuniqueness-flux}
 \overline Q_X^{\mathcal E'_W}(a;q)-\overline Q_X^{\mathcal E_W}(a;q)
 =6q\langle ap_1(TX),[X]\rangle .
\end{equation}
On $K3\times S^4$ with $a$ the sphere generator, $\int_{K3}p_1=-48$. The first reduced coefficient doubles from $-288$ to $-576$ at fixed classical charge and polarization.
\end{proof}

\paragraph{Whitney multiplicativity.}
Tangent bundles split on products of backgrounds, motivating $M(V\oplus W)=M(V)M(W)$ for the correction. With $\widetilde V=V-\operatorname{rank}V$, the obstruction for $M'(V)=1+q\widetilde V$ is the cross term $M'(V)M'(W)-M'(V\oplus W)=q^2\widetilde V\widetilde W$. For the two quaternionic Hopf lines on $S^4\times S^4$, the product has nonzero degree-eight character $p_1(V)p_1(W)$.

Since $p_1$ is additive and vanishes on String bundles, exponentiation gives a multiplicative correction preserving String values. Initially $h\in q\mathbb Q[[q]]$ is arbitrary with zero constant term to preserve the classical limit. Set
\begin{equation}\label{eq:spin-extension-family}
 \mathcal B_h(V;q)=\mathcal B_W(V;q)\exp\bigl(h(q)p_1(V)\bigr).
\end{equation}
For $\mathscr Q_{8,h}=\tfrac12a^2+6a[\mathcal B_h]_4+30[\mathcal B_h]_8$ on $TX$, define
\[
 Q_{X,h}(a;q)=\big\langle\mathscr Q_{8,h}(a;q),[X]\big\rangle,\qquad
 \overline Q_{X,h}(a;q)=Q_{X,h}(a;q)-Q_{X,h}(0;q).
\]
The subscript $W$ denotes $h=0$, so $Q_{X,W}=Q_X$ and $\overline Q_{X,W}=\overline Q_X$.
\Needspace{5\baselineskip}
\begin{proposition}[Effect of the Spin correction on the elliptic charge]\label{origin1911}
\label{prop:spin-cubical-ambiguity}
The modification~\eqref{eq:spin-extension-family} preserves the classical charge, the rational characteristic series on String bundles and the polarization. In~\eqref{eq:tate-charge-exact-E2} it acts by $E_2\mapsto E_2-24h$ at fixed $E_4$, giving
\begin{equation}\label{eq:spin-extension-charge-shift}
 \mathscr Q_{8,h}(a;q)-\mathscr Q_{8,W}(a;q)
 =6ap_1h-\tfrac54p_1^2E_2h+15p_1^2h^2 .
\end{equation}

\end{proposition}
\begin{proof}
At the cusp $h=0$, and on String bundles $p_1=0$. By~\eqref{eq:A4-E2}--\eqref{eq:A8-E2-E4}, multiplying by $\exp(hp_1)$ changes the logarithm through degree eight to
\[
 -\tfrac1{24}p_1(E_2-24h)+\tfrac1{2880}(p_1^2-2p_2)E_4 .
\]
Exponentiation gives the substitution and hence~\eqref{eq:spin-extension-charge-shift}. The change is affine in $a$, so polarization is fixed.
\end{proof}

\smallskip\noindent\emph{Relation to cubical structures.}
In the cubical description of elliptic orientations~\cite{AHS2001}, consider a normalized root factor $F$ in an additive rational coordinate. Its multiplicative third difference is
\[
 \delta^3 F(x,y,z)=
 \frac{F(x+y+z)F(x)F(y)F(z)}{F(x+y)F(x+z)F(y+z)F(0)} .
\]
Replacing $F(t)$ by $F(t)\exp(ht^2)$ leaves this expression unchanged because the additive third difference of $ht^2$ vanishes. A global theta section fixes this ambiguity in \S\ref{subsec:theta-normalization}. The mixed term in~\eqref{eq:spin-extension-charge-shift} already detects $h$ on a single background.

\begin{corollary}[Determining the Spin correction on $\mathbb HP^2$]\label{origin2014}
\label{cor:hp2-spin-ambiguity}
On $X=\mathbb HP^2$ the reduced charge at $u=\lambda(TX)$
determines the entire series $h$ by
\begin{equation}\label{eq:hp2-separates-spin-extension}
 \shadedequation{\displaystyle  \overline Q_{\mathbb HP^2,h}(u;q)
 =\overline Q_{\mathbb HP^2,W}(u;q)+12h(q)
 =12(S+h)=\tfrac12(1-E_2+24h).}
\end{equation}
\end{corollary}
\begin{proof}
Subtracting the reference sector in~\eqref{eq:spin-extension-charge-shift} leaves only the mixed term,
whose integral is $12h\langle a\lambda,[X]\rangle$. On $\mathbb HP^2$ the choice $a=u$
makes this pairing equal to $\langle u^2,[X]\rangle=1$.
Now apply~\eqref{eq:integral-tate-quadratic}.
\end{proof}

Thus $h=\tfrac1{12}\overline Q_{\mathbb HP^2,h}(u;q)-S$. For integral modifications, dividing the positive-order coefficients of the reduced charge by twelve gives the relative Pfaffian exponents of Theorem~\ref{thm:boundary-fourier}. The example following Remark~\ref{rem:boundary-cancellation} shows how higher-degree modifications can preserve these exponents while changing the full elliptic charge.

\begingroup
\setlength{\abovedisplayskip}{4pt plus 1pt minus 2pt}
\setlength{\belowdisplayskip}{4pt plus 1pt minus 2pt}
\setlength{\belowdisplayshortskip}{3pt minus 1pt}
\subsection{Integral modifications and sharp rigidity thresholds}\label{subsec:integral-modifications}
Lemma~\ref{lem:spinprimitive} classifies rational corrections and Theorem~\ref{thm:spinfinite} determines which admit integral realizations. To couple the Dirac operator to the correction we need virtual real bundles at each Fourier order. For a complex line $L$ with $x=c_1(L)$, the reduced real plane $L_{\mathbb R}-2$ supplies an integral coordinate with character $z=e^x+e^{-x}-2=x^2+\tfrac1{12}x^4+O(x^6)$.

For arbitrary rank we need classes representing the elementary symmetric functions of the $z_i$. Using total exterior powers, put $e_j(V)=[t^j]\lambda_{\eta(t)}(\widetilde V)$ with $\eta=t(1+\eta)^2$ in $t\mathbb Z[[t]]$. Each root pair $\pm x$ contributes
\[
 \frac{(1+\eta e^x)(1+\eta e^{-x})}{(1+\eta)^2}
 =1+tz,\qquad t=\frac{\eta}{(1+\eta)^2},
\]
and a zero root contributes $1$. For $F(z;q)\in\mathbb Z[[q]][z]$ of
degree at most $d$ with $F(0;q)=F(z;0)=1$, each $[q^n]\prod_i F(z_i;q)$
is a stable symmetric polynomial of degree at most $dn$. Replacing its
elementary symmetric functions by the $e_j(V)$ gives a stable rank-one
series in real $K$-theory. The Whitney sum formula for $\lambda_\eta$ makes it multiplicative.

\smallskip\noindent\emph{The first integrality obstruction.}
Inverting gives $x^2=z-\tfrac1{12}z^2+O(z^3)$. Modulo $z^3$ we obtain
\[
 e^{qx^2}\equiv1+qz+(\tfrac12q^2-\tfrac1{12}q)z^2,\qquad
 e^{12qx^2}\equiv1+12qz+(72q^2-q)z^2 .
\]
The first has a nonintegral coefficient at $qz^2$. The second is integral through degree eight and shifts~\eqref{eq:hp2-separates-spin-extension} by $144q$.

We require a single correction $M$ to the real Witten twist on Spin bundles of every rank over arbitrary bases, stable under adding trivial summands. Normalization, rank one and multiplicativity give
\[
 M\in1+qKO^0(B\mathrm{Spin})[[q]],\qquad
 M|_*=1,\qquad
 \mu^*M=\operatorname{pr}_1^*M\,\operatorname{pr}_2^*M ,
\]
where $\mu$ is Whitney sum. For $i:B\mathrm{String}\to B\mathrm{Spin}$,
\emph{String agreement through degree $4d$} means
$[i^*\operatorname{Ph}(M)]_{\le4d}=1$ in rational cohomology at
every Fourier order, with higher cohomological degrees unrestricted.

\begin{lemma}[Rational classification of multiplicative Spin corrections]\label{origin2073}\label{lem:spinprimitive}
For a normalized stable multiplicative modification $M$ with String
agreement through degree $4d$, $d\ge1$, there is a unique
$h\in q\mathbb Q[[q]]$ such that
\[
 \bigl[\operatorname{Ph}(M)\bigr]_{\le4d}
 =\bigl[\exp(hp_1)\bigr]_{\le4d}.
\]
Under agreement in all degrees the identity holds in the product over cohomological degrees.
\end{lemma}
\begin{proof}
The logarithm of $\operatorname{Ph}(M)$ is primitive, i.e., additive under Whitney sum.
Over $\mathbb Q$ the power sums $s_j=\sum_i x_i^{2j}$ are primitive
polynomial generators. An additive polynomial in them is linear,
so the degree-$4j$ term of the logarithm is a multiple of $s_j$.
Rational String restriction kills $p_1$ and leaves $p_2,p_3,\ldots$
algebraically independent. For $j\ge2$ the term $(-1)^{j-1}jp_j$
of $s_j$ survives. Thus only $s_1=p_1$ can occur in the prescribed
range, and its coefficient determines $h$ in every truncation.
\end{proof}

To detect denominators, we descend $M$ from $B\mathrm{Spin}$ to $BSO$ and then restrict to the universal oriented two-plane. For $p:B\mathrm{Spin}\to BSO$ the stable degree-zero rings, completed by weight, satisfy~\cite[\S4, (10) and text before Thm.~1.2]{LauresSpin}
\[
 KO^0(B\mathrm{Spin})\xleftarrow{p^*\;\cong}KO^0(BSO)
 \cong\prod_{w\ge0}\mathbb Z[\pi_1,\pi_2,\ldots]_w,\qquad
 \mathrm{wt}(\pi_j)=j .
\]
Indeed, the factor in that formula is $1-t(1-L)(1-L^{-1})=1+t(L+L^{-1}-2)$, so $\pi_j=e_j$ of \S\ref{subsec:integral-modifications}. Since $\operatorname{Ph}(\pi_j)$ starts with $p_j$, a nonzero series of lowest weight $w$ has nonzero degree-$4w$ character by algebraic independence. Thus $\operatorname{Ph}$ is injective.

Now restrict the descended classes to $BSO(2)$. For $V=L_{\mathbb R}$, $\Lambda^2 V=1$ gives $\lambda_\eta(V-2)=1+t(V-2)$, so only $\pi_1$ survives, with character $z$. Each coefficient is integral in $z$. Since $p$ has rationally acyclic fiber $B\mathbb Z/2$, Lemma~\ref{lem:spinprimitive} identifies the plane character with $\exp(hx^2)$ modulo $z^{d+1}$.

\begin{theorem}[Sharp divisibility for integral Spin extensions]\label{origin2113}\label{thm:spinfinite}
Let $d\ge1$. Among globally defined, normalized, stable multiplicative
classes $M\in1+qKO^0(B\mathrm{Spin})[[q]]$ with String agreement
through degree $4d$, the parameters of Lemma~\ref{lem:spinprimitive}
are exactly
\[
 \shadedequation{\displaystyle
 h\in D_d q\mathbb Z[[q]],\qquad
 D_d=\operatorname{lcm}_{1\le j\le d}
 \left(\tfrac12 j^2\tbinom{2j}{j}\right).}
\]
Each $[q^n]h$ varies independently in $D_d\mathbb Z$ for $n\ge1$. Here $D_1=1$, $D_2=12$, $D_3=180$, $D_4=5040$.
\end{theorem}
\begin{proof} We compute denominators before and after exponentiation, then construct the twists.\par\smallskip\noindent
\emph{(i) Denominators of the inverse coordinate.}
Write $x^2=L_0(z)=\sum_{j\ge1}a_jz^j$. Since $z=2\cosh x-2$, we have $(z')^2=z(z+4)$ and $z''=z+2$. Differentiating $L_0(z(x))=x^2$ twice gives $z(z+4)L_0''+(z+2)L_0'=2$. Hence $a_1=1$ and
\[
 2(j+1)(2j+1)a_{j+1}=-j^2a_j,\qquad
 a_j=\frac{2(-1)^{j-1}}{j^2\binom{2j}{j}} .
\]
The central binomial coefficient is even, so $D_d$ clears exactly the
denominators through $j=d$.

\smallskip\noindent\emph{(ii) Integrality after exponentiation.}
We next show that the same multiplier clears the denominators arising from exponentiation. Put $b_j=D_da_j$ for $j\le d$. For each prime $p$, Legendre's formula
gives $v_p\binom{2pj}{pj}=v_p\binom{2j}{j}$ and hence
$v_p(a_{pj})=v_p(a_j)-2$. If $jm\le d$ and $p\mid m!$, then $pj\le d$,
so $v_p(b_j)=v_p(b_{pj})+2\ge2$. These factors absorb the denominator $m!$ since
$v_p(b_j^m/m!)\ge 2m-(m-1)>0$. For $h=D_dg$ with $g\in q\mathbb Z[[q]]$,
each factor of $\prod_{j=1}^d\exp(gb_jz^j)$ is therefore integral modulo $z^{d+1}$.

\smallskip\noindent\emph{(iii) Necessity and global realization.}
Conversely, suppose the plane character is integral. Induct on $N\ge1$,
writing $h_{<N}=\sum_{i<N}h_iq^i$ for $h_i=[q^i]h$.
By induction $h_{<N}$ is divisible by $D_d$, so multiplying by
$\exp(-h_{<N}L_0)$ preserves integrality by the preceding argument.
The coefficient of $q^N$ is now $h_N L_0$ modulo $z^{d+1}$.
Thus $h_Na_j\in\mathbb Z$ for every $j\le d$, forcing $D_d\mid h_N$.
To realize each allowed $h$ globally, take the degree-$d$ truncation $F$ of $\exp(hL_0(z))$. It
satisfies $F(0;q)=F(z;0)=1$. The integral root construction in \S\ref{subsec:integral-modifications} yields a global multiplicative class. Through degree $4d$
its logarithmic character is $h\sum_i x_i^2=hp_1$, which vanishes
on $B\mathrm{String}$.
\end{proof}

By Corollary~\ref{cor:hp2-spin-ambiguity}, each coefficient of $q^n$ ($n\ge1$) in the reduced charge on $\mathbb HP^2$ at $a=\lambda$ can shift by exactly the multiples of $12D_d$. Higher-degree agreement thus constrains the eight-dimensional charge.

\begin{corollary}[Uniqueness of the integral Witten twist]\label{origin2126}
\label{thm:spinrigid}
A normalized stable multiplicative modification $M$ as in
Theorem~\ref{thm:spinfinite} with String agreement in all degrees
equals $1$ in $KO^0(B\mathrm{Spin})[[q]]$. 
\end{corollary}
\begin{proof}
The degree-four term fixes $h$ for all $d$. Theorem~\ref{thm:spinfinite} gives
$h\in D_dq\mathbb Z[[q]]$ for every $d$. Taking $j=2^r$ in the valuation
formula above gives $v_2(a_{2^r})=-2r$. Thus each coefficient of $h$
is divisible by every power of two and vanishes. Lemma~\ref{lem:spinprimitive}
and character injectivity then give $M=1$.
\end{proof}

\linespread{0.94}\selectfont
This rigidity concerns the stable multiplicative $KO$-class on all Spin bundles. Coherent and differential refinements remain open.
\paragraph{The effect on the charge.}
The thresholds differ because gravity can cancel the mixed term only in the full charge. For the Witten twist multiplied by $M(TX)$ write $Q_X^M,\overline Q_X^M$ for the full and reduced charges, using $S,T$ from \S\ref{subsec:tate-index-flux} and $B,L,P$ from Proposition~\ref{prop:scalar-obstruction}.

\Needspace{11\baselineskip}
\begin{corollary}[Stability of the scalar criteria]\label{origin2171}
\label{cor:stable-scalar}
For $M$ as in Theorem~\ref{thm:spinfinite}, $0\ne m\in\mathbb Z$ and either character of Proposition~\ref{prop:scalar-obstruction}, the following hold for all $(X,a)$.
\begin{enumerate}
\item \textbf{Reduced charge.} With String agreement through degree eight, $m\overline Q_X^M(a;q)$ lifts exactly when $B=0$.
\item \textbf{Full charge.} With agreement through degree twelve, $mQ_X^M(a;q)$ lifts exactly when $B=L=P=0$.
\end{enumerate}
It suffices to check vanishing over $\mathbb Z$ at $q$ in \textup{(i)} and at $q,q^2,q^3$ in \textup{(ii)}.
\end{corollary}
\begin{proof}
By Proposition~\ref{prop:scalar-obstruction} lifting amounts to constancy. Put $s=S+h$, with $h$ from Lemma~\ref{lem:spinprimitive}. Reference subtraction removes the degree-eight term of $\operatorname{Ph}(M)$, leaving
$\overline Q_X^M(a;q)=q_X(a)+12Bs$.
Since $D_2=12$, $[q]s\equiv1\pmod{12}$. Thus the first coefficient vanishes exactly when $B=0$.

Through degree eight, $\operatorname{Ph}(M)$ agrees with $\exp(hp_1)$, so Proposition~\ref{prop:spin-cubical-ambiguity} replaces $E_2$ by $1-24s$ at fixed $E_4$,
\[
 Q_X^M(a;q)-Q_X(a)=(12B-5L)s+60Ls^2+5(2L-P)T .
\]
Degree-twelve agreement gives $h\in180q\mathbb Z[[q]]$ by Theorem~\ref{thm:spinfinite} since $D_3=180$. Thus
\[
 A_h=\bigl([q^i]s,\,[q^i]s^2,\,[q^i]T\bigr)_{1\le i\le3}
 \equiv\scalebox{0.9}{$\begin{pmatrix}1&0&1\\3&1&9\\4&6&28\end{pmatrix}$}
 \pmod{180}.
\]
Since $\det A_h\equiv-12\not\equiv0\pmod{180}$, the columns are independent over $\mathbb Q$. Thus vanishing through $q^3$ forces
$12B-5L=60L=5(2L-P)=0$,
giving $B=L=P=0$. The converse follows from the same formula.
\end{proof}

\smallskip\noindent\emph{Exact vanishing and congruences.}
On $K3\times S^4$ with $a$ the sphere generator, the nonconstant part is $-288(S+h)$. Since $288$ and $D_3=180$ are units modulo seven, Theorem~\ref{thm:spinfinite} lets us cancel any initial segment modulo seven while leaving the next term nonzero. Congruences can therefore require arbitrarily many coefficients.

\endgroup
\begin{corollary}[Sharpness of the two thresholds]\label{origin2210}
\label{cor:sharp-string-threshold}
For normalized stable integral multiplicative corrections the least String agreement degrees guaranteeing Corollary~\ref{cor:stable-scalar}(i) and (ii) universally are eight and twelve, respectively.
\end{corollary}
\begin{proof} Lowering each threshold by four allows us to remove a Witten obstruction.
\par\smallskip\noindent
\emph{Reduced charge.} The integral root factor $1-Sz$ defines $M_*(V)=\sum_{j\ge0}(-S)^je_j(V)$, finite at each Fourier order. It agrees on String bundles through degree four. Its degree-four character $-Sp_1$ gives $s=0$, so $\overline Q_X^{M_*}(a;q)=q_X(a)$ even on $\mathbb HP^2$ with $a=\lambda$ and $B=1$.
\par\smallskip
\noindent\emph{Full charge.} To make $s,s^2,T$ dependent, solve $s=T-6s^2$ recursively in $q\mathbb Z[[q]]$. Since $T\equiv S+6S^2\pmod{12}$ by Proposition~\ref{prop:scalar-obstruction}, uniqueness modulo $12$ gives $h=s-S\in12q\mathbb Z[[q]]$. Theorem~\ref{thm:spinfinite} realizes $h$ with degree-eight agreement. Then
\[
 Q_X^M(a;q)-Q_X(a)=(12B+5L-5P)s+30(4L-P)s^2 .
\]
Since $s=q+O(q^2)$, this vanishes exactly when $P=4L$, $B=\tfrac54 L$. Then $1440\widehat A=7L-P=3L$, so $\widehat A=4$ requires $L=1920$. Start with $K3\times K3$, where $\widehat A=4$ and $L=1152$. Each connected sum with $\mathbb HP^2$ increases $L$ by one at fixed $\widehat A$, so we take $768$ copies.
For $a=-100v$, with $v$ the first $K3$ orientation class extended by zero, $(B,L,P)=(2400,1920,7680)$. Thus $Q_X^M(a;q)=-1080$ but $Q_X(a;q)=-1080+230400q^3+O(q^4)$, so two coefficients do not suffice for the Witten twist. Both thresholds are sharp since rational Pontrjagin characters occur only in degrees divisible by four.
\end{proof}

\subsection{Theta normalization and modular characterization}\label{subsec:theta-normalization}

\begingroup
\setlength{\abovedisplayskip}{4pt plus 1pt minus 2pt}\setlength{\belowdisplayskip}{4pt plus 1pt minus 2pt}\setlength{\belowdisplayshortskip}{3pt minus 1pt}
A global theta section resolves the remaining ambiguity through its translation laws. Through degree eight, modular weights suffice. For the Tate sigma orientation see~\cite{AHS2001,AHS2004,Hopkins2002} and for localization and the complex String pushforward see~\cite{BEExpansion,BELocalization,BEIndex}.

Fix $0<|q|<1$, choose $\ell$ with $e^\ell=q$, and write $t=e^x$.
On $E_q=\mathbb C^\times/q^{\mathbb Z}$ with identity $e$, take
the line $\mathcal O([e])$ rigidified at $e$. In the Tate product
frame normalize the odd section with divisor $[e]$ by $\sigma'(0;q)=1$.

\begin{lemma}[Normalized theta section]\label{origin2253}
\label{prop:tate-theta-selection}
The prescribed divisor and transformation laws determine the section up to scale, and $\sigma'(0;q)=1$ fixes the scale. The germ
$F_W=x/\sigma$ at $x=0$ and its logarithm satisfy
\begin{equation}\label{eq:tate-sigma-root-selection}
 F_W(x;q)=\tfrac12\,\frac{x}{\sinh\bigl(\tfrac12 x\bigr)}
 \prod_{n\ge1}\frac{(1-q^n)^2}{(1-q^ne^x)(1-q^ne^{-x})},
\end{equation}
\begin{equation}\label{eq:tate-sigma-log-selection}
 \log F_W(x;q)=-\tfrac{1}{24}E_2(q)x^2
 +\tfrac{1}{2880}E_4(q)x^4+O(x^6).
\end{equation}
In the family~\eqref{eq:spin-extension-family}, agreement with this
root as a formal series forces $h=0$.
\end{lemma}
\begin{proof}
For the product in~\eqref{eq:tate-sigma-root-selection}, $\sigma=x/F_W$ is odd with simple zeros on the period lattice and $\sigma'(0;q)=1$. Reindexing gives $\sigma(x+2\pi i)=-\sigma(x)$ and $\sigma(x+\ell)=-e^{-x-\tfrac12\ell}\sigma(x)$. The ratio of two such sections is holomorphic on the compact curve $E_q$, hence constant and equal to one by normalization. Only finitely many factors contribute at each Fourier order, so taking logarithms as in Proposition~\ref{prop:charge-E2-E4} gives~\eqref{eq:tate-sigma-log-selection} coefficientwise. The modification adds $hx^2$, so agreement forces $h=0$.
\end{proof}

\endgroup\paragraph{The reduced charge and the oscillator product.}
Dividing out the cusp value isolates the oscillator factors in~\eqref{eq:tate-sigma-root-selection}. Their quadratic term in the logarithm gives the entire reduced correction. Indeed, for $B=\langle a\lambda,[X]\rangle$, \eqref{eq:tate-sigma-log-selection} and~\eqref{eq:integral-tate-quadratic} give
\begin{equation}\label{eq:theta-response}
 \overline Q_{X,W}(a;q)-q_X(a)
 =12B\,[x^2]\log\bigl(F_W(x;q)/F_W(x;0)\bigr)
 =\tfrac12 B\bigl(1-E_2(q)\bigr).
\end{equation}
For $D=q\,d/dq$ and $\Delta=q\prod_{r\ge1}(1-q^r)^{24}$, logarithmic differentiation gives $D\log\Delta=1-24S=E_2$. Thus~\eqref{eq:theta-response} becomes
\[
 \shadedequation{\displaystyle  \overline Q_{X,W}(a;q)-q_X(a)=-\tfrac12D\log Z_B,\qquad
 Z_B=q^{-B}\Delta^B=\prod_{r\ge1}(1-q^r)^{24B}.}
\]
The constant term $1$ fixes $Z_B$ uniquely, and the binomial expansion is integral even for $B<0$. Restoring $q^B$ gives $\Delta^B$, as in \S\ref{sec:canonical-tmf-twist}. On $\mathbb HP^2$ with $a=mu$, $B=m$ and
\[
 \overline Q_{\mathbb HP^2,W}(mu;q)
 =\tfrac12m^2-\tfrac12D\log\bigl(\Delta^m\bigr).
\]
Here $m$ is the flux on the eight-manifold, independent of the unit
flux on the auxiliary sphere. The modification $M_*$ of
Corollary~\ref{cor:sharp-string-threshold} cancels the entire
nonconstant Fourier part. The resulting cancellation raises the question of a microscopic interpretation of the oscillator product.

\Needspace{13\baselineskip}
\paragraph{A criterion in degrees four and eight.}
We next recover the Witten series through degree eight from the cusp value and two weight conditions. For a stable multiplicative rational series $\mathcal B$ on oriented real bundles with degree-zero term $1$, primitivity gives
\begin{equation}\label{eq:modular-selection-log}
 \bigl[\log\mathcal B(V;q)\bigr]_{\le8}
 =f_2(q)p_1+f_4(q)\bigl(p_1^2-2p_2\bigr),\qquad
 f_2,f_4\in\mathbb Q[[q]].
\end{equation}
The correction shifts $f_2$ by $h$. To isolate $f_4$, use the Bott manifold $Y$ of Freed--Hopkins~\cite[\S5.3, (5.12)--(5.13)]{FHnon} with $\lambda(TY)=0$, $\langle p_2(TY),[Y]\rangle=-1440$ and $\widehat A(Y)=1$. We use holomorphic level-one forms over $\mathbb Q$.

\begin{proposition}[Modular characterization of the Witten series through degree eight]\label{origin2379}
\label{thm:modular-selection-degree-eight}
Suppose $\mathcal B$ in~\eqref{eq:modular-selection-log} agrees with
$\widehat A$ at $q=0$ through degree eight and satisfies the following
two conditions.
{\upshape
\begin{enumerate}
\item The coefficient $f_2$ is quasimodular of weight two.
\item The genus $\langle[\mathcal B(TY;q)]_8,[Y]\rangle$ is modular of weight four. Equivalently, the universal degree-eight term is modular of weight four at $p_1=0$.
\end{enumerate}}
Then the cusp normalization and these two conditions together determine both coefficients uniquely.
\begin{equation}\label{eq:selection-coefficients}
 \shadedequation{\displaystyle
 f_2(q)=-\tfrac1{24}E_2(q),\qquad f_4(q)=\tfrac1{2880}E_4(q).}
\end{equation}
Thus $\mathcal B$ agrees with $\mathcal B_W$ through degree eight at
every Fourier order.
\end{proposition}
\begin{proof}
At level one the spaces $\widetilde M_2=\mathbb Q E_2$ and $M_4=\mathbb Q E_4$ are one-dimensional. The cusp fixes $f_2(0)=-\tfrac1{24}$ and $f_4(0)=\tfrac1{2880}$. Exponentiating~\eqref{eq:modular-selection-log} at $p_1=0$ gives
\[
 [\mathcal B]_8\big|_{p_1=0}=-2p_2f_4,\qquad
 \big\langle[\mathcal B(TY;q)]_8,[Y]\big\rangle=2880f_4.
\]
Thus either weight-four condition is equivalent to $f_4\in M_4=\mathbb Q E_4$.
The cusp fixes its coefficient. Substitution recovers~\eqref{eq:A4-E2}--\eqref{eq:A8-E2-E4}.
\end{proof}

For~\eqref{eq:spin-extension-family}, condition (i) forces $h=0$ since $h\in\mathbb Q E_2$ and $h(0)=0$. This fixes the degree-four term in the inverse Thom series of \S\ref{sec:mstring}. To isolate the quasimodular dependence in~\eqref{eq:tate-charge-exact-E2}, differentiate formally at fixed $E_4$,
\begin{equation}\label{eq:selection-charge-anomaly}
 \frac{\partial\mathscr Q_8^{\mathrm{Tate}}}{\partial E_2}
 =-\tfrac14ap_1+\tfrac5{96}p_1^2E_2 .
\end{equation}
Both terms vanish on String backgrounds. We next detect them using degree-two isogenies at fixed flux.

\section{The Hecke defect of the elliptic charge}
\label{subsec:full-flux-isogeny-test}

\begingroup
\setlength{\intextsep}{6pt}
\setlength{\abovedisplayskip}{4pt plus 1pt minus 2pt}
\setlength{\belowdisplayskip}{4pt plus 1pt minus 2pt}
\setlength{\belowdisplayshortskip}{3pt minus 1pt}
In \S\ref{sec:mtheory-benchmark} we varied the flux. We now vary the curve at fixed closed Spin eight-manifold $X$, $a\in H^4(X;\mathbb Z)$ and $[G_4]=a-\tfrac12\lambda$. For the Witten twist ($h=0$), degree-two isogenies separate the mixed and gravitational terms in~\eqref{eq:selection-charge-anomaly}, recovering $B,L$ from two coefficients (Theorem~\ref{cor:full-flux-vanishing}).

The three nonzero points of order two on $E_\tau=\mathbb C/(\mathbb Z+\tau\mathbb Z)$ are $\tfrac12,\tfrac12\tau,\tfrac12(1+\tau)$. Quotienting by their cyclic subgroups gives parameters $2\tau,\tfrac12\tau,\tfrac12(\tau+1)$, respectively. We choose weight four to match the modular $E_4$ term of~\eqref{eq:tate-charge-exact-E2}. Pulling back $(dz)^4$ along the maps $2z,z,z$ gives factors $2^4,1,1$. The last two quotients contribute opposite signs to odd powers of $q^{1/2}=e^{\pi i\tau}$ in the average
\[
 \mathcal H_4^{\mathrm{Tate}}f
 =\tfrac13\Bigl(16f(q^2)+f(q^{1/2})+f(-q^{1/2})\Bigr)
 =\tfrac23(U_2+8V_2)f .
\]
Here $U_2\sum b_nq^n=\sum b_{2n}q^n$ extracts the even coefficients and $V_2f=f(q^2)$. On level-one forms of weight four $\mathcal H=\mathcal H_4^{\mathrm{Tate}}=\tfrac23T_2$~\cite[Prop.~1.1]{SteinHecke}, \cite[Prop.~6]{Baker1990}. We use this operation on Fourier series to separate the mixed flux--gravity term from the purely gravitational contribution. Since $\mathcal H(1)=\tfrac13(16+1+1)=6$ and $T_2E_4=9E_4$, subtracting six times the original charge removes both the constant and $E_4$ terms. We call the difference the \emph{Hecke defect}.

\begin{proposition}[Separation of mixed and gravitational contributions]\label{origin2492}\label{thm:full-flux-defect}
Let $\mathscr D_8=(\mathcal H-6)\mathscr Q_8^{\mathrm{Tate}}$ as in~\eqref{eq:intro-scalar-defect}.
\begin{enumerate}
\item \textbf{Full charge.} The quadratic flux term cancels, so the defect is affine in $a$ with zero second flux difference,
\begin{equation}\label{eq:full-flux-defect}
 \shadedequation{\displaystyle
 \mathscr D_8(a;q)
 =-ap_1\bigl(E_2(q^2)-E_2(q)\bigr)
 +\tfrac5{96}p_1^2\bigl(E_4(q)-E_2(q)^2\bigr).}
\end{equation}
\item \textbf{Reduced charge.} Reference subtraction removes the purely gravitational term,
\begin{equation}\label{eq:full-flux-linear-difference}
 \mathscr D_8(a;q)-\mathscr D_8(0;q)
 =-ap_1\bigl(E_2(q^2)-E_2(q)\bigr).
\end{equation}
\end{enumerate}
\end{proposition}
\begin{proof}
The recurrence $\sigma_1(2n)=3\sigma_1(n)-2\sigma_1(n/2)$, with $\sigma_1(n/2)=0$ for odd $n$, gives $(U_2+2V_2)E_2=3E_2$. For $D=q\,d/dq$, $U_2D=2DU_2$ and $V_2D=\tfrac12DV_2$ give $\mathcal H DE_2=\tfrac43D(U_2+2V_2)E_2=4DE_2$. Hence
\[
 (\mathcal H-6)E_2=4(V_2-1)E_2,\qquad
 (\mathcal H-6)E_2^2=2(E_4-E_2^2).
\]
The second identity uses Ramanujan's formula $E_2^2=E_4+12DE_2$. Thus the $E_4$ in~\eqref{eq:full-flux-defect} comes from transforming $E_2^2$. Substitution in~\eqref{eq:tate-charge-exact-E2} and reference subtraction give~\eqref{eq:full-flux-defect} and~\eqref{eq:full-flux-linear-difference}.
\end{proof}

The two terms in~\eqref{eq:full-flux-defect} have distinct Fourier expansions, so we can separate them on a single background.

\begin{theorem}[Two-coefficient reconstruction of the mixed and gravitational terms]\label{origin2536}
\label{cor:full-flux-vanishing}
Put $\delta_n=[q^n]\mathscr D_8\in H^8(X;\mathbb Q)$ and $d_n=\langle\delta_n,[X]\rangle\in\mathbb Q$. The first two coefficients give
\[
 \shadedequation{\displaystyle \begin{aligned}
 ap_1&=\tfrac1{96}(\delta_2-6\delta_1),& p_1^2&=\tfrac1{60}(\delta_2-2\delta_1),\\
 B&=\tfrac1{192}(d_2-6d_1),& L&=\tfrac1{240}(d_2-2d_1).
 \end{aligned}}
\]
Thus $\mathscr D_8$ vanishes exactly when $ap_1=p_1^2=0$, or equivalently when~\eqref{eq:selection-charge-anomaly} vanishes identically. This requires $B=L=0$ on each component, whereas integration allows cancellation between components.
\end{theorem}
\begin{proof}
By~\eqref{eq:full-flux-defect}, $\delta_1=-24ap_1+15p_1^2$ and $\delta_2=-48ap_1+90p_1^2$. Using $p_1=2\lambda$ gives
\[
 \begin{pmatrix}d_1\\d_2\end{pmatrix}
 =\begin{pmatrix}-48&60\\-96&360\end{pmatrix}
 \begin{pmatrix}B\\L\end{pmatrix}.
\]
The determinant $-11520$ gives invertibility. Thus on the span of $1,E_2,E_2^2,E_4$ the kernel of $\mathcal H-6$ is the span of $1,E_4$. Independence of $1,E_2$ gives the criterion for~\eqref{eq:selection-charge-anomaly}.
\end{proof}

\smallskip\noindent\textbf{The physical flux.}
The two coefficients recover the terms in~\eqref{eq:selection-charge-anomaly} and hence the physical pairing
\[
 \big\langle[G_4]\lambda,[X]\big\rangle=B-\tfrac12L=\tfrac1{960}(3d_2-26d_1).
\]
Thus $3d_2=26d_1$ detects $Q_X(\lambda-a;q)=Q_X(a;q)$ (\S\ref{sec:finite-detection}), even when several flux labels give the same pair $d_1,d_2$.

\smallskip\noindent\textbf{Comparison with scalar lifting.}
Two examples distinguish the three criteria in~\eqref{eq:intro-scalar-defect}. At $a=0$ on $\mathbb HP^2$ the reduced charge vanishes but $L=1$. On the Bott manifold of \S\ref{subsec:theta-normalization}, $B=L=0$ but $Q_Y(0;q)=30E_4$ prevents full lifting.

\begin{example}[A purely mixed defect]\label{origin2563}
\label{ex:K3S4-full-flux}
On $K3\times S^4$ with orientation classes $v,u$, $p_1=-48v\ne0$ but $p_1^2=p_2=0$. The defect vanishes at $a=0$ ($[G_4]=12v$) and at $a=-12v$ (zero flux). At $a=u$ we have $Q_X(u;q)=12E_2$ and
\begin{equation}\label{eq:K3S4-full-flux-defect}
 \big\langle\mathscr D_8(u;q),[X]\big\rangle
 =48\bigl(E_2(q^2)-E_2(q)\bigr)=1152q+2304q^2+O(q^3).
\end{equation}
\end{example}

\smallskip
\noindent
The denominator three in the average cancels coefficientwise. For $n=2^rm$ with $m$ odd, $\rho(n)=\sigma_1(n)-\sigma_1(n/2)=2^r\sigma_1(m)$ sums the divisors containing the full power of two in $n$. We take $\sigma_1(n/2)=0$ for odd $n$.

\begin{corollary}[Integral Fourier coefficients of the defect]\label{origin2585}\label{cor:integral-defect-divisors}
The defect lies in $H^8(X;\mathbb Z)[[q]]$ and satisfies
\begin{equation}\label{eq:integral-defect-divisors}
 \shadedequation{\displaystyle
 \mathscr D_8(a;q)=\sum_{n\ge1}\bigl[-48\rho(n)\,a\lambda
 +60n\sigma_1(n)\lambda^2\bigr]q^n.}
\end{equation}
In particular $d_n=12\bigl(5n\sigma_1(n)L-4\rho(n)B\bigr)$.
\end{corollary}
\begin{proof}
Use $p_1=2\lambda$, $[q^n](V_2E_2-E_2)=24\rho(n)$ and $[q^n](E_4-E_2^2)=288n\sigma_1(n)$ in~\eqref{eq:full-flux-defect}.
\end{proof}

\Needspace{7\baselineskip}
\begin{corollary}[Sharp divisibility and two-coefficient detection]\label{origin2621}
\label{cor:sharp-defect-divisibility}
We compute the gcd first at fixed order and then at fixed flux and background.
\begin{enumerate}
\item \textbf{Fixed Fourier order.} The gcd of $d_n$ over all $(X,a)$ is $12\rho(n)$, giving $12$ over all orders.
\item \textbf{Fixed background and flux.} Vanishing modulo $N\ge1$ is equivalent to $N\mid d_1,d_2$. With $\gcd(0,0)=0$,
\[
 \gcd_{n\ge1}d_n=\gcd(d_1,d_2)=12\gcd(5L-4B,20L).
\]
\end{enumerate}
\end{corollary}
\begin{proof}
Since $t_n=n\sigma_1(n)/\rho(n)=m(2^{r+1}-1)$ is odd, $5t_n\equiv\pm1\pmod4$. Thus $d_n=12\rho(n)(5t_nL-4B)$ attains $\pm12\rho(n)$ on $\mathbb HP^2$ for $a=k\lambda$ with $5t_n-4k=\pm1$. Since $\rho(1)=1$, the gcd over all orders is $12$.

For (ii), $d_1=12(5L-4B)$ and $d_2-2d_1=240L$ express every coefficient as an integral combination,
\[
 d_n=\rho(n)d_1+\tfrac14\bigl(n\sigma_1(n)-\rho(n)\bigr)(d_2-2d_1).
\]
For even $n$ both factors of $\rho(n)(t_n-1)$ are even. For odd $n$ it equals $(n-1)\sigma_1(n)$, divisible by four since divisors pair without fixed points if $n\equiv3\pmod4$.
\end{proof}

\smallskip\noindent\textbf{Sharpness.}
On $\#_{i=1}^4\mathbb HP^2$ take orthonormal generators $u_i$ with $\lambda=\sum_i u_i$. For $a=\lambda+u_1$, $B=5$ and $L=4$, the terms cancel at first order but $d_2=960$. The second coefficient thus reveals the nonzero defect.

\smallskip\noindent\textbf{Vanishing classical charge with nonzero Hecke defect.}
On $\mathbb HP^2$ at $a=u=\lambda$, \eqref{eq:tate-charge-exact-E2} and~\eqref{eq:integral-defect-divisors} give
\begin{align}
 Q_{\mathbb HP^2}(u;q)
 &=\tfrac12\bigl(1-E_2\bigr)+\tfrac5{48}\bigl(E_2^2-E_4\bigr)
   =\sum_{n\ge1}(12-30n)\sigma_1(n)q^n,\label{eq:hp2-tate-charge}\\
 \big\langle\mathscr D_8(u;q),[\mathbb HP^2]\big\rangle
 &=\sum_{n\ge1}\bigl(60n\sigma_1(n)-48\rho(n)\bigr)q^n .
 \label{eq:hp2-sharp-defect}
\end{align}
The charge begins with $-18q$ and the defect with $12q$, attaining the universal divisor. In~\eqref{eq:intro-scalar-defect} the sharp bounds are one, two and three initial coefficients for the reduced charge, integrated defect and full charge. Before integration a flux twist gives a torsion obstruction invisible to the Tate character.
\endgroup

\section{The physical flux and twisted \texorpdfstring{$\mathrm{tmf}$}{tmf}}
\label{sec:canonical-tmf-twist}

The index in \S\ref{sec:mtheory-benchmark} uses unit flux on an auxiliary $S^4$~\cite[\S6]{SatiBranes}. Can a twisted class on $X$ extend over $X\times S^4$ before integration? The order-$24$ obstruction of Proposition~\ref{prop:tmf-sphere-nu} also governs discriminant powers (Theorem~\ref{thm:disc-sphere}).

The integral label $a\in H^4(X;\mathbb Z)$ twists $\mathrm{tmf}$ as the degree-three NS class twists $K$-theory. To see how the shift $[G_4]=a-\tfrac12\lambda$ enters, we view twisted classes as sections of a line glued from copies of $\mathrm{tmf}$ by units. Ando--Blumberg--Gepner~\cite{ABGTwists,DebrayYuThom} give the following factorization for Spin bundles
\begin{equation}\label{eq:abg-spin-factor}
\begin{tikzcd}[ampersand replacement=\&,cramped,column sep=1.9em]
 B\mathrm{Spin}\arrow[r,"\lambda"] \& K(\mathbb Z,4)  \arrow[r,"\tau"] \& BGL_1(\mathrm{tmf}),\qquad
\end{tikzcd}
 \tau\circ\lambda\simeq J_{\mathrm{tmf}}|_{B\mathrm{Spin}},
\end{equation}
where stable $J$ is followed by the unit. The proposed pushforward compares the flux and tangent lines without changing quantization. An $a$-twisted String structure identifies $\lambda(TX)$ with $a$~\cite[arXiv Def.~2.5]{SSSTwisted}, trivializing their quotient.

\begin{proposition}[The relative twist and the gravitational shift]\label{origin2719}
\label{prop:relative-twist-not-flux}
For a Spin manifold $X$, write $\lambda=\lambda(TX)$. Then
\begin{equation}\label{eq:relative-tmf-twist}
 \xi_a:=\tau(a)\otimes\tau(\lambda)^{-1}
 \simeq\tau\bigl(a-\lambda(TX)\bigr).
\end{equation}
Thus $a-\lambda=[G_4]-\tfrac12\lambda$ rationally. Physical flux reversal gives
$\xi_{\lambda-a}\simeq\tau(-a)\simeq\xi_a^{-1}\otimes\tau(-\lambda)$.
\end{proposition}
\begin{proof}
Both identities follow by additivity of $\tau$ and $(\lambda-a)-\lambda=-a$.
\end{proof}
If $\tau(\lambda)$ is trivial, as on String backgrounds, reversal inverts $\xi_a$. On $\mathbb HP^2$ the labels $0$ and $u=\lambda$ give opposite fluxes $\mp\tfrac12u$ and relative lines $\tau(-u)$ and $1$. Both charges vanish at the cusp but start with $-30q$ and $-18q$.

\subsection{The obstruction to extension over the four-sphere}
After trivializing the sphere line on both hemispheres, we ask when the two copies of $x$ on $X$ agree across the equator under the clutching map. On $S^4$ alone, restriction in a fixed base point trivialization gives a \emph{fiber value} $n\in\pi_0\mathrm{tmf}=\mathbb Z$, a rank in the cohomological sense.

\begin{proposition}[Extension of twisted classes in the presence of sphere flux]\label{origin2757}
\label{prop:tmf-sphere-nu}
For the positive generator $u$ on $S^4$, set $Z=X\times S^4$, $a_{Z,m}=p_X^*a+mp_{S^4}^*u$, $m\in\mathbb Z$.
\begin{enumerate}
\item \textbf{Restriction.} The clutching class $\nu$ of $\tau(u)$
generates $\pi_3\mathrm{tmf}\cong\mathbb Z/24$ and
\begin{equation}\label{eq:tmf-twisted-sphere-restriction}
 \shadedequation{\displaystyle
 \operatorname{im}\Bigl(\mathrm{tmf}^0(S^4;\tau(u))
 \xrightarrow{\mathrm{res}}\pi_0\mathrm{tmf}\Bigr)
 =\operatorname{Ann}_{\mathbb Z}(\nu)=24\mathbb Z.}
\end{equation}
\item \textbf{Extension.} For $X$ Spin and $\xi=\tau(a-\lambda(TX))$, the relative line is the external tensor product
\begin{equation}\label{eq:relative-sphere-twist-decomp}
 \tau\bigl(a_{Z,m}-\lambda(TZ)\bigr)\simeq\xi\boxtimes\tau(mu).
\end{equation}
A class $x\in\mathrm{tmf}^0(X;\xi)$ extends exactly when the coefficient action gives
\[
 \shadedequation{m\nu x=0\quad\text{in }\mathrm{tmf}^{-3}(X;\xi).}
\]
\item \textbf{Ambiguity.} Fixing one extension parametrizes all extensions by
$\operatorname{coker}\bigl(\mathrm{tmf}^{-1}(X;\xi)\xrightarrow{m\nu}\mathrm{tmf}^{-4}(X;\xi)\bigr)$.
\end{enumerate}
\end{proposition}
\begin{proof}
A generator of $\pi_4B\mathrm{Spin}$ maps under $\lambda$ to a generator and under stable $J$ to the Hopf class up to sign. The unit $\mathbb S\to\mathrm{tmf}$ induces isomorphisms through degree six~\cite[after Prop.~4.6]{Hopkins2002}, so~\eqref{eq:abg-spin-factor} gives $\nu$ of order $24$. Stable triviality of $TS^4$ gives~\eqref{eq:relative-sphere-twist-decomp}.

For the section spectrum $E=\Gamma(X;\xi)$, the splitting $F(S^3_+,E)\simeq E\oplus\Sigma^{-3}E$ records the equatorial base point value and the reduced variation. The transition function has value $1$ and reduced class $m\nu$. Hence the difference of restrictions is $(x,y)\mapsto(x-y,-m\nu y)$. Eliminating the first component gives the fiber sequence
\[
\begin{tikzcd}[ampersand replacement=\&,cramped,column sep=1.9em]
 \Gamma\bigl(X\times S^4;\xi\boxtimes\tau(mu)\bigr)  \arrow[r,"\mathrm{res}"] \&  E  \arrow[r,"\,m\nu\,"] \& \Sigma^{-3}E 
\end{tikzcd}.
\]
Exactness on $\pi_0$ gives (ii) and, at a point with $m=1$, (i). The preceding map on $\pi_1$ gives (iii).
\end{proof}
Thus $\tau(mu)\simeq\tau(m'u)$ exactly for $m\equiv m'\pmod{24}$. In particular $\tau(-\lambda)$ on $\mathbb HP^2$ is nontrivial on $\mathbb HP^1$.

\paragraph{Why the rank does not suffice.}
Restriction requires $24\mid m\,\mathrm{rank}(x)$. On the stably parallelizable $S^3\times S^5$ with $a=0$, pull back $\nu\in\widetilde{\mathrm{tmf}}{}^0(S^3)$ from the first factor. This rank-zero $x$ extends exactly for even $m$, since $\nu x$ pulls back from $\nu^2\ne0$ in $\pi_6\mathrm{tmf}\cong\mathbb Z/2$~\cite[\S8]{BauerTMF} and restricts back to it.

Extending a class over the sphere and integrating it along the sphere are distinct steps. Since the vertical tangent bundle is stably trivial, an ordinary pushforward along $S^4$ requires a compatible trivialization of the residual twist.

\begingroup
\setlength{\abovedisplayskip}{4pt plus 1pt minus 2pt}
\setlength{\belowdisplayskip}{4pt plus 1pt minus 2pt}
\setlength{\belowdisplayshortskip}{3pt minus 1pt}
To separate the factors $8$ and $3$, take $R=\mathrm{tmf}_{(p)}$. For $\tau(u)$ the two cells allow only one differential from the unit in the twisted Atiyah--Hirzebruch spectral sequence~\cite[\S4.1]{JFMathieu},
\[
 d_4\colon H^0(S^4;\pi_0R)\longrightarrow H^4(S^4;\pi_3R).
\]
\begin{lemma}[The two- and three-primary sphere obstructions]\label{origin2829}\label{lem:sphereeight}
At $p=2,3$ the class $d_4(1)$ generates $H^4(S^4;\pi_3R)$.
The restriction images are $8\mathbb Z_{(2)}$ and $3\mathbb Z_{(3)}$, respectively.
\end{lemma}
\begin{proof}
The Thom module of the inverse line is $C_\alpha=\operatorname{cofib}(\Sigma^3R\xrightarrow{\alpha}R)$, so the obstruction to extending the unit is the attaching class $d_4(1)=\pm\alpha$. The two classes in $[C_\alpha,\Sigma^*H\mathbb F_p]_R$ have degrees zero and four. By the Thom formula~\cite[Lem.~1.64, Thm.~2.39(4), (2.43)--(2.44)]{DebrayYuThom}, $\mathrm{Sq}^4$ at two and $\mathcal P^1$ at three carry the bottom mod-$p$ class to a nonzero top class. If $\alpha=p\beta$, the map $C_\alpha\to C_\beta$ induced by $p$ on $\Sigma^3R$ and the identity on $R$ would preserve the bottom class and kill the top class under pullback, contradicting naturality. Thus $\alpha$ generates the cyclic group of order eight or three, and restriction has image $\ker d_4$.
\end{proof}
At three, \cite[Prop.~4.5]{JFMathieu} gives $d_4(1)=-\rho_3(u)\otimes\nu$ with $\rho_3$ reduction modulo three.

\begin{corollary}[Restriction for arbitrary sphere flux]\label{origin2885}
\label{cor:spherecharge}
For sphere flux $m\in\mathbb Z$ the fiber values form the lattice
\[
 \mathrm{res}_m\colon \mathrm{tmf}^0(S^4;\tau(mu))
 \xrightarrow{\;\cong\;} r_m\mathbb Z\subseteq\pi_0\mathrm{tmf},
 \qquad r_m=\frac{24}{\gcd(24,m)} .
\]
A section of fiber value one exists precisely when $24\mid m$.
\end{corollary}
\begin{proof}
By Proposition~\ref{prop:tmf-sphere-nu} the image is $r_m\mathbb Z$ since $m\nu$ has order $r_m$. Injectivity follows from $\pi_4\mathrm{tmf}=0$.
\end{proof}

Remarkably, the same integer $r_m$ governs the integrality of the discriminant power $\Delta^m$ in $\mathrm{TMF}$. We next explain how these two apparently different lifting problems give rise to a common obstruction.

\subsection{Sphere flux and integral discriminant powers}
By~\eqref{eq:integral-image}, the least positive integer $n$ for which $n\Delta^m$ lifts to $\pi_{24m}\mathrm{TMF}$ is $r_m$. Periodicity allows negative powers of the discriminant as well~\cite{MathewStojanoska}. To relate this integrality condition to the sphere obstruction, we use the relative Spin/String pairing.

\paragraph{The relative pairing.}
To retain the torsion information lost under the ordinary Witten genus, we represent a String boundary by a Spin filling in the cofiber $C=M\mathrm{Spin}/M\mathrm{String}$. Its exact sequence gives
\[
\begin{tikzcd}[ampersand replacement=\&,cramped,column sep=1.9em]
 0 \arrow[r] \& \pi_4M\mathrm{Spin} \arrow[r] \&   \pi_4 C\arrow[r,"\partial"] \& \pi_3M\mathrm{String} \arrow[r] \& 0 
\end{tikzcd}.
\]
Use the Lie framing in $b=[D^4,S^3_{\rm Lie}]$ with sign fixed by $[K3]\mapsto24b$ (complex orientation). Choose the clutching sign for $\int_{S^4}u=1$ so that $\partial b$ maps to $\nu$ under the String orientation. Since $\int_{K3}\lambda=-24$, the Witten genus of $K3$ is $2E_2$. Thus the relative genus of $b$ is $\tfrac1{12}E_2$ modulo rational weakly holomorphic forms of weight two~\cite[(3.20), Lem.~3.21]{JFYPeriod}.

The realified Spin/String pairing~\cite[Prop.~3.12, (3.14)--(3.19)]{TYAnderson} requires total degree $-20$. Thus $b$ in degree four pairs with the rational character $\Delta^{-1}$ in degree $-24$. Writing $\operatorname{CT}_q$ for the constant term gives
\[
 \langle\Delta^{-1},b\rangle_{\mathbb R}
 =\tfrac12\operatorname{CT}_q\!\Bigl(\Delta\,\Delta^{-1}
 \tfrac1{12}E_2\Bigr)=\tfrac1{24}.
\]
The real pairing supplies $\tfrac12$ and the constant term kills the weight-two ambiguity. The flux enters through $mb$, lifting $m\nu$. Adding $[K3]$ changes the value by one, so the fractional part depends only on the boundary. We prescribe $m$ as the exponent and $n$ as the multiplier of the discriminant power (\S\ref{sec:assembly}).

\Needspace{12\baselineskip}
\begin{theorem}[The common sphere and discriminant obstruction]\label{origin2938}
\label{thm:disc-sphere}
For $m,n\in\mathbb Z$, write brackets for reduction modulo $\mathbb Z$ and put
\[
 \shadedequation{ \mathfrak o(m,n):=\bigl[\tfrac1{24}mn\bigr]
 =\bigl[\langle n\Delta^{-1},mb\rangle_{\mathbb R}\bigr]
 =\bigl[\tfrac1{24}n\operatorname{CT}_q(D\log\Delta^m)\bigr]\in\mathbb Q/\mathbb Z .}
\]
The following conditions are equivalent.
\begin{enumerate}
\item \textbf{Sphere extension.} There exists a section of $\tau(mu)$ with fiber value $n$.
\item \textbf{Clutching.} $mn\nu=0$ in $\pi_3\mathrm{tmf}$.
\item \textbf{Divisibility.} $\mathfrak o(m,n)=0$, equivalently $24\mid mn$.
\item \textbf{Discriminant realization.} $n\Delta^m\in\operatorname{im}(\chi_*\colon\pi_{24m}\mathrm{TMF}\to\pi_{24m}KU((q)))$ in complex Bott coordinates.
\end{enumerate}
For fixed $m$, the image of $\mathfrak o(m,-)$ has order $r_m$. The map $\mathfrak o$ descends to a perfect pairing on $\mathbb Z/24$.
\end{theorem}
\begin{proof}
Bilinearity and $D\log\Delta^m=mE_2$ give the identities. By Corollary~\ref{cor:spherecharge} and the order of $\nu$, (i)--(iii) each mean $r_m\mid n$. In weight $12m$, \eqref{eq:integral-image} has $j=0$, $i=3(m-k)$ with $k\le m$. Each basis term starts at a distinct power $q^k$. The least exponent in a nonzero multiple of $\Delta^m$ is $m$, leaving only $k=m$ with multiplier $r_m$. Thus (iv) gives the same criterion even for $m\le0$. The kernel is $r_m\mathbb Z$ and $\mathfrak o(1,1)$ has order $24$, proving both assertions.
\end{proof}

\endgroup
\begingroup
\setlength{\abovedisplayskip}{4pt plus 1pt minus 2pt}
\setlength{\belowdisplayskip}{4pt plus 1pt minus 2pt}
\setlength{\belowdisplayshortskip}{3pt minus 1pt}
\paragraph{Compatibility with products.}
Use tensor powers and duals of a based line representing $\tau(u)$. Injective, multiplicative restriction and Theorem~\ref{thm:disc-sphere} give a graded ring isomorphism
\[
 \bigoplus_{m\in\mathbb Z}\mathrm{tmf}^0(S^4;\tau(mu))
 \ \cong\
 \bigoplus_{m\in\mathbb Z}\bigl(\mathbb Z\Delta^m\cap\operatorname{im}\chi_*\bigr),
 \qquad x\longmapsto\mathrm{res}_m(x)\Delta^m.
\]
Whether this graded ring identification lifts to spectra remains open. Replacing $m$ by $m+24$ multiplies by $\Delta^{24}$ and shifts degree by $576$. For $\mathrm{res}_m(x_m)=r_m$,
\[
 x_m x_n=\frac{r_m r_n}{r_{m+n}}\,x_{m+n},\qquad
 x_{24}x_m=x_{m+24},\qquad x_{24}x_{-24}=x_0=1 .
\]

\paragraph{The dual obstruction.}
We now evaluate a character on the subgroup generated by the periodic image of $m\nu$. For integral weakly holomorphic forms $MF_{-12}^{!}$ of weight $-12$, put
\[
 C_{-24}=\operatorname{coker}\bigl(\pi_{-24}\mathrm{TMF}\to MF_{-12}^{!}\bigr),
 \qquad \delta=[\Delta^{-1}],\qquad H_m=\langle m\nu\rangle\subseteq\pi_3\mathrm{TMF}.
\]
Under the perfect pairing of $C_{-24}$ with $\pi_3\mathrm{TMF}$~\cite[Cor.~3.21]{TY2023}, write $H_m^\perp$ for the annihilator and $H_m^\vee=\operatorname{Hom}(H_m,\mathbb Q/\mathbb Z)$.

\begin{corollary}[Anderson duality for the sphere obstruction]\label{origin2991}
\label{cor:magnetic-dual}
A fiber value $n$ extends exactly when $n\delta$ annihilates $H_m$. Thus $H_m^\perp=\langle r_m\delta\rangle$, and the pairing identifies the common obstruction group with $H_m^\vee$,
\[
 \frac{\mathbb Z}{\operatorname{im}(\mathrm{res}_m)}
 \ \cong\ \frac{\mathbb Z\Delta^m}{\mathbb Z\Delta^m\cap\operatorname{im}\chi_*}
 \ \cong\ C_{-24}/H_m^\perp\ \cong\ H_m^\vee .
\]
\end{corollary}
\begin{proof}
In the basis $e_j=c_4^{3j}\Delta^{-j-1}$, $j\ge0$, the character image has basis
$24e_0$ and $e_j$ for $j>0$ by~\eqref{eq:integral-image}.
Thus $C_{-24}=\langle\delta\rangle\cong\mathbb Z/24$.
Our normalization gives $\langle n\delta,m\nu\rangle=\mathfrak o(m,n)=[\tfrac1{24}mn]$.
Restriction to $H_m$ has kernel $\langle r_m\delta\rangle$ and image of order $r_m=|H_m|$. The first two maps send $n\mapsto n\Delta^m\mapsto n\delta$ by Theorem~\ref{thm:disc-sphere}. Choosing $\nu$ also identifies the first quotient with $H_m$ by $n\mapsto mn\nu$.
\end{proof}

\paragraph{Comparison with Cohomotopy.}
Hypothesis H uses $S^4$ as the coefficient sphere of the $C$-field~\cite{SatiFramedBranes,FSSTwisted,FSSCharacter}. On orbifolds, $J$-twisted proper orbifold Cohomotopy uses representation spheres to encode isotropy~\cite{SSProper}. Here $S^4$ is the base carrying auxiliary flux. Does the stable quaternionic Hopf class~\cite[eq.~(52)]{SSMf} suffice to determine its allowed fiber values?

\begin{corollary}[Stable Cohomotopy detection]\label{origin3017}
\label{cor:spherical-unit}
For a virtual Spin bundle $V_m$ of rank zero on $S^4$ with
$\lambda(V_m)=mu$, the unit induces an isomorphism
\[
 \mathbb S^0(S^4;J_{\mathbb S}(V_m))\xrightarrow{\;\cong\;}
 \mathrm{tmf}^0(S^4;\tau(mu)).
\]
\end{corollary}
\begin{proof}
By~\eqref{eq:abg-spin-factor} the unit carries $J_{\mathbb S}(V_m)$
to $\tau(mu)$. For $R=\mathbb S,\mathrm{tmf}$ the equatorial sequence in
Proposition~\ref{prop:tmf-sphere-nu} identifies restriction with the
inclusion of $r_m\mathbb Z$ since $\pi_4R=0$ and the unit identifies
$\pi_0$ and $\pi_3$. The induced map is the identity on this lattice.
\end{proof}

The image of $\nu$ under $\mathrm{TMF}\to\mathrm{KOMF}$ has order $24$~\cite[Rem.~3.4]{BETorsion}, so $\mathrm{KOMF}$ detects the same condition $24\mid mn$ for a fiber value $n$ at flux $m$. Thus we can determine the allowed fiber values without choosing an unstable Cohomotopy representative of the $C$-field.

\endgroup
\subsection{Flux labels, modularity and the Tate character}
\label{sec:finite-detection}\label{sec:assembly}

\begingroup
\setlength{\abovedisplayskip}{3pt plus 1pt minus 1pt}
\setlength{\belowdisplayskip}{3pt plus 1pt minus 1pt}
\setlength{\belowdisplayshortskip}{2pt minus 1pt}
The sphere-extension lattice $r_m\mathbb Z$ is unchanged under $m\mapsto-m$, although $\mathfrak o(m,n)$ changes sign. On the eight-manifold, how does the elliptic charge distinguish negation of the integral label from reversal of the physical flux?

\paragraph{Reversing the flux.}
Negating $a$ and reversing $[G_4]=a-\tfrac12\lambda$ send $a$ to $-a$ and $\lambda-a$, respectively. They agree on String backgrounds. On a closed Spin eight-manifold, \eqref{eq:tate-charge-exact-E2} gives
\[
 \begin{aligned}
 Q_X(-a;q)-Q_X(a;q)&=B E_2(q),\\
 Q_X(\lambda-a;q)-Q_X(a;q)&=\tfrac12(L-2B)\bigl(1-E_2(q)\bigr).
 \end{aligned}
\]
The first difference recovers $B$ at the cusp. The second starts with $12(L-2B)q$, so physical flux reversal preserves the series exactly when $2B=L$, equivalently $3d_2=26d_1$ by Theorem~\ref{cor:full-flux-vanishing}. Theorem~\ref{prop:shiftreversal} treats the twelve-dimensional symmetry.

On $X=\mathbb HP^2$ take $a=ku$, $u=\lambda(TX)$. Orient $i\colon S^4=\mathbb HP^1\hookrightarrow X$ with dual $u$ and put $v=i^*u$, so $\int_{S^4}v=1$. Then $q_X(-ku)-q_X(ku)=B=k$, while $L=1$ excludes shifted symmetry. Since $TS^4$ is stably trivial, the normal bundle has $\lambda(N_i)=i^*\lambda(TX)=v$. Thus $a,[G_4],a-\lambda$ have periods $k,k-\tfrac12,k-1$ on this sphere. The restricted line $\tau((k-1)v)$ allows fiber values $r_{k-1}\mathbb Z$, whereas an auxiliary sphere with $m=k$ allows $r_k\mathbb Z$. At $k=1$ these are $\mathbb Z$ and $24\mathbb Z$, respectively. These lattices describe sections on the spheres themselves.

\paragraph{Electric Fourier sectors.}
On $X\times T^3$ set $\rho=c+iv$, $q=e^{2\pi i\rho}$, where $v$ now denotes the dimensionless volume of $T^3$ and $c$ the normalized flat $C$-field holonomy over $T^3$. Periodicity in $c$ gives electric labels $\ell\in\mathbb Z$ independent of $m,n$. Holomorphicity makes each mode proportional to $q^\ell$. For $q^\ell$ alone to have weight $w$, inversion at $\rho=iv$ requires $e^{-2\pi\ell/v}=(iv)^w e^{-2\pi\ell v}$. Letting $v\to\infty$ forces $\ell=w=0$. Moore--Saulina~\cite[\S5]{MooreSaulina} implement type IIA inversion by summing over fluxes.

\paragraph{A conditional modular completion.}
To explore a possible physical origin of $\Delta^m$, we assume that the Fourier label $\ell$ equals the sphere flux $m$ and model the correction to $q^m$ on positive wrapping contributions to the toroidal $R^4$ coupling~\cite[(2.10)--(2.12)]{PiolineWaldron}, with coefficient $\kappa$,
\[
 W(q)=-\sum_{r\ge1}\log(1-q^r)=\sum_{j\ge1}\frac{\sigma_1(j)}{j}q^j,
 \qquad s_{m,\kappa}=q^m\exp\bigl(-\kappa W(q)\bigr).
\]
\phantomsection\label{par:disc-divisor}The exponential has no zeros or poles in the upper half-plane. If $s_{m,\kappa}$ is meromorphic modular for $\mathrm{SL}_2(\mathbb Z)$ with trivial character, the valence formula gives weight $12m$. The quotient by $\Delta^m$ is then holomorphic on the compact modular curve with cusp value one, even for $m<0$. Thus $s_{m,\kappa}=\Delta^m$. Comparing $D\log s_{m,\kappa}=m+\tfrac1{24}\kappa(E_2-1)$ with $mE_2$ gives $\kappa=24m$, and conversely $q^m Z_m=\Delta^m$ by \S\ref{sec:spinrigidity}. The discriminant criterion of Theorem~\ref{thm:disc-sphere} holds independently of this ansatz. A microscopic derivation of the wrapping model could explain the proposed identification $\ell=m$ of Fourier label and sphere flux.

\endgroup
\Needspace{14\baselineskip}
\begin{remark}[What the Tate character forgets]\label{origin3156}
The scalar lifting condition and extension of a specified class are independent. On $\mathbb HP^2$ with $a=\lambda$ the relative line is trivial. The class $24$ extends at $m=1$, as does $1$ at $m=24$. In both cases the nonconstant series $Q_X(\lambda;q)=-18q-144q^2+O(q^3)$ in~\eqref{eq:hp2-tate-charge} obstructs scalar lifting by Proposition~\ref{prop:scalar-obstruction}. Conversely, on the stably parallelizable $S^4\times S^4$ with $a=0$, $Q_X(0;q)=0$ lifts, whereas restriction to a point detects the obstruction $\nu$ to extending the unit at $m=1$.

At the cusp $\nu$ maps to zero because $\pi_3KO((q))=0$. Based trivializations of the sphere line form a torsor up to homotopy for $\pi_4KO((q))\cong\mathbb Z((q))$. A Spin representative as in Corollary~\ref{cor:spherical-unit} supplies one via the $KO$ Thom orientation.

In the context of secondary String invariants~\cite{BunkeNaumann}, Gaiotto--Johnson-Freyd~\cite{GJFSecondary} detect the $B$-field strength of the $S^3$ sigma model modulo $24$. The common modulus suggests looking for a geometric relation between their secondary elliptic genus and the pairing $\mathfrak o(m,n)$ that detects the equatorial class $mn\nu$.
\end{remark}

\paragraph{Beyond the Tate character.}
A lift requires compatible data away from the cusp. At a fixed prime the chromatic fracture square combines heights at most one and height two. For an $E(2)$-local spectrum $Z$ it gives
\begin{equation}\label{eq:fracture}
 Z\simeq L_{E(1)}Z\times^{h}_{L_{E(1)}L_{K(2)}Z} L_{K(2)}Z .
\end{equation}
Local classes lift exactly when they agree on the overlap. Constructing such classes from flux is a first step toward integral connective $\mathrm{tmf}$.

\Needspace{10\baselineskip}
\section{Triality and the integral extension lattice}
\label{sec:triality}

Theorem~\ref{thm:tate-charge-index-difference} derives the quadratic charge from the cubic M-theory interaction. How much of the interaction can we recover? By integrating over the transverse $S^4$ and applying triality, we express the flux-dependent part of the family index as an operation $\Theta$ in real $K$-theory. Grady and the author~\cite[\S2]{GSPostnikov} used Postnikov towers to study obstructions to lifting a degree-four flux class to Cohomotopy. Here we ask which multiples of $\Theta$ extend universally from dimension eight to twelve. The least positive multiple is $120\Theta$, or $360\Theta$ if the local density must respect shifted flux reversal.

\subsection{Triality and the transverse quaternionic index}\label{subsec:triality-index}
The family index lies in $KO^{-4}(X)\cong K\mathrm{Sp}^0(X)$, which can contain torsion. The final pushforward kills any such torsion because its target is $\mathbb Z$. The quaternionic structure comes from the chiral spinors on $S^4$ and survives twisting by any real bundle $E$, such as the $E_8$ adjoint. Hence
\begingroup
\setlength{\abovedisplayskip}{4pt plus 1pt minus 2pt}
\setlength{\belowdisplayskip}{4pt plus 1pt minus 2pt}
\setlength{\belowdisplayshortskip}{3pt minus 1pt}
\[
 \operatorname{Ind}_{\mathbb C}(D_{S^4}^{E_{\mathbb C}})=2\operatorname{Ind}_{\mathbb H}(D_{S^4}^{E}).
\]
To separate the fluxes on $X$ and $S^4$, we integrate the Lie algebra inclusion of~\cite[\S4.6, Thm.~8]{BaezTrial} to $\mathrm{Spin}(8)^2\to E_8$. Matching triality labels gives the adjoint decomposition
\[
 \mathbf{248}=(\mathbf{28},\mathbf1)\oplus(\mathbf1,\mathbf{28})\oplus
 (\mathbf8_v,\mathbf8_v)\oplus(\mathbf8_s,\mathbf8_s)\oplus(\mathbf8_c,\mathbf8_c).
\]
The adjoint of $E_8$ is faithful. The two adjoint summands constrain the kernel to $Z^2$, where $Z=Z(\mathrm{Spin}(8))\cong\mathbb Z_2\times\mathbb Z_2$. The vector and two half-spin representations carry the three nontrivial characters $\chi$ of $Z$. Thus $\chi(z_1)\chi(z_2)=1$ for all three exactly when $z_1=z_2$, giving the subgroup $\mathrm{Spin}(8)^2/\Delta Z$.

In the first factor take a rank-eight Spin bundle $N$ on $X$ with $\lambda(N)=a$ and reduced triality sum
\[
 \mathfrak T(N)=N+S^+(N)+S^-(N)-24\in\widetilde{KO}^0(X).
\]
For the second factor take $N_0=H_{\mathbb R}\oplus\mathbb R^4$ with $H$ the Hopf line, $u=\lambda(N_0)=-c_2(H_{\mathbb C})$, $\int_{S^4}u=1$. Write $\mathcal V$ for the adjoint on $X\times S^4$, $\pi$ for the projection and $\alpha\in KO^{-4}(\mathrm{pt})$ for the generator mapping to twice the complex Bott square.

\Needspace{10\baselineskip}
\begin{theorem}[Triality factorization of the sphere index]\label{origin3275}\label{thm:triality}
Let $X$ be a CW complex with $N$ as above.
\begin{enumerate}
\item \textbf{Transverse index.} The $E_8$ class is $a+u$, suppressing pullbacks, and
\begin{equation}\label{eq:triality-index}
 \pi_!(\mathcal V-248)=\alpha\bigl(30+\mathfrak T(N)\bigr)
 \quad\text{in }KO^{-4}(X).
\end{equation}
\item \textbf{Independence of the Spin representative.} If $\dim X\le8$, every $a\in H^4(X;\mathbb Z)$ occurs. The triality sum $\mathfrak T(N)=\Theta_X(a)$ is independent of the choice of $N$ in $\widetilde{KO}^0(X)$, and
\[
 \operatorname{Ph}\bigl(\Theta_X(a)\bigr)=6a+\tfrac12a^2 .
\]
\end{enumerate}
\end{theorem}
\begin{proof}
\textup{(i)} Order-three triality fixes $H^4(B\mathrm{Spin}(8);\mathbb Z)\cong\mathbb Z$, so all three triality modules have $\operatorname{Ph}_4=p_1$. For $V=\mathbf8_v$ and $\mathbf{28}=\Lambda^2V$, the identity $2\Lambda^2V=V^{\otimes2}-\psi^2V$ gives $\operatorname{Ph}_4(\mathbf{28})=\tfrac12(2\cdot8-4)p_1=6p_1$. Each paired tensor product restricts to eight copies of the corresponding module, giving $6p_1+3\cdot8p_1=60\lambda$.

Since $H^4(B\mathrm{Spin}(8)^2;\mathbb Z)$ is free, the normalized class~\cite[eq.~(8.14)]{DMW2000} restricts to $\lambda_1+\lambda_2$ integrally, giving $a+u$. On $S^4$, $\widehat A_4=0$ and $\int p_1(N_0)=2$ give complex indices $2,2,2,12$, hence quaternionic indices $1,1,1,6$. The projection formula gives $\alpha(6+N+S^+(N)+S^-(N))$ directly. Multiplication by $\alpha$ need not be injective ($\alpha\eta=0$ for the Hopf class $\eta\ne0$), so we prove independence of $N$ separately in (ii).

\textup{(ii)} For Pontrjagin roots $y_j$, the vector and full spinor characters are $2\sum_j\cosh y_j$ and $16\prod_j\cosh(\tfrac12 y_j)$. Their degree-four terms sum to $3p_1=6a$. In degree eight the $p_2$ terms cancel, leaving
\[
 \tfrac1{12}\bigl(p_1^2-2p_2\bigr)+\tfrac1{24}\bigl(p_1^2+4p_2\bigr)
 =\tfrac18p_1^2=\tfrac12a^2 .
\]
Through dimension eight $6a+\tfrac12a^2$ depends only on $a$, so rational injectivity of the character gives the same rational $KO$-class for every representative. To exclude a torsion difference we construct $\Theta$ with $\mathfrak T=\lambda^*\Theta$.

Let $K=K(\mathbb Z,4)$ have universal class $x$ and a finite-type CW model with $K^{(4)}=S^4$. By the Spin sphere fibrations and Bott periodicity, the only nonzero $\pi_i B\mathrm{Spin}(8)$ for $1\le i\le7$ is $\pi_4=\mathbb Z$, detected by $\lambda$. Since $\pi_8K=0$, $\lambda$ is $8$-connected, so every $a$ lifts through dimension eight.

By cellular approximation, $a$ is classified by $f\colon X\to K^{(8)}$. A homotopy between two such choices may require $K^{(9)}$, since $\dim(X\times I)\le9$. Thus if $u\in\widetilde{KO}^0(K^{(8)})$ extends over $K^{(9)}$, then $f^*u$ depends only on $a$. Conversely, a reduced natural operation evaluated on $x|_{K^{(8)}}$ vanishes on each attaching $8$-sphere since $x$ does, so its value extends. Hence reduced operations correspond to the image
\[
 \mathscr L_8=\operatorname{im}\Bigl(\widetilde{KO}^0(K^{(9)})
       \longrightarrow\widetilde{KO}^0(K^{(8)})\Bigr).
\]

\smallskip
\noindent\emph{The degree-eight lattice.}\phantomsection\label{lem:lowKO}
Write $\beta_p$ for the integral Bockstein. By Cartan--Serre~\cite[Thm.~2.8 and Cor.~2.9]{HillString}, $H^7(K;\mathbb Z)=\mathbb Z/2$ and $H^9(K;\mathbb Z)=\mathbb Z/3$ have generators $\beta_2\mathrm{Sq}^2\rho_2x$ and $\beta_3\mathcal P^1\rho_3x$. Their reductions generate at the indicated primes and both groups vanish modulo other primes. Thus every degree-seven class modulo a prime lifts integrally, so $H^8(K;\mathbb Z)$ is torsion-free of rank one, generated by $x^2$ by evaluation on $\mathbb HP^2$.

In total degree zero below filtration nine, the reduced $KO$ Atiyah--Hirzebruch spectral sequence (AHSS) on $K^{(9)}$ has only two terms, $\mathbb Z$ in bidegrees $(4,-4)$ and $(8,-8)$. Rational degeneration excludes incoming images. The only possible outgoing differential is $d_5^{4,-4}$. Its target $H^9(K^{(9)};\mathbb Z)$ has torsion subgroup $\mathbb Z/3$ since restriction from $K$ is injective with cokernel in the degree-ten cellular cochains.

If $d_5$ vanished, the generator $\alpha x$ would give a stable bundle
$F$ with $\lambda(F)=x$. It is Spin since $H^1$ and $H^2$ vanish modulo two.
By the splitting principle,
\[
 \mathcal P^1\rho_3\lambda(F)=\rho_3\bigl(p_1(F)^2-2p_2(F)\bigr).
\]
The right side lifts integrally, yet $\beta_3\mathcal P^1\rho_3x\ne0$. Thus $d_5(\alpha x)$ has order three. Exactly the multiples of $3\alpha x$ survive. Since $\alpha$ complexifies to twice the Bott square, $A\in6\mathbb Z$.

Pull back to $\mathbb HP^2$ along the map classifying $u$. Since $p_1(T\mathbb HP^2)=2u$, we have $\widehat A_4=-\tfrac1{12}u$. With $\int u^2=1$, the Spin index $\int\widehat A\,(Au+Cu^2)=C-\tfrac1{12}A$ is integral. This fixes $C$ modulo $\mathbb Z$. Restriction drops filtration nine, and the filtration-eight Bott generator complexifies to a generator, shifting $C$ by one at fixed $A$. Hence
\[
 \mathscr L_8=\mathbb Z\{\Theta,\Xi\},\qquad
 \operatorname{Ph}(\Theta)=6x+\tfrac12x^2,\qquad
 \operatorname{Ph}(\Xi)=x^2 .
\]
Corollary~\ref{cor:kocharge} identifies $\Xi$ integrally with the square of the flux in the top filtration.

\noindent\emph{Integral comparison.}
Since $U=B\mathrm{Spin}(8)^{(8)}$ is $3$-connected, only $H^4(U;\mathbb Z)=\mathbb Z\lambda$ and $H^8(U;\mathbb Z)$ contribute to total degree zero in the reduced $KO$ AHSS. The latter is free by universal coefficients~\cite{QuillenSpin}, since $H_7(U)\cong H_7(K)=0$ by connectivity, rational vanishing and freeness of $H^8(K;\mathbb Z)$. Rational degeneration forces incoming images to be torsion, hence zero in these free groups. Thus the filtration quotients are free subgroups, so $\widetilde{KO}^0(U)$ is torsion-free. Equal characters give $\mathfrak T=\lambda^*\Theta$ integrally on $U$. Pulling back along $f_N\colon X\to U$ gives $\mathfrak T(N)=\Theta_X(f_N^*\lambda)=\Theta_X(a)$, even when $KO^0(X)$ has torsion.
\end{proof}\endgroup
The quaternionic rank is $30=6+8+8+8$. Through degree eight, $\operatorname{Ph}(30+\Theta_X(a))=30+6a+\tfrac12a^2=\tfrac12\partial_a\operatorname{Ph}(\mathcal A(a))$ recovers the variation in \S\ref{sec:mtheory-benchmark}, for the reduced real $E_8$ adjoint $\mathcal A$.

\paragraph{Why dimension twelve is different.} In degree twelve the same expansion gives
\[
 120\bigl[\operatorname{Ph}(\mathfrak T(N))\bigr]_{12}
 =3a^3-a\,p_2(N)+3p_3(N).
\]
The dependence on $N$ persists under nonzero scaling and reappears in the $F_4$ invariants of \S\ref{sec:exceptional}.

\subsection{The sharp obstruction to integral extension}\label{subsec:triality-lattice}\label{lem:leadingKO}
\begingroup
\setlength{\abovedisplayskip}{4pt plus 1pt minus 2pt}
\setlength{\belowdisplayskip}{4pt plus 1pt minus 2pt}
\setlength{\belowdisplayshortskip}{3pt minus 1pt}

Which $Ax+Cx^2$ admit an integral extension $Ax+Cx^2+Dx^3$ (cf.~\cite[\S4.2]{FrancisIntegrals} on Spin characteristic numbers)? The same skeletal argument in dimension twelve gives, for $Y=K^{(13)}$,
\[
 \mathscr L_{12\to8}=\operatorname{im}\Bigl(\widetilde{KO}^0(Y)
       \longrightarrow\widetilde{KO}^0(K^{(8)})\Bigr)\subseteq\mathscr L_8 .
\]
The extension from $K^{(12)}$ to $Y$ is unique since $KO^{-13}(\mathrm{pt})=0$. Put $A_1=\mathcal A(x)$ and $A_2=\mathcal A(2x)-2A_1$.
\Needspace{12\baselineskip}
\begin{theorem}[Sharp integral extension lattice]\label{origin3346}\label{thm:lattice}
\leavevmode
\begin{enumerate}
\item \textbf{Image.} In Pontrjagin character coordinates the two lattices are
\begin{align*}
 \mathscr L_8&=\mathbb Z\{\Theta,\Xi\}
 =\mathbb Z\{6x+\tfrac12x^2,\ x^2\},\\
 \mathscr L_{12\to8}&=\mathbb Z\{60x+6x^2,\ 12x^2\}.
\end{align*}
\item \textbf{Obstruction.} For $m\Theta+n\Xi$ with character $Ax+Cx^2$ there is an exact sequence
\begin{equation}\label{eq:lattice-exact}
\shadedequation{\displaystyle
\begin{tikzcd}[ampersand replacement=\&,cramped,column sep=1.6em]
 0 \arrow[r] \& \mathscr L_{12\to8} \arrow[r] \& \mathscr L_8  \arrow[r,"\ \mathfrak o_{\mathrm{ext}}\ "] \& \mathbb Z/120 \arrow[r] \& 0
\end{tikzcd},
 \quad \mathfrak o_{\mathrm{ext}}(m\Theta+n\Xi)=m-10n=A-10C\bmod120 .}
\end{equation}
The obstruction has order $120/\gcd(120,m-10n)$. Thus $\Theta$ requires a factor $120$, $\Xi$ requires $12$, and $10\Theta+\Xi$ extends directly.
\item \textbf{Construction.} Exactly when $120\mid(m-10n)$, an integral lift is
\[
 F_{m,n}=rA_1+sA_2,\qquad r=\tfrac1{10}m,\qquad s=\tfrac1{120}(10n-m).
\]
\end{enumerate}
\end{theorem}

\begin{proof}
By Theorem~\ref{thm:triality}(ii), $m\Theta+n\Xi$ has $A=6m$ and $C=\tfrac12m+n$. Thus $A-10C=m-10n$ takes every integer value. We show that precisely the multiples of $120$ allow an integral lift.

\smallskip
\noindent\emph{Necessity from Spin indices.}
To eliminate $D$, choose Spin backgrounds with equal cubic flux numbers and distinct mixed gravitational numbers~\cite[\S4.2, table before Thm.~4]{FrancisIntegrals},
\[
 (M_1,x_1)=(\mathbb HP^3,u),\qquad
 (M_2,x_2)=(\mathbb CP^3\times\mathbb CP^3,ab),
\]
where $u=-c_2(H_{\mathbb C})$ and $a,b$ are the hyperplane classes.
Using $p(T\mathbb HP^3)=(1+u)^8/(1+4u)$ and
$p(T\mathbb CP^3)=(1+a^2)^4$ gives
\[
\renewcommand{\arraystretch}{1.24}
\hbox{\small$\displaystyle \begin{array}{c|ccc}
 &\int_{M_i}x_i^3&\int_{M_i}x_i^2\widehat A_4&
 \int_{M_i}x_i\widehat A_8\\ \hline
\rowcolor{tablerow} M_1&1&-\tfrac16&\tfrac1{90}\\
 M_2&1&0&\tfrac1{36}
\end{array}$}
\]
For a rational polynomial $P=Ax+Cx^2+Dx^3$, set
$I_i(P)=\tfrac12\int_{M_i}\widehat A(TM_i)P(x_i)$.
If $P=\operatorname{Ph}(F)$ for $F\in\widetilde{KO}^0(Y)$, these
numbers are the quaternionic indices $I_i(F)$, since complexification
in degree $-12$ doubles the generator. The table gives
\[
 I_1=\tfrac12D-\tfrac1{12}C+\tfrac1{180}A,\qquad I_2=\tfrac12D+\tfrac1{72}A,\qquad
 I_2-I_1=\tfrac1{120}(A+10C).
\]
For $m\Theta$ this difference is $\tfrac{11}{120}m$, independently of $D$. Since $11$ is coprime to $120$, integrality forces $120\mid m$. At $m=60$ the complex difference is $11$, whereas the quaternionic difference $\tfrac{11}2$ detects the missing factor of two. In general, multiplying by $11$ and using $11^2\equiv1\pmod{120}$ gives
\[
 [11(I_2-I_1)]=\bigl[\tfrac1{120}(m-10n)\bigr]\quad\text{in }\mathbb Q/\mathbb Z.
\]

\smallskip
\noindent\emph{Sufficiency from real adjoints.}
On $Y$, $H^4(Y;\mathbb Z)$ classifies $E_8$-bundles~\cite{DFM2003,DMW2000}. Using $-x$ in~\cite[eq.~(4.25)]{FHnon} gives
\[
 \operatorname{Ph}\bigl(\mathcal A(x)\bigr)=60x+6x^2+\tfrac13x^3 .
\]
Thus $A_1|_8=10\Theta+\Xi$ and $A_2|_8=12\Xi$. Solving $10r=m$, $r+12s=n$ gives (iii), with $r,s$ integral whenever $120\mid(m-10n)$. In $12A_1-A_2$ the $12\Xi$ terms cancel, giving the sharp lift of $120\Theta$,
\begin{equation}\label{eq:120lift}
 \mathcal L=14\mathcal A(x)-\mathcal A(2x),\qquad
 \operatorname{Ph}(\mathcal L)=720x+60x^2+2x^3 .\qedhere
\end{equation}

\end{proof}\endgroup
The factor $120$ enters only when we extend $\Theta$ universally to dimension twelve. For the physical charge~\eqref{eq:charge-index-difference}, integration over $S^4$ already gives $\alpha\bigl(30+\Theta_X(a)\bigr)$ by~\eqref{eq:triality-index}.
\subsection{The real index and integral reconstruction}

\begingroup
\setlength{\abovedisplayskip}{4pt plus 1pt minus 2pt}
\setlength{\belowdisplayskip}{4pt plus 1pt minus 2pt}
\setlength{\belowdisplayshortskip}{3pt minus 1pt}
The real index uses $30+\Theta_X(a)$ directly. To express the cup product of two fluxes in $KO^0(X)$, identify $H^8(X;\mathbb Z)$ with $E_2^{8,-8}$ via the Bott generator $\beta$. For $\dim X\le8$, no AHSS differential leaves this term and $F^9=0$. Taking successive quotients by the images of incoming differentials gives
$j_X\colon H^8(X;\mathbb Z)\twoheadrightarrow E_\infty^{8,-8}=F^8KO^0(X)$,
where $F^8$ consists of classes vanishing on the seven-skeleton.

\begin{corollary}[Real index and integral polarization]\label{origin3422}\label{cor:kocharge}
\leavevmode
\begin{enumerate}
\item \textbf{Index.} For a closed Spin eight-manifold $X$ and
$a\in H^4(X;\mathbb Z)$,
\begin{equation}\label{eq:realcharge}
 Q_X(a;q)=\operatorname{Ind}_{KO}\!
 \Bigl(D_X^{\,(30+\Theta_X(a))\otimes\mathbb W_q^{KO}(TX)}\Bigr),
 \qquad
 \mathbb W_q^{KO}(TX)=\bigotimes_{n\geq1}S_{q^n}^{\mathbb R}(TX-8).
\end{equation}
\item \textbf{Polarization.} For $\dim X\le8$, $a,b\in H^4(X;\mathbb Z)$ and $n\in\mathbb Z$,
\begin{align*}
 \Theta_X(a+b)-\Theta_X(a)-\Theta_X(b)&=j_X(a\smile b),\\
 \Theta_X(na)&=n\Theta_X(a)+\tbinom n2\Xi_X(a),\qquad \Xi_X(a)=j_X(a^2).
\end{align*}
\end{enumerate}
\end{corollary}
\begin{proof}
\textup{(i)} Since $TS^4$ is stably trivial, the twist in~\eqref{eq:charge-index-difference} is the complexified pullback from $X$. Integrate first over $S^4$ by~\eqref{eq:triality-index}. With $\beta$ normalized by complex Bott periodicity, $\alpha\beta$ generates $KO^{-12}(\mathrm{pt})$ and complexifies to twice the complex generator, giving the half-index coefficientwise.

\textup{(ii)} On $P=(K\times K)^{(8)}$ write $x_i$ for the universal classes. On each summand of $W=K^{(8)}\vee K^{(8)}$ one flux vanishes, so $\Theta(x_1+x_2)-\Theta(x_1)-\Theta(x_2)$ vanishes there by $\Theta(0)=0$. Exactness for $(P,W)$ gives a lift to $P/W=(K\wedge K)^{(8)}=S^4\wedge S^4$, since the only mixed cell is the product of the two four-cells. The character $x_1x_2$ identifies the lift with the Bott generator of $\widetilde{KO}^0(S^8)$, giving $j_X(a\smile b)$ by naturality.
On the diagonal $x_1x_2$ becomes $x^2=\operatorname{Ph}(\Xi)$. Injectivity on $\mathscr L_8$ gives $\Theta(2x)-2\Theta(x)=\Xi$, hence $\Xi_X(a)=j_X(a^2)$ by pullback. Thus for $(na,a)$ we get $\Theta_X((n+1)a)-\Theta_X(na)=\Theta_X(a)+n\Xi_X(a)$. Both sides of the claimed formula vanish at zero and have this same increment since $\binom{n+1}2-\binom n2=n$. Induct forwards and backwards from zero.
\end{proof}

\smallskip
\noindent\emph{Torsion flux invisible to the charge.}
We choose $L=L^5(5)=S^5/(\mathbb Z/5)$ with scalar action because $6a=a$ for a generator $a$ of $H^4(L;\mathbb Z)=\mathbb Z/5$. Taking $X=L\times S^3$ preserves $H^4$ and gives a Spin eight-manifold as $H^2(X;\mathbb F_2)=0$. Since $a^2=0$ on $L$ by dimension, (ii) gives $5\Theta_X(a)=0$ on $X$. Hence
\[
 p_1\bigl(\Theta_X(a)\bigr)=6a=a\ne0,\qquad
 \operatorname{ord}\bigl(\Theta_X(a)\bigr)=5,\qquad Q_X(a;q)=Q_X(0;q).
\]
Here $p_1(\Theta)=6x$ integrally since $H^4(K^{(8)};\mathbb Z)$ is free. Thus $p_1$ detects $a$ in real $K$-theory, while each Witten coefficient times $\Theta_X(a)$ is torsion, so its index in $KO^{-8}(\mathrm{pt})=\mathbb Z$ vanishes.
\endgroup

\begingroup
\setlength{\abovedisplayskip}{5pt plus 1pt minus 2pt}
\setlength{\belowdisplayskip}{5pt plus 1pt minus 2pt}
\setlength{\belowdisplayshortskip}{3pt minus 1pt}
\paragraph{The cubic ambiguity.}
Lifts of $120\Theta$ agree through degree eight. Adding $I_-$ on $(\mathbb HP^3,-u)$ to $I_1$ cancels odd powers, so $C=-6(I_1+I_-)$. Substitution gives $A=120(I_2-I_1)-10C$ and $D=2I_2-\tfrac1{36}A$. Each difference lowers degree by one, so the third forward difference of $\mathcal A(nx)$ at zero isolates the cubic term,
\[
 A_3=\mathcal A(3x)-3\mathcal A(2x)+3\mathcal A(x),\qquad \operatorname{Ph}(A_3)=\tfrac13(3^3-3\cdot2^3+3)x^3=2x^3.
\]

\begin{theorem}[Integral reconstruction and the cubic ambiguity]\label{origin3486}\label{thm:adjkernel}
For $Y=K^{(13)}$ the following hold.
\begin{enumerate}
\item \textbf{Integral basis.} The map
$(I_1,I_2,I_-)\colon\widetilde{KO}^0(Y)\to\mathbb Z^3$ is an isomorphism.
Both $(A_1,A_2,A_3)$ and
$(\mathcal A(x),\mathcal A(2x),\mathcal A(3x))$ are integral bases.
\item \textbf{Reconstruction.} With $I_j=I_j(F)$, each class is given by
\[
 F=(2I_2+I_--I_1)A_1-(I_2+I_-)A_2+I_1A_3.
\]
\item \textbf{Restriction and normalization.} The sequence
\[
\begin{tikzcd}[ampersand replacement=\&,cramped,column sep=1.9em]
 0 \arrow[r] \& \mathbb Z\{A_3\} \arrow[r] \&   \widetilde{KO}^0(Y)\arrow[r,"\mathrm{res}"] \& \mathscr L_{12\to8}   \arrow[r] \&  0
\end{tikzcd}
\]
splits by the unique lift $F_{m,n}$ with $I_1=0$. Every lift of $m\Theta+n\Xi$ satisfies $F=F_{m,n}+I_1(F)A_3$.
\end{enumerate}
\end{theorem}
\begin{proof}
Indices detect rational characters. In $F^9$, where $F^p$ denotes vanishing on $K^{(p-1)}$, only filtrations ten and twelve contribute in total degree zero since $H^9(Y;\mathbb F_2)=0$ and rows $-11,-13$ vanish. In filtration ten an outgoing differential removes one combination and multiplicativity forces the other to be a boundary.

\smallskip
\noindent\emph{Cohomology in the relevant degrees.}
Put $\bar x=\rho_2x$, $y=\mathrm{Sq}^2\bar x$, $w=\mathrm{Sq}^4y$ and $\tau=\bar x y+w$. Cartan--Serre~\cite[Thm.~2.8]{HillString} gives bases on $Y$
\[
\renewcommand{\arraystretch}{1.2}
\begin{array}{c|ccc}
 j&10&11&12\\ \hline
 \rowcolor{tablerow} H^j(Y;\mathbb F_2)&\bar x y,\ w&
 \mathrm{Sq}^1(\bar x y),\ \mathrm{Sq}^1w&\bar x^3,\ y^2
\end{array}
\]
Both degree-eleven classes lift since $\mathrm{Sq}^1=\rho_2\beta_2$, and degree eleven vanishes modulo odd primes. Thus $H^{12}(Y;\mathbb Z)$ is torsion-free of rank one, generated by $x^3$ by evaluation on $\mathbb HP^3$. Hence $y^2$ has no integral lift and $\beta_2(y^2)\ne0$ despite $\mathrm{Sq}^1(y^2)=0$.

\smallskip
\noindent\emph{The two-primary obstruction.}\phantomsection\label{lem:wud6}
We now localize at two. No differential enters $(4,-4)$ and $\alpha x$ survives over $K^{(9)}$ by \S\ref{subsec:triality-index}. If it survived over $K^{(10)}$, clearing odd denominators would give a stable Spin bundle $F$ with $\lambda(F)$ an odd multiple of $x$. The Spin Wu formulas give
$w_4(F)=\bar x$ and $w_6(F)=y$. Since $w_8(F)$ is a multiple of
$\bar x^2$ and $\mathrm{Sq}^2(\bar x^2)=0$, we would have
\[
 w_{10}(F)=\mathrm{Sq}^2w_8(F)=0,\qquad
 w=\mathrm{Sq}^4w_6(F)=w_4(F)w_6(F)+w_{10}(F)=\bar x y .
\]
Cellular injectivity preserves independence on the ten-skeleton, forcing $d_6(\alpha x)\ne0$ there. On $Y$ the source survives to $E_6$ by the same nine-skeleton calculation. Its differential restricts to this nonzero class by naturality.

In the $KO$ AHSS,
$d_2$ is $\mathrm{Sq}^2\rho_2$ and $\mathrm{Sq}^2$ on rows $0$ and $-1$,
respectively, and $d_3$ is $\beta_2\mathrm{Sq}^2$ on row $-2$
modulo eight~\cite[(5.1)]{GSdiff}, \cite[arXiv Prop.~18]{GSTwistedKO}.
By Cartan and Adem,
\[
 \mathrm{Sq}^2(\bar x y)=y^2,\qquad
 \mathrm{Sq}^2w=\mathrm{Sq}^6y+\mathrm{Sq}^5\mathrm{Sq}^3\bar x=y^2 .
\]
At $(10,-9)$ the incoming $d_2$ vanishes on $x^2$ and the outgoing
$d_2$ leaves only $\eta\beta\tau$, where $\eta\in KO^{-1}(\mathrm{pt})$
is the Hopf element. For $3\le r\le5$ the incoming coefficient groups
vanish, and the outgoing targets lie in row $-11$ or beyond dimension
thirteen. Hence the only possible nonzero value is $d_6(\alpha x)=\eta\beta\tau$.

\smallskip
\noindent\emph{The two differentials in filtration ten.}
At $(10,-10)$ the incoming $d_2$ vanishes on $\bar x^2$ and the outgoing
target is zero. No $d_2$ enters $(13,-12)$, so
\[
 d_3(\eta^2\beta\,\bar x y)=d_3(\eta^2\beta w)
 =\alpha\beta\,\beta_2(y^2)\ne0 .
\]
Only the cycle $\eta^2\beta\tau$ can still contribute torsion. To see that it is a boundary, we use multiplicativity, the permanence of $\eta$ and the relation $\eta\alpha=0$. Indeed,\phantomsection\label{prop:etad3}
\[
 0=d_6(\eta\alpha x)=-\eta\,d_6(\alpha x)
 =-\eta^2\beta\tau\qquad\text{in }E_6^{10,-10}.
\]
For $d_4,d_5$ the incoming sources vanish and outgoing targets exceed dimension thirteen. Thus $E_4^{10,-10}=E_6^{10,-10}$, so $\eta^2\beta\tau$ already vanishes on $E_4$. As it is a $d_3$-cycle on $E_3$, it must be a $d_3$-boundary. For $t=\beta_2y$, $E_3^{7,-8}=\mathbb F_2\{\beta t\}$ since no $d_2$ enters and $H^9(Y;\mathbb F_2)=0$. Hence
\[
 d_3(\beta t)=\eta^2\beta\tau,\qquad
 \operatorname{im}d_3^{7,-8}=\ker d_3^{10,-10},\qquad E_4^{10,-10}=0 .
\]

\smallskip
\Needspace{4\baselineskip}\noindent\emph{Integral reconstruction.}
Since $E_2^{10,-10}$ is two-primary, filtration ten contributes nothing integrally. No differential leaves filtration twelve and all incoming torsion images in $\mathbb Z\{x^3\}$ vanish. Thus $F^9=F^{12}\cong\mathbb Z$ with character generator $2x^3$ by Bott periodicity. Hence $A_3$ generates the kernel and Theorem~\ref{thm:lattice} gives rank three without torsion. Evaluation gives
\[
\renewcommand{\arraystretch}{1.26}
\hbox{\small$\displaystyle \begin{array}{c|l|rrr}
 &\operatorname{Ph}& I_1&I_2&I_-\\ \hline
\rowcolor{tablerow} A_1 &60x+6x^2+\tfrac13x^3&0&1&-1\\
 A_2 &12x^2+2x^3&0&1&-2\\
\rowcolor{tablerow} A_3 &2x^3&1&1&-1
\end{array}$}
\]
The matrix has determinant $-1$ and its inverse gives (ii). The change to adjoint dilations is unitriangular. Since $I_1(A_1)=I_1(A_2)=0$ and $I_1(A_3)=1$, subtracting $I_1(F)A_3$ gives exactly $F_{m,n}$.
\end{proof}

The filtration-ten class survives for $BF_4$ in Theorem~\ref{thm:F4integral}. For $Y$, the three backgrounds give a complete criterion. A polynomial $Ax+Cx^2+Dx^3$ occurs as a character exactly when all three half-indices are integral, equivalently
\[
 A\in60\mathbb Z,\qquad C-\tfrac1{10}A\in12\mathbb Z,\qquad
 D-\tfrac16 C+\tfrac1{90}A\in2\mathbb Z .
\]

We compare the effect of multiplying the flux by an integer with that of applying an Adams operation.

\begin{corollary}[Integral finite differences and Adams operations]\label{origin3534}\label{cor:adjnewton}
For $n\in\mathbb Z$ and $\ell\in\mathbb Z_{>0}$ we have in $\widetilde{KO}^0(Y)$
\[
 \mathcal A(nx)=nA_1+\tbinom n2 A_2+\tbinom n3 A_3,\qquad
 \psi^\ell\bigl(\mathcal A(nx)\bigr)=\mathcal A(\ell^2nx).
\]
\end{corollary}
\begin{proof}
Newton interpolation gives the first identity on characters, using
polynomial binomial coefficients also for negative $n$. The second
follows since $\psi^\ell$ acts on degree $4j$ by $\ell^{2j}$. Theorem~\ref{thm:adjkernel}
implies injectivity of $\operatorname{Ph}$, so both identities hold integrally.
\end{proof}

The third forward difference of $\mathcal A(nx)$ equals $A_3$ for every $n$, so all higher differences vanish. Restriction to dimension eight loses the $A_3$ term with coefficient $I_1(\mathcal A(nx))=\tbinom n3$. For lifts $\mathcal L+kA_3$ of $120\Theta$, what fixes $k$? We first examine the cubic interaction and then show in \S\ref{sec:adtrial} that Adams covariance forces $k=0$.

\subsection{Cubic polarization and shifted flux reversal}

The lift $F_{-1}$ removes the cubic interaction. To retain the classical sign, we seek the smallest positive multiple of $\tfrac16G^3$ realized by an integral lift of $120\Theta$. On a Spin twelve-manifold we also ask whether the half-index density
\[
 \mathcal J_F(x)=\tfrac12\Bigl[\widehat A\,\operatorname{Ph}(F)\Bigr]_{12}
\]
\par\endgroup
\begingroup
\setlength{\abovedisplayskip}{5pt plus 1pt minus 2pt}
\setlength{\belowdisplayskip}{5pt plus 1pt minus 2pt}
\setlength{\belowdisplayshortskip}{3pt minus 1pt}
is odd in $G=x-\tfrac12\lambda$ up to a flux-independent constant. Physical reversal $G\mapsto-G$ sends $x$ to $\lambda-x$. At fixed geometry, for $f(0)=0$ the third cross-effect isolates the interaction of three fluxes by inclusion--exclusion,
\[
 \operatorname{cr}_3 f(a,b,c)=f(a+b+c)-f(a+b)-f(a+c)-f(b+c)
 +f(a)+f(b)+f(c).
\]

\begin{theorem}[Minimal cubic polarization and index normalization]\label{origin3571}\label{thm:primlift}
The lifts $F_k=\mathcal L+kA_3$ of $120\Theta$ satisfy
\[
 I_1(F_k)=k,\qquad \operatorname{cr}_3\mathcal J_{F_k}(a,b,c)=\mu_3(F_k)abc,\qquad \mu_3(F_k)=6(k+1) .
\]
Vanishing index on $(\mathbb HP^3,u)$ and minimal positive cubic polarization each select $\mathcal L=14\mathcal A(x)-\mathcal A(2x)$.
\end{theorem}
\begin{proof}
By~\eqref{eq:120lift} and Theorem~\ref{thm:adjkernel}, $\mathcal L=12A_1-A_2$ has $I_1=0$, so $I_1(F_k)=k$ and $I_2(F_k)=k+11$. Thus
\begin{align*}
 \operatorname{Ph}(F_k)&=720x+60x^2+2(k+1)x^3,\\
 \mathcal J_{F_k}(x)&=(k+1)x^3-\tfrac52\lambda x^2+360\widehat A_8x .
\end{align*}
Terms involving only one or two fluxes cancel in the alternating sum. In $(a+b+c)^3$ the $3!$ permutations of $abc$ agree since the fluxes have even degree. Thus $6(k+1)$ has least positive value six at $k=0$.
\end{proof}

The classical factor $\tfrac16$ cancels the $3!$ permutations, so $\tfrac16G^3$ polarizes to $abc$ and $\mathcal J_{\mathcal L}$ to $6abc$. In the integral basis $\mathcal A(x),\mathcal A(2x),\mathcal A(3x)$ of Theorem~\ref{thm:adjkernel}, the coefficient of $\mathcal A(3x)$ in $\mathcal L+kA_3$ is $k$. Hence only $\mathcal L$ lies in the span of the first two classes. Long-root agreement (\S\ref{sec:exceptional}) and Adams covariance (\S\ref{sec:adtrial}) select the same lift.

\Needspace{12\baselineskip}
\paragraph{Reversing the shifted field.}
At $x=0$ we have $G=-\tfrac12\lambda$. Subtracting the density there gives $\mathcal S(x)=I_{12}(G)-I_{12}(-\tfrac12\lambda)$ with $\mathcal S(0)=0$, as for the reduced adjoint. Since $x\mapsto\lambda-x$ negates $G$ and $I_{12}$ is odd~\cite[\S4.1]{DFM2003}, $\mathcal S(\lambda-x)+\mathcal S(x)=-2I_{12}(-\tfrac12\lambda)=\mathcal S(\lambda)$. For a lift $F$ the defect in this identity is
\[
 R_F(x)=\mathcal J_F(\lambda-x)+\mathcal J_F(x)-\mathcal J_F(\lambda).
\]
Thus $R_F=0$ exactly when the centered density $\widetilde{\mathcal J}_F(G)=\mathcal J_F(G+\tfrac12\lambda)-\tfrac12\mathcal J_F(\lambda)$ is odd in $G$.
\begin{theorem}[The sharp obstruction to shifted flux reversal]\label{origin3594}\label{prop:shiftreversal}
\leavevmode
\begin{enumerate}
\item \textbf{Dilation.} The normalized lift satisfies
$\mathcal J_{\mathcal L}(x)=14\mathcal S(x)-\mathcal S(2x)$.
\item \textbf{Index criterion.} For $F=rA_1+sA_2+tA_3$, reversal holds for all integral fluxes on all Spin twelve-manifolds exactly when $3I_1(F)=2\bigl(I_2(F)+I_-(F)\bigr)$.
\item \textbf{Reversal threshold.} Let $\mathscr L_{\mathrm{rev}}$ consist of restrictions admitting a lift with $R_F=0$ universally. Then
\[
 0\longrightarrow\mathscr L_{\mathrm{rev}}\longrightarrow\mathscr L_{12\to8}
 \xrightarrow{\ \mathfrak o_{\mathrm{rev}}\ }\mathbb Z/3\longrightarrow0,\qquad
 \mathfrak o_{\mathrm{rev}}(m\Theta+n\Xi)=\tfrac1{120}(m-10n)\bmod 3 .
\]
Thus $360\mid(m-10n)$ is necessary and sufficient. The unique such lift is
\[
 F^{\mathrm{rev}}_{m,n}=\tfrac1{10}mA_1+\tfrac1{120}(10n-m)A_2+\tfrac1{180}(m-10n)A_3 .
\]
\end{enumerate}
\end{theorem}
\begin{proof}
Equations~\eqref{eq:flux-half-index-polynomial} and
\eqref{eq:flux-relative-mtheory-polynomial} identify the half-index
density of $\mathcal A(x)$ with $\mathcal S(x)$. Linearity proves (i).

For $F=rA_1+sA_2+tA_3$, write $\operatorname{Ph}(F)=Ax+Cx^2+Dx^3$.
In $\mathcal J_F(x)=\tfrac12D x^3-\tfrac1{24}C\lambda x^2+\tfrac12A\widehat A_8x$
the linear term contributes nothing to $R_F$. The other two give
\[
 R_F(x)=\bigl(\tfrac32D-\tfrac1{12}C\bigr)\lambda x(x-\lambda)
       =(2s+3t)\lambda x(x-\lambda).
\]
On $\mathbb HP^2\times S^4$ take $\lambda=u$ from the first factor
and $x$ the positive generator from the second. Then
$\int\lambda x(x-\lambda)=-1$. Thus $R_F$ vanishes universally exactly when $2s+3t=3I_1-2I_2-2I_-=0$ by Theorem~\ref{thm:adjkernel}. On String backgrounds, or whenever $\lambda$ vanishes rationally, this mixed flux--gravity defect vanishes automatically.
For an extendible class set $d=\tfrac1{120}(m-10n)=-s$ by Theorem~\ref{thm:lattice}. For every lift $3t-2d\equiv d\bmod3$, with residue one on $120\Theta$. The unique correction $t=\tfrac23d$ is integral exactly when $3\mid d$.
\end{proof}
Hence $\mathscr L_{\mathrm{rev}}=\mathbb Z\{10\Theta+\Xi,36\Xi\}$, with cyclic quotient of order $360$ in $\mathscr L_8$ and least multiplier for $m\Theta+n\Xi$ equal to $360/\gcd(360,m-10n)$. Reversal fixes the mixed quadratic coefficient by $C=18D$ but allows a linear gravitational term. By~\eqref{eq:flux-half-index-polynomial},
\[
 \mathcal J_F(x)=3D\,\mathcal S(x)+\bigl(\tfrac12 A-90D\bigr)\widehat A_8x .
\]
At $120\Theta$ the index selects $\mathcal L$, whose reversal defect persists under integral corrections since $3k-2\ne0$ for $k\in\mathbb Z$. At $360\Theta$ the unique reversal-compatible lift gives $\mathcal J_{3\mathcal L+2A_3}(x)=30\mathcal S(x)+180\widehat A_8x$.

Before refining the phase differentially in \S\ref{sec:adtrial}, we ask how the two root lengths of $F_4$ distinguish lifts.
\endgroup

\section{Triality and integral descent in \texorpdfstring{$F_4$}{F4}}\label{sec:exceptional}
Triality permutes the three representations in Theorem~\ref{thm:triality}. The long roots of $F_4$ form $D_4$ and $W(F_4)=W(D_4)\rtimes S_3$ incorporates these permutations. The trace-free exceptional Jordan algebra gives~\cite[\S3.4, eq.~(7)]{BaezTrial}
\[
 \mathbf{26}\big|_{\mathrm{Spin}(8)}=2\cdot\mathbf1+\mathbf8_v+\mathbf8_s+\mathbf8_c,\qquad T=\mathbf{26}-26,\qquad T|_{\mathrm{Spin}(8)}=\mathfrak T .
\]
We use both root lengths to distinguish lifts without assuming extra gauge symmetry on the branes. For $F_4$ in the geometry of the eleven-dimensional supergravity multiplet see~\cite{SatiSuper}.

\Needspace{6\baselineskip}
\subsection{The integral \texorpdfstring{$F_4$}{F4} lattice and root restrictions}\label{subsec:F4lattice}

\begingroup
\setlength{\abovedisplayskip}{4pt plus 1pt minus 2pt}
\setlength{\belowdisplayskip}{4pt plus 1pt minus 2pt}
\setlength{\belowdisplayshortskip}{3pt minus 1pt}
Let $x$ generate $H^4(BF_4;\mathbb Z)$, normalized to restrict to $\lambda$ on $B\mathrm{Spin}(8)$. The long and short root embeddings $\mathrm{Sp}(1)\hookrightarrow F_4$ give two $F_4$ backgrounds from a quaternionic line. Through dimension twelve we use the index background $\mathbb HP^3\subset B\mathrm{Sp}(1)=\mathbb HP^\infty$ of \S\ref{sec:triality}. For $u=-c_2(H_{\mathbb C})=y^2$, coroots $e_1+e_2,2e_1$ give $(y,y,0,0),(2y,0,0,0)$ on the common torus. Thus $\lambda=\tfrac12\sum y_i^2$ gives
\[
 j_\ell,j_{\mathrm s}\colon\mathbb HP^3\to Y_F=(BF_4)^{(13)},\qquad j_\ell^*x=u,\qquad j_{\mathrm s}^*x=2u .
\]

Can we recover $W\in\mathcal K_F=\widetilde{KO}^0(Y_F)$ from $x$ alone? Let $f_x\colon Y_F\to K^{(13)}$ classify $x$ ($KO^{-13}(\mathrm{pt})=0$ ensures independence of cellular choices). Universal operations and classes invisible on root $\nu$ form
\[
 \mathcal U=f_x^*\widetilde{KO}^0(K^{(13)}),\qquad
 \mathcal L_\nu=\ker(j_\nu^*\colon\mathcal K_F\to\widetilde{KO}^0(\mathbb HP^3)),\quad \nu=\ell,\mathrm s.
\]
Descent along $\nu$ requires agreement there with a universal class, i.e. $W\in\mathcal U+\mathcal L_\nu$. Let $F^p$ denote classes vanishing on the $(p-1)$-skeleton. For the reduced adjoint $A$ and complement $B$ in $\Lambda^2\mathbf{26}=\mathbf{52}\oplus\mathbf{273}$, cancel successively the linear and quadratic character terms by setting
\begin{equation}\label{eq:Fprimitive}
 D=A-3T,\qquad P=B-21T-14D=B+21T-14A .
\end{equation}

Through degree eight $120T$ agrees with~\eqref{eq:120lift}. Their discrepancy defines the exceptional degree-twelve invariant
\[
 O=\operatorname{Ph}_{12}(120T-f_x^*\mathcal L)=120\operatorname{Ph}_{12}(T)-2x^3 .
\]
On $B\mathrm{Spin}(8)$, $x=\lambda$ and $O=\lambda^3-\lambda p_2+3p_3$ by \S\ref{subsec:triality-index}. The $p_3$ term gives rational independence.
\Needspace{9\baselineskip}
\begin{theorem}[The integral $F_4$ lattice and root restrictions]\label{origin3682}\label{thm:F4integral}
\leavevmode
\begin{enumerate}
\item \textbf{Integral basis and filtration.} The map $RO(F_4)\to KO^0(Y_F)$ is onto and the reduced group is free,
\[
 \mathcal K_F=\mathbb Z\{T,D,A_3,P\},\quad
 F^{10}=\mathbb Z\{A_3,P\},\quad F^{12}=\mathbb Z\{A_3,2P\}.
\]
Thus $P$ has infinite order but generates $F^{10}/F^{12}\cong\mathbb Z/2$ modulo $F^{12}$. This gives a nonsplit extension.
\item \textbf{Universal flux operations.} $\mathcal K_F=\mathcal U\oplus\mathbb Z T$ and $[P]=120[T]$ modulo $\mathcal U$. Let $[O]$ extract the second coordinate in the integral basis $x^3,O$ of $H^{12}(Y_F;\mathbb Z)$. Then $\mathcal U=\mathbb Z\{A_1,A_2,A_3\}=\ker\delta_F$ for
\[
 \delta_F(W)=120[O]\operatorname{Ph}_{12}(W)=m-10n+120d,\qquad W=mT+nD+cA_3+dP .
\]
\item \textbf{Jointly injective restrictions.} $\mathcal L_\ell=\mathbb Z P$ and $\mathcal L_{\mathrm s}=\mathbb Z(2P-A_3)$ intersect each other and $\mathcal U$ trivially.
\item \textbf{Descent.} The long and short roots detect $\delta_F(W)$ modulo $120$ and $240$, with $[T]$ generating
\begin{equation}\label{eq:F4quotient}
\begin{aligned}
 \mathcal K_F/(\mathcal U+\mathcal L_\ell)&\cong\mathscr L_8/\mathscr L_{12\to8}\cong\mathbb Z/120,\\
 \mathcal K_F/(\mathcal U+\mathcal L_{\mathrm s})&\cong\mathbb Z/240 .
\end{aligned}
\end{equation}
The least positive multiplier for descent is $N/\gcd(N,\delta_F(W))$ for $N=120$ or $240$, respectively.
\end{enumerate}
\end{theorem}

\begin{proof}
Under $F_4\times G_2$, $\mathbf{248}=(\mathbf{52},\mathbf1)\oplus(\mathbf1,\mathbf{14})\oplus(\mathbf{26},\mathbf7)$~\cite[\S4.6, Thm.~8]{BaezTrial}. Restricting to $F_4$ and subtracting ranks gives $A_1=A+7T$ in the long-root normalization. Using $2(A+B)=52T+T^2-\psi^2T$ in~\eqref{eq:Fprimitive} gives\phantomsection\label{sec:F4chars}
\[
\renewcommand{\arraystretch}{1.24}
\setlength{\arraycolsep}{7pt}
\begin{array}{c|rrrr}
 \operatorname{Ph}&x&x^2&x^3&O\\ \hline
 \rowcolor{tablerow}T&6&\tfrac12&\tfrac1{60}&\tfrac1{120}\\
 D&0&1&\tfrac16&-\tfrac1{12}\\
 \rowcolor{tablerow}A_3&0&0&2&0\\
 P&0&0&0&1
\end{array}
\]
Through degree twelve, Toda~\cite[\S1, pp.~97--100, Thms.~I--III]{TodaF4} gives mod-two polynomial generators $\bar x=\rho_2x,y=\mathrm{Sq}^2\bar x,\mathrm{Sq}^1y$. In degrees $7,11$ the generators $\mathrm{Sq}^1y,\mathrm{Sq}^1(\bar x y)$ lift integrally by Bocksteins, and both groups vanish at odd primes. Thus $H^j(BF_4;\mathbb Z)$ for $j=4,8,12$ is torsion-free of respective ranks $1,1,2$ by universal coefficients and the polynomial generators in degrees $4,12$ at primes $\ge5$. Modulo three, Toda's $\mathcal P^1 x_4=x_4^2-x_8$ and $\delta x_8=x_9\ne0$ give $\beta_3\mathcal P^1\rho_3x\ne0$ since $\rho_3x=\pm x_4$.

The reduced $KO$ AHSS in total degree zero thus has only these free terms and $H^{10}(-;\mathbb F_2)=\mathbb F_2\{\bar x y\}$. Rational degeneration excludes incoming images in free terms. As in Theorem~\ref{thm:triality}(ii), $3\mid m$ for $\lambda=mx$, so $T,D$ realize the least leading terms $6x,x^2$. No differential leaves filtration twelve, so $\tfrac12\operatorname{Ph}_{12}$ identifies $F^{12}$ with $H^{12}(Y_F;\mathbb Z)$ by Bott periodicity.

The lower quotients are free, so $P,A_3\in F^{10}$. Since $[F^{10}:F^{12}]\le2$, $2P\in F^{12}$ and $O=\tfrac12\operatorname{Ph}_{12}(2P)$ is integral.

On $(x^3,O)$ the $u^3$ coefficients $e_\ell,e_{\mathrm s}$ give $(1,0),(8,8)$. To recover the integral lattice in filtration twelve, we resolve the index-eight ambiguity in these two restrictions. Via $H^{12}(BF_4)\cong H^{12}(Y_F)$, restrict to the realified standard $\mathrm{SU}(3)$ bundle plus two trivial lines. The $c_3^2$ coefficient $b$ supplies the coprime factor $3$, giving $(0,3)$ since $\lambda=-c_2$, $p_2=c_2^2$, $p_3=c_3^2$. Thus for integral $h=mx^3+nO$,
\[
 m=e_\ell(h),\qquad n=3b(h)-e_{\mathrm s}(h)+8e_\ell(h).
\]
Thus $x^3,O$ form an integral basis. Primitivity excludes $P$ from $F^{12}$ since $\tfrac12O$ is nonintegral. Hence the filtration-ten class survives, unlike in Theorem~\ref{thm:adjkernel}. Parity of the $O$ coefficient detects this quotient, so $A_3\in F^{12}$. Normalized characters give $F^{12}=\mathbb Z\{A_3,2P\}$, hence $F^{10}=\mathbb Z\{A_3,P\}$ is free, proving nonsplitting.

Character injectivity now gives $A_3=(\psi^2-16)D+4P-TD$, proving surjectivity from $RO(F_4)$, and
\[
 A_1=10T+D,\qquad A_2=12D+P,\qquad P=A_2-12A_1+120T.
\]
Thus $T,A_1,A_2,A_3$ form a basis with $T$-coordinate $\delta_F$. Every universal class has degree-twelve character proportional to $x^3$ by rational naturality. Conversely $A_1,A_2,A_3$ are universal, proving (ii) independently of Theorem~\ref{thm:adjkernel}. Hence a universal extension of $m\Theta+n\Xi$ forces $m-10n+120d=0$, and $d=(10n-m)/120$ suffices when integral. The root table below gives (iii), with $\delta_F(P)=120$, $\delta_F(2P-A_3)=240$. Modulo $F^{10}=\mathbb ZA_3+\mathcal L_\ell$, $T,D$ recover $\Theta,\Xi$, giving~\eqref{eq:F4quotient}.
\end{proof}
\endgroup
\subsection{Quaternionic indices and the choice of lift}\label{subsec:rootindices}
\setlength{\abovedisplayskip}{4pt plus 1pt minus 2pt}
\setlength{\belowdisplayskip}{4pt plus 1pt minus 2pt}
\setlength{\belowdisplayshortskip}{3pt minus 1pt}

Two quaternionic indices distinguish the lifts. For the reduced Hopf class $z=[H_{\mathbb C}]-2$ in $K^0(\mathbb HP^3)=\mathbb Z[z]/(z^4)$, substitute $\operatorname{ch}(z)=u+\tfrac1{12}u^2+\tfrac1{360}u^3$ in the \hyperref[sec:F4chars]{character table} to obtain
\[
\renewcommand{\arraystretch}{1.15}
\begin{array}{c|cccc}
 \text{Complexification}&T&D&A_3&P\\ \hline
 \rowcolor{tablerow}j_\ell^*&6z&z^2&2z^3&0\\
 j_{\mathrm s}^*&12z+z^2&4z^2&16z^3&8z^3
\end{array}
\]
The cellular filtration gives torsion-free $KO^0(\mathbb HP^3)$, hence injective complexification. The complex Dirac indices of $z,z^2,z^3$ are $0,0,1$ by Theorem~\ref{thm:lattice}. Thus the quaternionic index $I_\nu$ extracts half the cubic coefficient. For $W=mT+nD+cA_3+dP$,
\[
 I_\ell=c,\quad I_{\mathrm s}=8c+4d,\qquad W=mT+nD+I_\ell A_3+\bigl(\tfrac14 I_{\mathrm s}-2I_\ell\bigr)P .
\]
Thus $(m,n,I_\ell,\tfrac14I_{\mathrm s})$ are integral coordinates. Universal lifts at fixed $m,n$ correspond to pairs satisfying
\[
 \shadedequation{m-10n=30(8I_\ell-I_{\mathrm s}),\qquad (I_\ell,I_{\mathrm s})\in\mathbb Z\times4\mathbb Z.}
\]
Since $mT+nD$ has both indices zero, a lift agrees with it on a given root exactly when that index vanishes.
\Needspace{9\baselineskip}
\begin{corollary}[Root restrictions and the three lifting thresholds]\label{origin3763}\label{cor:F4double}
For $m\Theta+n\Xi$ the indicated divisibility is equivalent to existence of a unique lift with the given normalization. The table gives the first cases for $\Theta$, with reversal imposed on the local density.
\[
 \renewcommand{\arraystretch}{1.26}
 \hbox{\small$\displaystyle \begin{array}{l|c|c|c|l}
 \textnormal{Normalization}&\textnormal{Index criterion}&\textnormal{Existence}&\textnormal{Least multiple}&\textnormal{Selected lift}\\\hline
\rowcolor{tablerow} \textnormal{Long-root agreement}&I_\ell=0&120\mid(m-10n)&120\Theta&\mathcal L\\
 \textnormal{Short-root agreement}&I_{\mathrm s}=0&240\mid(m-10n)&240\Theta&2\mathcal L+A_3\\
\rowcolor{tablerow} \textnormal{Shifted flux reversal}&I_{\mathrm s}=2I_\ell&360\mid(m-10n)&360\Theta&3\mathcal L+2A_3
 \end{array}$}
\]
One lift satisfies any two conditions exactly for $m=10n$, $F=nA_1$, when all three hold. Moreover,
\begin{equation}\label{eq:F4split}
\begin{aligned}
 120T&=\underbrace{\mathcal L}_{\in\mathcal U}+\underbrace{P}_{\in\mathcal L_\ell},\\
 240T&=\underbrace{2\mathcal L+A_3}_{\in\mathcal U}+\underbrace{(2P-A_3)}_{\in\mathcal L_{\mathrm s}} .
\end{aligned}
\end{equation}
\end{corollary}
\begin{proof}
For a universal lift $F=rA_1+sA_2+tA_3$, put $i=I_\ell=t$ and $j=I_{\mathrm s}=4(s+2t)$. Thus $i=I_1$ and $j=8I_1-4I_2-4I_-$ by Theorem~\ref{thm:adjkernel}. Theorem~\ref{prop:shiftreversal} identifies reversal with
$\tfrac12j-i=3I_1-2I_2-2I_-=0$.

For an extendible operation write $d=\tfrac1{120}(m-10n)=2i-\tfrac14j\in\mathbb Z$. Setting $i=0$, $j=0$ or $j=2i$ gives respectively $j=-4d$, $2i=d$ or $3i=2d$, proving uniqueness and the thresholds. Adding $A_3$ shifts $(i,j)$ by $(1,8)$, so the remaining obstructions to short-root agreement and reversal are well defined,
\[
 \mathfrak o_{\mathrm s}\equiv\tfrac14j\equiv d\pmod2,\qquad
 \mathfrak o_{\mathrm{rev}}\equiv\tfrac12j-i\equiv d\pmod3 .
\]
Any two conditions force $i=j=0$, hence $F=nA_1$. Finally $\mathcal L=12A_1-A_2=120T-P$ gives~\eqref{eq:F4split}.
\end{proof}

For $p\mathcal L+kA_3$ the indices $(k,4(2k-p))$ give $k=0,\tfrac12p,\tfrac23p$ in table order. Realizing all three normalizations separately requires $2\mid p$ and $3\mid p$. Thus $720\Theta$ is the least positive multiple of $\Theta$ admitting a distinct lift for each normalization. The long-root, short-root and shifted reversal conditions select $6\mathcal L$, $6\mathcal L+3A_3$ and $6\mathcal L+4A_3$, respectively. Only the cubic term changes, leaving flux quantization fixed.

\paragraph{The preferred lift as a virtual representation.}
By~\eqref{eq:Fprimitive} and~\eqref{eq:F4split}, $\mathcal L=120T-P=120T-(B+21T-14A)=99T+14A-B$. Since $j_\ell^*P=0$ and $\operatorname{Ph}_{12}(P)=O$, subtracting $P$ preserves the long-root restriction and cancels the exceptional term. This gives the unique class depending only on $x$ with that restriction.

\section{Adams covariance and the M-theory phase}
\setlength{\abovedisplayskip}{4pt plus 1pt minus 2pt}
\setlength{\belowdisplayskip}{4pt plus 1pt minus 2pt}
\setlength{\belowdisplayshortskip}{3pt minus 1pt}
\label{sec:adtrial}

We show that Adams covariance singles out $\mathcal L$ among the lifts of $120\Theta$. On quaternionic backgrounds we recover the same lift by requiring the relative $C$-field phase to match the triality eta phase for every connection.

\subsection{Adams covariance and the preferred lift}

We choose $\psi^2 E=\operatorname{Sym}^2 E-\Lambda^2 E$ because its Thom multiplier for the vector representation is the sum of the two half-spin representations. Since $\psi^2$ doubles weights, it scales degree-four characters by $2^2$. Corollary~\ref{cor:adjnewton} gives $\psi^2\mathcal A(x)=\mathcal A(4x)$ integrally. Doubling the flux label gives $\mathcal A(2x)$, while the Hecke trace in \S\ref{subsec:full-flux-isogeny-test} varies the curve at fixed flux. For $W=V,S=S^+,C=S^-$ of $G=\mathrm{Spin}(8)$, the Thom isomorphism expresses the change in the Bott-normalized Thom class by a unique multiplier, the \emph{cannibalistic class} $\rho^2(W)$,
\[
 u_W=\beta U_W\in KO^0_{G,c}(W),\qquad \psi^2u_W=u_W\rho^2(W).
\]
\Needspace{12\baselineskip}
\begin{proposition}[The integral triality multiplier]\label{origin3845}\label{prop:incidence}
\leavevmode
\begin{enumerate}
\item \textbf{Triality.} We have $\rho^2(V)=S+C$ and cyclically, so $\tfrac12\sum_W\rho^2(W)=(24+T)|_G$ recovers the transverse module of Theorem~\ref{thm:triality}.
\item \textbf{Integral normalization.} On the long root, $z=[H_{\mathbb C}]-2$ satisfies
\[
 \psi^2z=(4+z)z,\qquad (j_\ell^*(24+T))_{\mathbb C}=6(4+z).
\]
Six is the least positive $b$ for which $b(4+z)$ lies in the complexified long-root image of $KO^0(Y_F)$.
\item \textbf{Independence.} All lifts of $6(4+z)$ act identically by multiplication on $\mathcal K_F$.
\end{enumerate}
\end{proposition}
\begin{proof}
Pulling the Thom identity back along the zero section gives $\psi^2e(V)=e(V)\rho^2(V)$. The maximal torus character ring is a domain, so we can cancel the nonzero Euler character. Since $\psi^2$ doubles weights,
\[
 \operatorname{ch}(\rho^2(V))=\frac{\psi^2e(V)}{e(V)}
 =\prod_{i=1}^4\frac{e^{y_i}-e^{-y_i}}{e^{y_i/2}-e^{-y_i/2}}
 =\prod_{i=1}^4(e^{y_i/2}+e^{-y_i/2}).
\]
Each weight $\tfrac12(\pm y_1\pm y_2\pm y_3\pm y_4)$ occurs once, in $S$ or $C$ according as the number of minus signs is even or odd. Characters detect $RO(G)$, so $\rho^2(V)=S+C$ and triality gives (i). 
For $h=[H_{\mathbb C}]=z+2$, $\Lambda^2h=\det h=1$, so $\psi^2h=h^2-2\Lambda^2h=h^2-2$. Hence $\psi^2z=\psi^2h-2=(z+2)^2-4=z(4+z)$. By \S\ref{subsec:rootindices} the reduced long-root image is spanned by $6z,z^2,2z^3$. The $z$-coefficient of $b(4+z)$ thus forces $6\mid b$, and $24+T$ realizes $b=6$. Lifts differ by multiples of $P\in F^{10}$, which annihilates $\mathcal K_F=F^4$ since $F^{14}=0$ on $Y_F$.
\end{proof}

We call $W\in\mathcal K_F$ \emph{Adams covariant} if $\mathfrak D(W):=6\psi^2W-(24+T)W=0$, extending the law for $z$.

\Needspace{6\baselineskip}
\begingroup
\setlength{\abovedisplayskip}{5pt plus 1pt minus 2pt}
\setlength{\belowdisplayskip}{5pt plus 1pt minus 2pt}
\begin{theorem}[Adams covariance and the preferred lift]\label{origin3865}\label{thm:adkernel}
\leavevmode
\begin{enumerate}
\item \textbf{Integral defect and kernel.} For $W=mT+nD+cA_3+dP$,
\[
 \mathfrak D(W)=6nA_2+(21n+360c)A_3+3\delta_F(W)P,\qquad
 \ker\mathfrak D=\mathbb Z(120T-P)=\mathbb Z\mathcal L .
\]
\item \textbf{Universal lifts.} For $F\in\mathcal U$ over $m\Theta+n\Xi$, covariance means $n=I_\ell(F)=0$, selecting $\mathcal L$ over $120\Theta$.
\[
 \shadedequation{\mathfrak D(F)=6nA_2+\bigl(21n+360I_\ell(F)\bigr)A_3,\qquad \mathfrak D(F_k)=360kA_3.}
\]

\item \textbf{Action on descent obstructions.} On both quotients of Theorem~\ref{thm:F4integral},
$\psi^r$ acts by $r^6$ for $r\in\mathbb Z_{>0}$.
\end{enumerate}
\end{theorem}
\begin{proof}
On the long root $W$ complexifies to $6mz+nz^2+2cz^3$. Substituting $\psi^2z=4z+z^2$ modulo $z^4$ gives
\[
 (j_\ell^*\mathfrak D(W))_{\mathbb C}=72nz^2+(42n+720c)z^3 .
\]
Since $A_2,A_3$ restrict to $12z^2,2z^3$, this determines the quadratic and cubic contributions up to $\mathbb ZP$ by Theorem~\ref{thm:F4integral}. The exceptional coefficient satisfies $\delta_F\psi^r=r^6\delta_F$ by degree twelve, proving (iii). The reduced product $TW$ has only $x^3$ in degree twelve. Thus $\delta_F(\mathfrak D(W))=(6\cdot64-24)\delta_F(W)$, and $\delta_F(P)=120$ gives the last term. Independence of $A_2,A_3,P$ forces $n=c=\delta_F(W)=0$ for covariance, hence $W=-d\mathcal L$. For universal lifts $\delta_F(F)=0$ and $c=I_\ell(F)$, giving (ii).
\end{proof}

Minimal positive polarization, long-root agreement and Adams covariance each select $\mathcal L$. For $p\mathcal L+kA_3$, covariance requires $k=0$ and shifted reversal requires $3k=2p$ (Theorem~\ref{prop:shiftreversal}). Only the zero lift satisfies both universally. Which lift does the triality eta invariant select when compared with a relative combination of eleven-dimensional M-theory phases?

\subsection{The differential M-theory phase on quaternionic backgrounds}

Each of $V,S,C$ occurs twice among the multipliers of Proposition~\ref{prop:incidence}(i), so removing ranks gives $2(V+S+C-24)=2\mathfrak T$. In the long-root quotient~\eqref{eq:F4quotient}, $[T]$ has order $120$, so $60$ is the least multiplier for which $2T$ descends. For $\pi_W\colon W\to\mathrm{pt}$ put $\pi_{W*}=\beta^{-1}(\pi_W)_!$. Since $\pi_{W*}u_W=1$, the projection formula gives
\begin{equation}\label{eq:tritrans}
 \mathfrak X=60\sum_{W=V,S,C}\pi_{W*}
  \Bigl(u_W\,\pi_W^*\widetilde{\rho^2(W)}\Bigr)
 =120\mathfrak T .
\end{equation}
On the long root $W=H_{\mathbb R}\oplus\mathbb R^4$ and $j_\ell^*\mathcal L=120j_\ell^*T$ by~\eqref{eq:F4split}. Thus~\eqref{eq:tritrans} constructs the twist for the eta invariant directly from triality. Taking the Thom inverse before introducing connections avoids differential Riemann--Roch corrections and inverting two for periodic differential $\psi^2$~\cite[Thms.~57 and 81]{GSdiff}.
\endgroup
\begingroup
\setlength{\abovedisplayskip}{4pt plus 1pt minus 1pt}
\setlength{\belowdisplayskip}{4pt plus 1pt minus 1pt}
\paragraph{The relative $C$-field phase.}
On a closed Riemannian Spin eleven-manifold $Y$, shifted fields form a torsor with differences $\check a$ in $\widehat H^4(Y;\mathbb Z)$. Choose $\check C_0$ with trivial $E_8$ connection, zero three-form and curvature $-\tfrac12\lambda(\nabla^{TY})$. At fixed metric the Rarita--Schwinger factor cancels in $\Phi_n(\check a)=\Phi_Y(\check C_0+n\check a)/\Phi_Y(\check C_0)$~\cite{DFM2003,WittenCField}. Exponentiating $\mathcal L=14A_1-\mathcal A(2x)$ and the third difference $A_3$ gives, for $k\in\mathbb Z$,
\[
 \Psi_k(\check a)=\frac{\Phi_1(\check a)^{14}}{\Phi_2(\check a)}
 \biggl(\frac{\Phi_3(\check a)\Phi_1(\check a)^3}{\Phi_2(\check a)^3}\biggr)^k .
\]
The Deligne--Beilinson product~\cite{GSMassey} gives $\int_Y\check a^3\in\widehat H^{12-11}(\mathrm{pt};\mathbb Z)=\mathbb R/\mathbb Z$.

\paragraph{The quaternionic eta invariant.}
A quaternionic line $(H,\nabla^H)$ induces $\check x=-\widehat c_2(H,\nabla^H)$ and $\mathfrak X_H$ from~\eqref{eq:tritrans}. For $z=[H_{\mathbb C}]-2$, realification satisfies $c(r(z^3))=z^3+\overline{z^3}=2z^3=(j_\ell^*A_3)_{\mathbb C}$ by quaternionic symmetry. Complexification is injective on $\mathbb HP^3$, through which $H$ is classified, so $F_k$ restricts to
\[
 \mathfrak X_{H,k}=\mathfrak X_H+k\,r(z^3),\qquad k\in\mathbb Z .
\]
For a real virtual twist $E$ with connection write $\xi(D)=\tfrac12(\eta(D)+\dim_{\mathbb C}\ker D)$. The quaternionic half-index gives the boundary phase $\mathscr P_Y(E)=\exp(\pi i\,\xi(D_{Y,E_{\mathbb C}}))$. We use the connection induced by $H$.

\Needspace{7\baselineskip}
\begin{theorem}[The M-theory phase and the preferred lift]\label{origin3960}\label{thm:tridiff}
\leavevmode
\begin{enumerate}
\item \textbf{Quaternionic eta realization.} For every $k\in\mathbb Z$ and the induced connections,
\[
 \shadedequation{ \mathscr P_Y(\mathfrak X_{H,k})=\Psi_k(\check x)
 =\mathscr P_Y(\mathfrak X_H)\exp\Bigl(2\pi i\,k\int_Y\check x^3\Bigr).}
\]
\item \textbf{General differential cubic law.} For Deligne classes $\check a,\check b,\check c$, write $\Delta_a f(b)=f(b+a)/f(b)$.
The relative phase satisfies the following identities, with the third difference independent of the basepoint.
\[
 \frac{\Psi_k(\check a)}{\Psi_0(\check a)}
 =\exp\Bigl(2\pi i\,k\int_Y\check a^3\Bigr),\qquad
 \Delta_{\check a}\Delta_{\check b}\Delta_{\check c}\Psi_k
 =\exp\Bigl(2\pi i\,6(k+1)\int_Y\check a\cup\check b\cup\check c\Bigr).
\]
\item \textbf{Selection by the fixed triality invariant.} $\mathscr P_Y(\mathfrak X_H)=\Psi_k(\check x)$ for all $(Y,H,\nabla^H)$ exactly when $k=0$, equivalently when $F_k$ is Adams covariant.
\end{enumerate}
\end{theorem}
\begin{proof}
The cells of $B\mathrm{Sp}(1)=\mathbb HP^\infty$ in dimensions $0,4,8$ contribute only $\Omega^{\rm Spin}_{11}=\Omega^{\rm Spin}_7=\Omega^{\rm Spin}_3=0$~\cite{ABPspin} in total degree eleven of the Spin bordism spectral sequence. Hence $(Y,H)$ bounds $(Z,H_Z)$ with product data near $Y$. Write $x_Z$ for the curvature of $\check x_Z$.

For real twists the quaternionic structure on twelve-dimensional half-spinors preserves the APS condition, including zero modes. Evenness of the complex index gives, also for virtual differences~\cite{APSindex,DaiFreed,FMquantum},
\[
 \tfrac12\xi(D_{Y,E_{\mathbb C}})\equiv
 \tfrac12\int_Z[\widehat A(TZ)\operatorname{ch}(E_{\mathbb C})]_{12}
 \pmod{\mathbb Z}.
\]
Each reduced triality module complexifies to $2z$ on the long root. For $x=x_Z$, $\operatorname{ch}(z)=x+\tfrac1{12}x^2+\tfrac1{360}x^3$, so $720z+2kz^3$ has character $720x+60x^2+2(k+1)x^3$ through degree twelve. Thus
\[
 \tfrac12\Bigl[\widehat A\,\operatorname{ch}(720z+2kz^3)\Bigr]_{12}
 =14\mathcal S(x)-\mathcal S(2x)+kx^3 .
\]
The gravitational sign cancels in the ratio, giving $\Phi_n(\check x)=\exp\bigl(2\pi i\int_Z\mathcal S(nx_Z)\bigr)$~\cite[eqs.~(4.2), (4.15)]{DFM2003}. The relative half-index in~\eqref{eq:flux-relative-mtheory-polynomial} and integrality of the cubic number on closed fillings ensure independence of the extension. Since $\mathcal S(3x)-3\mathcal S(2x)+3\mathcal S(x)=x^3$, exponentiation gives $\Psi_k(\check x)$. Differential Stokes gives $\int_Zx_Z^3=\int_Y\check x^3\bmod\mathbb Z$, including flat boundary data. This proves (i).

For arbitrary differential increments the cubic refinement law~\cite[eq.~(9.3)]{DFM2003} gives $\Phi_3\Phi_1^3/\Phi_2^3=\exp(2\pi i\int_Y\check a^3)$. Dilation by $n$ scales the triple product by $n^3$, so $14-2^3+k(3^3-3\cdot2^3+3)=6(k+1)$ proves (ii) at every basepoint.

By (ii) the irrational period in Proposition~\ref{prop:det11}(i) forces $k=0$, so (i) and Theorem~\ref{thm:adkernel} give (iii).
\end{proof}
The same index $k=I_1(F_k)=I_\ell(F_k)$ (Theorem~\ref{thm:adjkernel} and \S\ref{subsec:rootindices}) gives the Adams defect $360kA_3$ and multiplies the cubic period $\int_Y\check a^3$ in the phase ratio $\Psi_k/\Psi_0$. How much of $k$ can a single background detect?
\begin{proposition}[Detection by connections and torsion]\label{origin3996}\label{prop:det11}
Two phases $\Psi_k,\Psi_{k'}$ agree at $\check a$ exactly when $(k-k')\int_Y\check a^3=0$ in $\mathbb R/\mathbb Z$.
\begin{enumerate}
\item \textbf{Sphere.} On the unit $S^{11}\subset\mathbb R^{12}$ set
$\alpha=\tfrac12\sum_{j=1}^6(u_j\,dv_j-v_j\,du_j)$.
On the trivial quaternionic line take $A_t=\operatorname{diag}(it\alpha,-it\alpha)$.
For $\check x_t=-\widehat c_2(d+A_t)$ the ratio $\Psi_k(\check x_t)/\Psi_0(\check x_t)=\exp\bigl(2\pi i\,\tfrac1{64}kt^6\bigr)$ distinguishes all $k$ at $t=\sqrt[12]{2}$.
\item \textbf{Flat lines.} On the scalar lens space $L^{11}(q)$,
$q\ge2$, let $J$ be the flat line of the defining character.
For $H=J\oplus J^{-1}$ we have $\Psi_k(\check x)=\Psi_0(\check x)$
exactly when $q\mid k$.
\end{enumerate}
\end{proposition}
\begin{proof}
By Theorem~\ref{thm:tridiff}(ii) it suffices to compute the cubic period. We choose $A_t$ to vary the period on a fixed trivial bundle. Its diagonal form gives opposite Chern roots $\pm(t/2\pi)d\alpha$ on $D^{12}$, so $x_t=-c_2=(t/2\pi)^2(d\alpha)^2$. The standard symplectic form $d\alpha$ satisfies $\int_{D^{12}}(d\alpha)^6=6!\operatorname{vol}(D^{12})=\pi^6$. Thus by differential Stokes $\int_{S^{11}}\check x_t^3\equiv(t/2\pi)^6\pi^6=\tfrac1{64}t^6\bmod\mathbb Z$. At $t=\sqrt[12]{2}$ the period $\sqrt2/64$ is irrational, so $(k-k')\sqrt2/64$ is integral only for $k=k'$.

The circle bundle $\pi:L^{11}(q)\to\mathbb CP^5$ is Spin since its base is Spin. With $h$ the hyperplane class, the Euler class $\pm qh$ and Gysin sequence give generators $e^2,e^4$ in degrees four and eight for $e=c_1(J)=\pm\pi^*h$. Since $-c_2(H)=e^2$, their perfect torsion linking pairing gives a cubic period of exact order $q$~\cite[eq.~(9.10)]{DFM2003}.
\end{proof}
Thus one sphere connection detects $k$ completely, while each flat example detects $k$ modulo $q$.
\endgroup

\section{M-string chirality and the Spin extension}
\setlength{\abovedisplayskip}{4pt plus 1pt minus 2pt}
\setlength{\belowdisplayskip}{4pt plus 1pt minus 2pt}
\setlength{\belowdisplayshortskip}{3pt minus 1pt}
\label{sec:mstring}
Adams covariance fixes $\mathcal L$. To see how the M-string detects the remaining Spin correction $h(q)p_1$ in~\eqref{eq:spin-extension-family}, we compare worldsheet chirality with the transverse representation of Theorem~\ref{thm:triality}. The reduced charge then determines powers of the relative Pfaffian.

\subsection{M-string chirality and the normal half-spin representation}
\begin{figure}[htbp]
\centering
\newcommand{\fiveplane}[1]{%
\begin{scope}[shift={(#1,0)}]
\shade[left color=figblue!30,right color=figblue!8,opacity=.82]
 (-1.15,-1.87)--(1.15,-.72)--(1.15,1.87)--(-1.15,.72)--cycle;
\foreach \t in {-.69,-.23,.23,.69}
 \draw[figblue,opacity=.18,thin] (\t,{.5*\t-1.295})--(\t,{.5*\t+1.295});
\draw[figblue,thick] (-1.15,-1.87)--(1.15,-.72)--(1.15,1.87)--(-1.15,.72)--cycle;
\node[ink] at (0,2.22) {\textbf{M5}\quad $0,1,2,3,4,5$};
\end{scope}}
\def\diagramArtwork{%
\begin{scope}[font=\small,scale=.93,xscale=1.13,>=Stealth]
\fiveplane{0}
\shade[top color=rust!14,bottom color=rust!40]
 (-.74,-.37)--(.74,.37)--(6.74,.37)--(5.26,-.37)--cycle;
\draw[rust!78,thick] (.74,.37)--(6.74,.37) (-.74,-.37)--(5.26,-.37);
\draw[rust,line width=2pt,line cap=round] (-.74,-.37)--(.74,.37);
\node[rust] at (3,0) {\textbf{M2}\quad $0,1,6$};
\fiveplane{6}
\draw[rust,line width=1.6pt,dash pattern=on 0pt off 3.4pt,line cap=round] (5.26,-.37)--(6.74,.37);
\coordinate (leftEnd) at (0,-2.1);\coordinate (rightEnd) at (6,-2.1);
\node[below] at (3,-2.1) {Membrane interval $\ell_6$};
\coordinate (sigma) at (-2.26,1.35);\node[above] at (sigma) {$\Sigma^{01}$};
\coordinate (solid) at (-.14,-.07);\coordinate (origin) at (0,0);
\coordinate (normalT) at (0,-1.04);\node[left=2pt] at (normalT) {$N_T$};
\coordinate (dotted) at (6,0);\coordinate (normalR) at (7.55,1.30);
\node[above right] at (normalR) {$N_R$};
\node[ink,align=center] at (3,1.21) {$N_T:\ 2,3,4,5$};
\node[ink,align=center] at (3,-1.19) {$N_R:\ 7,8,9,10$};
\node[ink,font=\small\bfseries] at (10.49,1.56) {At either boundary};
\tikzset{gradingbox/.style={rounded corners=2pt,align=center,text width=3.48cm,inner sep=4pt}}
\node[gradingbox,draw=figblue,fill=figblue!3] at (10.49,.48)
 {\textcolor{figblue}{Normal half-spin}\\[2pt]\normalsize$[U_{RF}]\mathbin{\textcolor{figblue}{+}}[U_{LI}]$};
\node[gradingbox,draw=rust,fill=rust!3] at (10.49,-.91)
 {\textcolor{rust}{Worldsheet chirality}\\[2pt]\normalsize$[U_{RF}]\mathbin{\textcolor{rust}{-}}[U_{LI}]$};
\end{scope}}
\begin{tikzcd}[execute before arrows={\diagramArtwork},arrows={-Stealth,thick,ink,shorten >=0pt,shorten <=0pt}]
\arrow[from=leftEnd,to=rightEnd,Stealth-Stealth,thin]
\arrow[from=sigma,to=solid,rust,thin]
\arrow[from=origin,to=normalT]
\arrow[from=dotted,to=normalR]
\end{tikzcd}
\caption{An M2 suspended between parallel M5-branes. At each boundary string (solid or dotted), the two fermion sectors have negative normal chirality and opposite worldsheet chiralities.}
\label{fig:interval}
\end{figure}
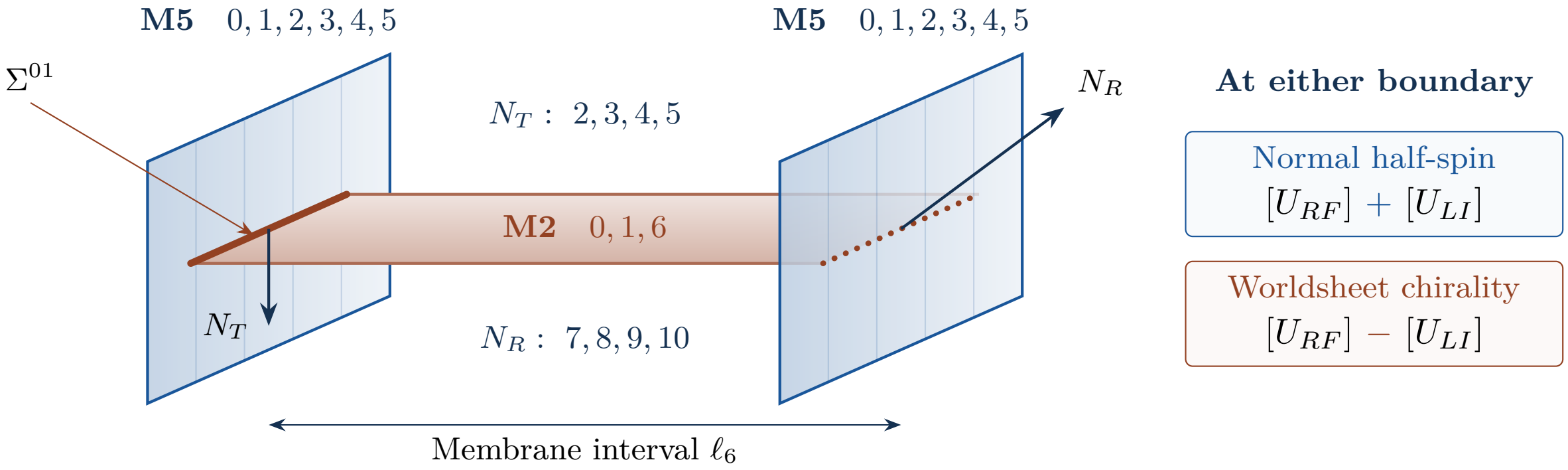

For vanishing background three-form, an M2 suspended between parallel M5s ends on a string $\Sigma$ in each (Figure~\ref{fig:interval}). Taking $N_T$ normal to $\Sigma$ in the M5, $N_R$ transverse to both branes and $\ell_6$ along the interval, we have
\[
 TY|_\Sigma=T\Sigma\oplus\ell_6\oplus N_T\oplus N_R,\qquad
 N=N_T\oplus N_R .
\]
\Needspace{5\baselineskip}
The transverse rotations of the string and the fivebrane R-symmetry preserving $\ell_6$ lift to
\[
 G=\mathrm{Spin}(4)_T\times\mathrm{Spin}(4)_R
 \cong\mathrm{SU}(2)_L\times\mathrm{SU}(2)_R\times\mathrm{SU}(2)_I\times\mathrm{SU}(2)_F .
\]
Here $I,F$ denote the six-dimensional $(1,0)$ R-symmetry and flavor symmetry~\cite{StringAnomaly}. Write $c_A=c_2(S_A)$ for the defining doublets. Their paired quaternionic structures give $S_A\otimes S_B$ a real form $U_{AB}$, so $N_T=U_{LR}$, $N_R=U_{IF}$. We use families or equivariance to see degree-four anomalies on a surface.

Worldsheet and normal four-plane chiralities are measured by $\gamma=\Gamma_{01}$, $t=\Gamma_{2345}$ and $u=\Gamma_{789\,10}$. Label the $(+,-)$ sectors of $t,u$ by $(S_R,S_L)$ and $(S_I,S_F)$. With $\gamma t\Gamma_6u=1$ the membrane and fivebrane projectors use $K_2=\Gamma_{016}=tu$ and $K_5=\Gamma_{012345}=\gamma t$. Preserved supersymmetries obey $K_2\epsilon=K_5\epsilon=\epsilon$~\cite[eqs.~(2.2)--(2.3)]{MStrings}. The complementary kappa gauge imposes $K_2\vartheta=-\vartheta$ on physical fermions. Parallel fivebranes impose $K_5\vartheta=\vartheta$ at both ends~\cite[eqs.~(24)--(25)]{BermanBoundary} after relabeling coordinates. Counting these fermions with and without the sign $\gamma$ gives $\mathcal F_{\rm ws}$ and $\mathcal F_{\rm hs}$, respectively.

\begin{proposition}[Worldsheet and normal chiralities]\label{origin4124}\label{prop:grading}
\leavevmode
\begin{enumerate}
\item \textbf{Fermion representations.} In $RO(G)$,
\begin{equation}\label{eq:grading}
 \begin{gathered}
 \mathcal F_{\mathrm{ws}}=[U_{RF}]-[U_{LI}],\qquad
 \mathcal F_{\mathrm{hs}}=\bigl[S^-(N)\bigr]=[U_{RF}]+[U_{LI}],\\
 \mathcal F_{\mathrm{hs}}-\mathcal F_{\mathrm{ws}}=2[U_{LI}].
 \end{gathered}
\end{equation}
\item \textbf{Degree-four characteristic classes.} For $\lambda=\tfrac12p_1$ we have $\lambda(S^-(N))=\lambda(N)$ and
\begin{equation}\label{eq:grading-lambda}
 \lambda(N)-\lambda\bigl(\mathcal F_{\mathrm{ws}}\bigr)=p_1(U_{LI})=-2(c_L+c_I).
\end{equation}
On the diagonal $R=I$ we identify $S_R,S_I$ with connection. Then $\mathcal F_{\rm ws}=[N_R]-[N_T]$, $\mathcal F_{\rm hs}=[N]$ and the correction is $p_1(N_T)$.
\end{enumerate}
\end{proposition}
\begin{proof}
The projections give $\gamma=t=-u$. Thus $U_{RF},U_{LI}$ exhaust $S^-(N)$ with opposite worldsheet signs. For roots $\pm x_A$ of $S_A$, the roots $x_A\pm x_B$ give $\lambda(U_{AB})=-(c_A+c_B)$. Hence $\lambda(S^-(N))=-\sum_Ac_A=\lambda(N)$ and reversing the sign of $U_{LI}$ adds $2\lambda(U_{LI})$. On $R=I$ the summands become $N_R,N_T$.
\end{proof}

\paragraph{The M-string anomaly.} A real Weyl fermion of positive chirality contributes half the complex anomaly,
\[
 \tfrac12\Bigl[\widehat A(T\Sigma)\,\operatorname{ch}(U_{\mathbb C})\Bigr]_4
 =\lambda(U)-\tfrac1{48}\operatorname{rank}(U)\,p_1(T\Sigma).
\]
The rank-four bundles $U_{RF}$ and $U_{LI}$ enter with opposite chiralities, so their $p_1(T\Sigma)$ terms cancel. For one M-string this leaves $I_4(1)=\lambda(U_{RF})-\lambda(U_{LI})=c_L-c_R+c_I-c_F$, which becomes $\lambda(N_R)-\lambda(N_T)$ on $R=I$. We study this single string below. For comparison, the charge-$Q$ anomaly differs from that of $Q$ independent strings only in the transverse rotation term~\cite[eq.~(2.12)]{StringAnomaly},
\[
 I_4(Q)=Q^2(c_L-c_R)+Q(c_I-c_F)=Q I_4(1)+Q(Q-1)(c_L-c_R).
\]

\begingroup
\setlength{\abovedisplayskip}{4pt plus 1pt minus 2pt}
\setlength{\belowdisplayskip}{4pt plus 1pt minus 2pt}
\paragraph{What the anomaly polynomial forgets.}
For $s_A=[S_A]$, we have $\operatorname{ch}(s_A)=2-c_A+\cdots$. The ranks cancel in each factor, so the product starts in degree eight and contributes to the family index in degree six (\S\ref{subsec:boundary-pfaffians}),
\[
 [N_{\mathbb C}]-[S^-(N)_{\mathbb C}]=(s_L-s_F)(s_R-s_I),\qquad
 [\operatorname{ch}(N_{\mathbb C}-S^-(N)_{\mathbb C})]_8=(c_F-c_L)(c_I-c_R).
\]
On a closed connected subgroup the representations agree exactly when $S_L\cong S_F$ or $S_R\cong S_I$, since characters on a maximal torus detect equality and form a domain. On $L=F$ the summands exchange roles.

\subsection{The relative Pfaffian and the real family index}
\label{subsec:boundary-pfaffians}
How does changing chirality in~\eqref{eq:grading} affect the fermion path integral? It is a section of a Pfaffian line whose curvature records the local anomaly and whose holonomy can detect global anomalies even at zero curvature.

Let $\pi:Z\to B$ be a smooth family of closed Riemannian Spin surfaces with vertical tangent $T_\pi$, horizontal distribution and a $G$-bundle with connection on $Z$. For a real twist $U$ we use the index convention $\mathcal P(U)^{\otimes2}\cong\det\ker D^+\otimes(\det\operatorname{coker}D^+)^\vee$ for the complexified operator. Only $U_{LI}$ changes chirality, dualizing its Pfaffian. The $U_{RF}$ factors cancel in the ratio, giving
\begin{equation}\label{eq:relpf}
 \begin{gathered}
 \mathcal L_{\rm ws}=\mathcal P(U_{RF})\otimes\mathcal P(U_{LI})^{-1},
 \qquad
 \mathcal L_{\rm hs}=\mathcal P(U_{RF})\otimes\mathcal P(U_{LI}),\\
 \mathcal L_{\rm hs}\otimes\mathcal L_{\rm ws}^{-1}
 \cong\mathcal P(U_{LI})^{\otimes2}
 \cong\operatorname{Det}D^+_{(U_{LI})_{\mathbb C}} .
 \end{gathered}
\end{equation}
For the determinant in~\eqref{eq:relpf}, the local index formula integrates the degree-four part of $\widehat A(T_\pi)\operatorname{ch}((U_{LI})_{\mathbb C})$ over the fibers. Since $\operatorname{ch}((U_{LI})_{\mathbb C})=4+p_1(U_{LI})+\cdots$ and $\widehat A_4=-\tfrac1{24}p_1$, our convention $F=-\nabla^2$ gives
\[
 \tfrac12(\pi\mathrm i)^{-1} F_{\mathcal L_{\rm hs}\otimes\mathcal L_{\rm ws}^{-1}}
 =\pi_*\Bigl(p_1\bigl(\nabla^{U_{LI}}\bigr)
              -\tfrac16p_1\bigl(\nabla^{T_\pi}\bigr)\Bigr).
\]
Each untwisted Pfaffian $\mathcal P_0=\mathcal P(\underline{\mathbb R})$ contributes $-\tfrac1{48}p_1(T_\pi)$. Removing four from each factor of $\mathcal P(U_{LI})^{\otimes2}$ cancels the gravitational term ($8\cdot\tfrac1{48}=\tfrac16$) and yields the square root in Theorem~\ref{thm:boundary-fourier},
\[
 \mathcal S=\mathcal P(U_{LI})\otimes\mathcal P_0^{-4},\qquad
 \mathcal R=\mathcal L_{\rm hs}\otimes\mathcal L_{\rm ws}^{-1}\otimes\mathcal P_0^{-8}
 \cong\mathcal S^{\otimes2}.
\]
\vspace{-6pt}\paragraph{Holonomy.}
Since $G$ is connected, each rank-$r$ orthogonal representation $E$ lands in $\mathrm{SO}(r)$ and lifts through the Spin covering since $\pi_1(G)=0$. As $\dim\Sigma=2$ and $BG$ is $3$-connected, the classifying map $\Sigma\to BG$ is nullhomotopic, so the Spin bundle is fiberwise trivial. For virtual differences we apply Bunke's formula~\cite[Cor.~1.2]{BunkePfaffian} to each twist. Dualizing the second Pfaffian subtracts its differential Chern class. With $\widehat c_A=\widehat c_2(S_A)$,
\[
 \widehat c_1(\mathcal P(E)\otimes\mathcal P_0^{-r})=\pi_*\widehat\lambda(E),\qquad
 \widehat c_1(\mathcal S)=-\pi_*(\widehat c_L+\widehat c_I),\qquad
 \widehat c_1(\mathcal R)=2\widehat c_1(\mathcal S)=\pi_*\widehat p_1(U_{LI}).
\]
To check the first identity on a loop $\gamma$ in $B$, pull the family back to the circle with its bounding Spin structure. In the dual convention of~\cite[Thm.~3.1]{FreedDet}, the reduced Pfaffian holonomy is the adiabatic limit of $\exp(\pi i\,\xi_\epsilon(E-r))$, where $\xi_\epsilon$ is the reduced eta invariant on the resulting mapping torus $M_\gamma$~\cite{DaiFreed}. Since $\Omega_3^{\rm Spin}(\mathrm{pt})=0$~\cite{ABPspin}, $M_\gamma$ bounds a Spin four-manifold $W$. Its classifying map $M_\gamma\to BG$ is nullhomotopic by $3$-connectivity, so we extend it by the nullhomotopy on a collar and a constant map elsewhere. We extend the metric and connection with product form near the boundary.

As in \S\ref{sec:adtrial}, the real twist preserves the quaternionic structures on the chiral spinors and the APS boundary conditions respect them. Thus the kernel and cokernel have even complex dimension. Subtracting $r$ untwisted indices cancels the gravitational term, so the APS formula~\cite{APSindex} gives $\int_W p_1(\nabla^E)-\xi_\epsilon(E-r)\in2\mathbb Z$. Since $\lambda=\tfrac12 p_1$, exponentiation and differential Stokes give
\[
 \exp\big(\pi i\,\xi_\epsilon(E-r)\big)
 =\exp\Big(2\pi i\int_W\lambda(\nabla^E)\Big)
 =\exp\big(2\pi i\,\widehat\lambda(E)([M_\gamma])\big).
\]
By fiber integration this is the phase assigned to $\gamma$ by $\pi_*\widehat\lambda(E)$, independent of $\epsilon$.

\vspace{-6pt}\paragraph{Flat holonomy of prescribed order.}
To give $\mathcal R$ holonomy of order $m\ge1$, we start with a flat line $J$ of order $4m$, since the construction squares it twice. At the bundle level take $S^2\times L^3(4m)\to L^3(4m)$, with a degree-one line $H$ on $S^2$ and $J$ given by a faithful character of $\pi_1(L^3(4m))\cong\mathbb Z/(4m)$. Set $K=H\boxtimes J$ with product connection and $S_L=K\oplus K^{-1}$, keeping the other doublets trivial. Writing $h,j$ for the respective pullbacks of $\widehat c_1(H),\widehat c_1(J)$, we get $-\widehat c_L=(h+j)^2$ from the opposite Chern roots. Only $2hj$ contributes, since $h^2=0$ and $j^2$ comes from the base. As $\deg H=1$, integration gives $\widehat c_1(\mathcal S)=2\widehat c_1(J)$. Each squaring halves the order here, so $\mathcal S\cong J^2$ has order $2m$ and $\mathcal R\cong J^4$ has order $m$. For $m=1$, only $\mathcal S$ detects the sign.

\vspace{-6pt}\paragraph{The real family index.} For a fixed differential Spin orientation, additivity gives $\widehat\pi_!(\widehat{\mathcal F}_{\rm hs}-\widehat{\mathcal F}_{\rm ws})=2\widehat\pi_!(\widehat U_{LI})$ in $\widehat{KO}^{-2}(B)$. For the vector and half-spin twists $N,S^-(N)$, the common rank eight gives the same untwisted Pfaffian factor. Both have $\widehat\lambda=-\sum_A\widehat c_A$ by additivity on the summands, so the holonomy formula gives equal differential first Chern classes and hence isomorphic Pfaffians with connection.

\enlargethispage{6pt}If $\dim B<6$, then $\dim Z\le7$, so by cellular approximation $Z\to BG\simeq(\mathbb HP^\infty)^4$ factors up to homotopy through $\bigvee_A S^4$, the seven-skeleton. On each sphere the reduced quaternionic Hopf line generates $\widetilde{KO}^0(S^4)\cong\mathbb Z$ and $\lambda=-c_2$ takes it to a generator of $H^4(S^4;\mathbb Z)$. Thus rank and $\lambda$ determine the universal classes on this skeleton. Pullback and Spin pushforward give equal indices in $KO^{-2}(B)$.

\smallskip\noindent\emph{Parity.} The character difference starts in degree eight, so only $\widehat A_0=1$ contributes in that degree. Integrating over surfaces gives the degree-six index character as the rational image of $\kappa=\pi_*((c_F-c_L)b)$, where $b=c_I-c_R$. Since $w_4(N)=\overline{\lambda(N)}=\sum_A\bar c_A$, we have $\bar\kappa=\pi_*(\bar b^2+w_4(N)\bar b)$. The Thom identity and Cartan formula~\cite{DebrayYuThom} give $\mathrm{Sq}\,\pi_*v=\pi_*(w(-T_\pi)\mathrm{Sq}\,v)$. The Spin two-plane $T_\pi$ has $w_1=w_2=0$, so $w(-T_\pi)=1$. Thus $\mathrm{Sq}^4$ commutes with $\pi_*$ and vanishes on the degree-two class $\pi_*\bar b$ by instability. As $\bar b$ has degree four,
\[
 \pi_*(\bar b^2)=\pi_*\mathrm{Sq}^4\bar b=\mathrm{Sq}^4\pi_*\bar b=0,\qquad
 \bar\kappa=\pi_*(w_4(N)\bar b).
\]
If $w_4(N)=0$, then $\bar\kappa=0$, so $\kappa\in2H^6(B;\mathbb Z)$ by exactness of $H^6(B;\mathbb Z)\xrightarrow{\times2}H^6(B;\mathbb Z)\to H^6(B;\mathbb Z/2)$.
\par\endgroup

\smallskip
\begingroup
\setlength{\abovedisplayskip}{4pt plus 1pt minus 2pt}
\setlength{\belowdisplayskip}{4pt plus 1pt minus 2pt}
\setlength{\abovedisplayskip}{2pt}
\setlength{\belowdisplayskip}{2pt}
\setlength{\jot}{1pt}
\noindent\emph{Sharpness in dimension six.}
Take the flat torus family $\pi:T^2\times S^2\times S^4\to S^2\times S^4$ to pair a mixed class $a=xy$ with a base class $z$, using the respective generators $x,y,z$. Then $a^2=z^2=0$ and $\pi_*(az)=yz$ since $\int_{T^2}x=1$. Unit doublets pulled back along a degree-one map $T^2\times S^2\to S^4$ and the last projection give $(c_L,c_R,c_I,c_F)=(a,z,0,0)$, so $\kappa=\pi_*((-a)(-z))=yz$ is primitive. Now pull back $TS^4$ along both maps, reflecting the last factor. Its half-spin Chern numbers are $1,-1$ for $S^-,S^+$ since their sum is $-\tfrac12\int_{S^4}p_1=0$ and their difference is $\chi(S^4)=2$. The orders $(S^-,S^+)$ and $(S^+,S^-)$ thus give $(a,-a,z,-z)$. Since $TS^4\oplus\underline{\mathbb R}\cong\underline{\mathbb R}^5$, the two pullbacks give $N\oplus\underline{\mathbb R}^2\cong\underline{\mathbb R}^{10}$. Thus $\kappa=-\pi_*((a+z)^2)=-2\pi_*(az)=-2yz$ attains the even bound, with $c_1(\mathcal R)=-2y$ in both cases.

\vspace{-5pt}\subsection{Electric charge and the boundary Pfaffian}
Subtracting the zero-flux value in~\eqref{eq:spin-extension-charge-shift} leaves $6ap_1h=12a\lambda h$. On $X=\mathbb HP^2$ with $a=\lambda$, the pairing $\langle\lambda^2,[X]\rangle=1$ thus gives $Q_h^\circ-Q_0^\circ=12h$ for $Q_h^\circ=\overline Q_{X,h}(\lambda;q)$. To compare this charge with the change of boundary grading, we factor out the ordinary Thom class. This leaves $\mathcal T_h=\mathcal B_h^{-1}$ on the base, whose logarithm is additive on virtual twists. At $q=0$, $\mathcal T_h=\widehat A^{-1}$, so $[\log\mathcal T_h]_4=\tfrac1{24}p_1=\tfrac1{12}\lambda$. To recover $\lambda$ we take $J_h(V)=12[\log\mathcal T_h(V)]_4$ and set $\Delta J_h=J_h(\mathcal F_{\rm hs})-J_h(\mathcal F_{\rm ws})$.

\Needspace{10\baselineskip}
\begin{proposition}[Electric charge and the relative Thom character]\label{origin4244}\label{prop:relative-jet}
For $h\in q\mathbb Q[[q]]$ and real Spin bundles $V$,
\begin{gather}
 J_h(V)=(E_2-24h)\lambda(V),\label{eq:hjet}\\
 \Delta J_h=(E_2-24h)p_1(U_{LI})=(1-2Q_h^\circ)p_1(U_{LI}),\label{eq:hrelative}\\
 \shadedequation{\displaystyle
 \Delta J_h-\Delta J_0=-2p_1(U_{LI})\big(Q_h^\circ-Q_0^\circ\big).}
 \label{eq:charge-boundary-comparison}
\end{gather}
If $p_1(U_{LI})$ is rationally nonzero, then $\Delta J_h=\Delta J_{h'}$ exactly when $h=h'$.
\end{proposition}
\begin{proof}
By~\eqref{eq:tate-sigma-log-selection}, $[\log\mathcal T_h]_4=(\tfrac1{24}E_2-h)p_1$, giving~\eqref{eq:hjet}. In~\eqref{eq:grading} only $U_{LI}$ changes sign, from negative to positive. By additivity the difference contributes $2\lambda(U_{LI})=p_1(U_{LI})$, giving~\eqref{eq:hrelative} by~\eqref{eq:hp2-separates-spin-extension}. Subtracting~\eqref{eq:hrelative} at $h=0$ cancels the constant $1$ in $1-2Q_h^\circ$ and gives~\eqref{eq:charge-boundary-comparison}. For each $n\ge1$, $[q^n](\Delta J_h-\Delta J_0)=-24([q^n]h)p_1(U_{LI})$. If $p_1(U_{LI})\ne0$ rationally, the map $c\mapsto c\,p_1(U_{LI})$ is injective over $\mathbb Q$, so we recover $[q^n]h$.
\end{proof}

On $R=I$, $\Delta J_0=E_2p_1(N_T)$. To detect flat holonomy invisible to rational classes, we retain the Pfaffian connection. For $M$ in Theorem~\ref{thm:spinfinite}, the corrected Witten twist is multiplicative. By~\eqref{eq:grading} the common $U_{RF}$ factor cancels in the ratio, leaving the twist of $U_{LI}-(-U_{LI})=2U_{LI}$. For $n\ge1$ set
\[
 W_n=[q^n]\bigl(\mathbb W_q^{KO}(2U_{LI})M(2U_{LI})\bigr),\qquad
 s_n=\sigma_1(n)+[q^n]h\in\sigma_1(n)+D_d\mathbb Z .
\]
On $Y_r=(BG)^{(4r)}$ we realize $W_n$ by a virtual $G$-module whose Pfaffian is $\mathcal R^{\otimes s_n}$, where $s_n=\tfrac1{12}[q^n]Q_h^\circ$.

\Needspace{6\baselineskip}
\begin{theorem}[Electric charge and relative Pfaffian powers]\label{thm:boundary-fourier}
\leavevmode
\begin{enumerate}
\item \textbf{Charge reconstruction.} On the $S^2$ slice, $R_h=\langle\pi_*\Delta J_h,[S^2]\rangle=-2+4Q_h^\circ$. Thus for fixed $n,d$
\[
 h=\tfrac1{48}(R_h-R_0)=\tfrac1{12}(Q_h^\circ-Q_0^\circ),\qquad
 \Bigl([q^n]Q_h^\circ,[q^n]R_h\Bigr)
 =(12,48)s_n,\qquad s_n\in\sigma_1(n)+D_d\mathbb Z .
\]
\item \textbf{Pfaffian realization.} For $\pi:Z\to B$ as in \S\ref{subsec:boundary-pfaffians} and $4r\ge\max\{4,\dim Z\}$, some $E_{n,r}\in RO(G)$ realizes $W_n|_{Y_r}$. Every such choice gives the same Pfaffian class with induced connection,
\[
 \shadedequation{[q^n]Q_h^\circ=12s_n\quad\longmapsto\quad
 \mathcal P_{n,h}:=\mathcal P(E_{n,r})\cong\mathcal R^{\otimes s_n}.}
\]
On the slice in (i), $[q^n]Q_h^\circ=-6\deg\mathcal P_{n,h}$.
\item \textbf{Maximal integral extension.} Among additive extensions valid for every family in (ii), $6s\mapsto[\mathcal S^{\otimes s}]$ has the largest possible domain, $6\mathbb Z$.
\end{enumerate}
\end{theorem}
\begin{proof}
Use $c_1(\mathcal R)=-2y$ in~\eqref{eq:hrelative}, $Q_h^\circ-Q_0^\circ=12h$ and $[q^n]E_2=-24\sigma_1(n)$. Theorem~\ref{thm:spinfinite} gives the range.

\smallskip
\noindent\emph{Realizing the twists.}
The classifying map factors up to homotopy through $Y_r$. Since $Y_k/Y_{k-1}$ is a wedge of $4k$-spheres, $KO^{-1}(Y_{k-1})$ is torsion and $KO^{1-4k}(\mathrm{pt})=0$, the exact sequence gives surjective restriction with kernel freely generated by relative Bott classes. For $\sum a_A=k$ take real forms of $\prod_A(S_A-2)^{a_A}$ for even $k$ and underlying real modules for odd $k$, since each factor is quaternionic. Lower characters vanish, so restrictions vanish by torsion-freeness of $KO^0(Y_{k-1})$ in the induction hypothesis. The leading characters $\prod_A(-c_A)^{a_A}$ times the respective Bott factors $1,2$ generate the kernel. Induction from rank gives $RO(G)\twoheadrightarrow KO^0(Y_r)$.

\smallskip
\noindent\emph{Recovering the connection.}
Normalization gives $W_n$ rank zero. The degree-four terms $\tfrac1{24}(1-E_2)p_1$ of $\mathcal B_W/\widehat A$ and $hp_1$ of $\operatorname{Ph}(M)$ give $p_1(W_n)=2s_np_1(U_{LI})$. Since $H^4(BG;\mathbb Z)\cong H^4(Y_r;\mathbb Z)$ is free, $\lambda(E_{n,r})=s_np_1(U_{LI})$. Chern--Weil injectivity identifies the invariant polynomials, so the common $G$-connection gives equal curvature forms. The difference of the universal differential characters is therefore flat and vanishes since $H^3(BG;\mathbb R/\mathbb Z)=0$ by $3$-connectivity. Pullback and fiber integration as in \S\ref{subsec:boundary-pfaffians} give $\widehat c_1(\mathcal P_{n,h})=s_n\widehat c_1(\mathcal R)$, including flat holonomy. Choosing a section or a differential $KO$ lift would require further data. For $M=1$, $W_1=2(U_{LI}-4)$ gives $\mathcal R$.

\smallskip
\noindent\emph{Sharpness.} On the slice $\deg\mathcal S=-1$, hence $\deg\mathcal P_{n,h}=-2s_n$. As $\mathcal R\cong\mathcal S^2$, the extension exists. For an additive extension to $m\mathbb Z$ with $0<m\mid12$, the line $L$ assigned to $m$ satisfies $L^{\otimes(12/m)}\cong\mathcal R$. Thus $(12/m)\deg L=-2$, so integrality forces $6\mid m$. Hence $6\mathbb Z$ is maximal. Other square roots on a given family differ from $\mathcal S$ by flat two-torsion lines.
\end{proof}
\endgroup

\Needspace{6\baselineskip}
\begin{remark}[Detection and cancellation]\label{rem:boundary-cancellation}
\leavevmode
\begin{enumerate}
\item \emph{Single family.} For fixed $h'$, $\mathcal P_{n,h}\otimes\mathcal P_{n,h'}^{-1}\cong\mathcal R^{\otimes[q^n](h-h')}$ determines $[q^n]h$ if $\mathcal R$ has infinite order. At order $m$ it detects the residue in the image of $D_d\mathbb Z$ modulo $m$, of size $m/\gcd(m,D_d)$.
\item \emph{Cancellation.} The pair in Theorem~\ref{thm:boundary-fourier}(i) vanishes for $s_n=0$. The coset $\sigma_1(n)+D_d\mathbb Z$ contains zero exactly when $D_d\mid\sigma_1(n)$. If $\mathcal R$ has order $m$, then $\mathcal P_{n,h}$ has order $m/\gcd(m,s_n)$. Triviality is possible exactly when the coset meets $m\mathbb Z$, equivalently $\gcd(m,D_d)\mid\sigma_1(n)$.
\item \emph{Flat families.} The lens-space families in \S\ref{subsec:boundary-pfaffians} realize every order $m$. Agreement on all of them forces each $[q^n](h-h')$ to be divisible by every $m$ and hence zero, as in Proposition~\ref{prop:det11}(ii).
\end{enumerate}
\end{remark}
\vspace{-5pt}\paragraph{Scope of boundary detection.}
We recover $h$ from Pfaffian degrees on the torus family or from the full collection of flat holonomies. Agreement with the Witten powers thus forces $h=0$. Higher corrections can still change the full charge. For example, the root factor $1+qz^2$ with $z=2\cosh x-2=x^2+O(x^4)$ from \S\ref{sec:spinrigidity} gives String agreement through degree four and $[q]\operatorname{Ph}_8(M)=\sum_i x_i^4=p_1^2-2p_2$ for Pontryagin roots $x_i$. On $\mathbb HP^2$ the first full charge coefficient shifts by $30(4-14)=-300$. This flux-independent shift cancels in the reduced charge, while $h=0$ leaves the relative Pfaffian powers unchanged.

\vspace{-5pt}\paragraph{Outlook.}
Can we derive the bulk charge and boundary Pfaffian from the same $C$-field? Constructing compatible local classes in~\eqref{eq:fracture} from shifted flux would be a first step toward an integral connective $\mathrm{tmf}$ lift. A differential refinement of transgression~\cite[Thm.~3.4]{SatiSchreiberCyclification} might relate the $C$-field and triality eta phases beyond quaternionic backgrounds. On the boundary, it would be interesting to determine whether a map from twisted $\mathrm{TMF}$ to elliptic cohomology respecting descent and gluing recovers $12s_n\mapsto[\mathcal R^{\otimes s_n}]$, including flat holonomy, under differential Tate specialization. Deriving this map from membrane boundary operators could clarify whether the $C$-field selects the Witten normalization $h=0$.

\Needspace{15\baselineskip}
\vspace{-6pt}\section*{Statements and Declarations}
\addcontentsline{toc}{section}{Statements and Declarations}
\vspace{-2mm}
\paragraph{Acknowledgment.} The author thanks Igor Kriz for enjoyable early collaboration~\cite{KrizSati2004,KSMod,KSIIB} and Matthew Ando and Jack Morava for subsequent discussions. The author's IgorFest lecture~\cite{IgorFest} provided an occasion to revisit these topics and to develop in this paper an idea he had been considering for many years. The author acknowledges support by Tamkeen under the NYU Abu Dhabi Research Institute grant CG008.
\vspace{-4mm}
\paragraph{Competing interests.}
The author declares no competing interests.
\vspace{-4mm}
\paragraph{Data availability.}
No datasets were generated.
\vspace{-4mm}
\paragraph{Use of generative AI.}
The author used ChatGPT (OpenAI) to assist in preparing diagrams, checking calculations and technical arguments, and editing the manuscript. The author assumes full responsibility for the content of this article.

\par\end{document}